%% file: main.tex
\documentclass[12pt]{article}
\usepackage{graphicx}
\usepackage{booktabs}
\usepackage{amsmath}
\usepackage{amssymb}
\usepackage{geometry}
\usepackage{threeparttable}
\usepackage{multirow}
\usepackage{natbib}
\usepackage{setspace}
\usepackage{url}
\usepackage{array}
\usepackage{needspace}
\usepackage{etoolbox}
\AtBeginEnvironment{tabular}{\setlength{\tabcolsep}{1pt}}
\AtBeginEnvironment{tabular*}{\setlength{\tabcolsep}{1pt}}

\providecommand{\sym}[1]{\ifmmode^{#1}\else\(^{#1}\)\fi}
\makeatletter
\newenvironment{fullwidthtables}
 {\let\ORI@tabular\tabular \let\ORI@endtabular\endtabular
  \def\tabular##1{\csname tabular*\endcsname{\textwidth}{@{\extracolsep{\fill}}##1}}%
  \def\endtabular{\csname endtabular*\endcsname}}
 {\let\tabular\ORI@tabular \let\endtabular\ORI@endtabular}
\makeatother

\makeatletter
\long\def\@caption#1[#2]#3{\par
  \addcontentsline{\csname ext@#1\endcsname}{#1}%
    {\protect\numberline{\csname the#1\endcsname}{\ignorespaces #2}}%
  \begingroup \@parboxrestore \if@minipage\@setminipage\fi
    \@makecaption{\csname fnum@#1\endcsname}{\ignorespaces #3}\par
  \endgroup}
\makeatother

\newlength{\Lw}\newlength{\Cw}
\newcolumntype{L}{>{\raggedright\arraybackslash}p{\Lw}}
\newcolumntype{C}{>{\centering\arraybackslash}p{\Cw}}

\makeatletter\def\input@path{{Tables/}{Figures/}}\makeatother
\graphicspath{{Figures/}}

\newlength{\fullwidth}
\AtBeginDocument{\setlength{\fullwidth}{\textwidth}}

\begin{document}
\title{Reducing mental-health stigma and encouraging help-seeking: A randomized online intervention in Spain\thanks{ Cabrales: U. Carlos III de Madrid (email: antonio.cabrales@uc3m.es); Chen: Universit\'e de G\`eneve (email: Mengjia.Chen@unige.ch); Cubel: City St. George's U. (email: maria.cubel@gmail.com); S\'anchez Pag\'es: King's College London (email: sanchez.pages@gmail.com); Schwieren: U. Heidelberg (email: christiane.schwieren@awi.uni-heidelberg.de); Vall Castell\'o: U. Barcelona (email: judit.vall@ub.edu). We are grateful to seminar audiences at the Rockwool Foundation, the Juan Linz Institute, the Public University of Navarra, University of Birmingham, the 2026 Petralia Workshop, the 8th Reading Experimental and Behavioural Economics Workshop, the 2026 Workshop on Experiments in Health at City St. George's University London. We acknowledge the financial support of the \textit{Fundaci\'on Ram\'on Areces}, and the Agencia Estatal de Investigaci\'on under María de Maeztu Programme CEX2021-001181-M, and PGC PID2024-156629NB-I00}}
\author{ Antonio Cabrales \and Mengjia Chen \and Maria Cubel \and Santiago S\'anchez Pag\'es \and Christiane Schwieren \and Judit Vall Castell\'o}
\date{\today}

\maketitle

\begin{abstract}
   { \footnotesize In this paper we study the potential of simple norm-based interventions to encourage help-seeking for mental health problems. The target outcomes are mental-health stigma and help-seeking among young adults in Spain. Participants were randomly assigned to either a control group, an information treatment, a testimonial treatment, or a treatment combining information and testimonials. We find that testimonials from individuals with similar characteristics are the most effective intervention. Immediately after the intervention, the testimonial arm reduced self-stigma. At the one-month follow-up, the testimonial arm was associated with increased self-reported contact with psychologists and primary-care providers. By contrast, the effect of information alone is weak. The combined treatment does not yield clearly better outcomes than testimonials. Exploratory heterogeneity analyses suggest that some effects may be larger among female participants. The findings suggest that narratives from socially similar people are more effective than abstract norm information for changing attitudes and behavior. }
    
\end{abstract}

{ \vspace{0.2cm}
\noindent \textbf{Keywords:}  Randomized Controlled Intervention; mental health stigma; help-seeking; social norms; testimonials; young adults; behavioral public economics; health behavior; Spain\medskip{}

\vspace{0.2cm}
\noindent \textbf{JEL-classification:} I12, I18, C93, D91.}

\newpage

\section{Introduction}

Mental health problems are common among young people. The consequences of
untreated issues can be stark for many important social and economic
outcomes later in life. However, even when services exist, many young people
do not seek help. A large literature suggests that \textquotedblleft
stigma\textquotedblright\ can be an important barrier to help-seeking. By
\textquotedblleft stigma,\textquotedblright\ we mean the anticipated
negative judgment by others, or self, of the condition  \citep{GulliverGriffithsChristensen2010,ClementEtAl2015,CorriganDrussPerlick2014,HendersonEvansLackoThornicroft2013}.

This paper studies whether simple norm-based interventions can reduce
mental-health-related stigma and increase help-seeking among young adults. Our
starting point is that reluctance to seek care may reflect not only private
attitudes, but also mistaken beliefs about what others think. In particular,
young people may overestimate the negative perceptions associated with
mental-health problems, or with seeking professional help. If
that is true, correcting those beliefs may shift behaviour. Our hypotheses
follow the insights derived from the literature on misperceived social norms
and pluralistic ignorance. That line of work shows that individuals often
act on inaccurate beliefs about others' views and that providing accurate
information can change their choices \citep{KrupkaWeber2013,BursztynGonzalezYanagizawaDrott2020}.

We test this hypothesis in a randomized intervention among young adults in
Spain. The study was designed using four experimental arms. The control group receives neutral information and a neutral video. The second arm is an information treatment
reporting first- and second-order beliefs about mental health. The third arm is
a testimonial treatment which exposes participants to accounts from similar
others who dealt with mental-health problems with help from professionals and peers. Finally, we have a combined treatment that bundles both
components. Our pre-registered hypotheses defined the core outcomes as
first- and second-order beliefs about mental health, talking to others about
mental-health problems, professional help-seeking, use of mental-health
apps, and self-assessed mental health. We motivate the interventions in two ways.
First, by correcting pluralistic ignorance about stigma, and second, by
reducing social distance through testimonials from similar others.

Our results indicate that the testimonial arm produced the clearest immediate effect: a reduction in self-stigma directly after treatment. At the one-month follow-up, the estimates also show higher self-reported use of psychologists and primary-care providers in the testimonial arm (in the Spanish National Health Service, a
visit to a psychologist has to be referred to by a PCP). Information alone has small and imprecise average effects, while the combined arm does not clearly outperform testimonials alone.

Our paper makes three contributions. First, it compares impersonal norm information and testimonial content within the same factorial experiment. Second, it measures both attitudinal outcomes and self-reported follow-up behavior. Third, we
observe that the effects are much smaller for males than for females.
Clearly, different approaches will be necessary to reach men in this context 
\citep{ThornicroftEtAl2016,CorriganEtAl2012,CrockettEtAl2025}.

The pattern of estimates is consistent with the possibility that identification or perceived social proximity matters, even though the experiment does not isolate that mechanism. Participants may also discount impersonal statistics, may not identify with the reference group, or may respond to other features of the testimonial videos. 

To summarize, our main contribution is to compare norm information and testimonials within the same experimental design while measuring both attitudinal and behavioral outcomes, including follow-up measures of service use and intentions.

The remainder of the paper proceeds as follows. Section~\ref{sec:literature}
describes in more detail our contribution to the literature. Section~\ref%
{sec:background} describes the institutional and social context. Section~\ref%
{sec:design} sets out the experimental design, preregistered hypotheses, and
empirical specification. Section~\ref{sec:results} reports the main
treatment effects, while Section~\ref{sec:heterogeneity gender} studies
heterogeneity by gender, whereas Section~\ref{sec:heterogeneity other} does it by baseline mental health, education, and age. Section~\ref%
{sec:lee_bounds} examines the robustness of our results to differential attrition. Section~\ref{sec:conclusion}
concludes.

\section{Related literature\label{sec:literature}}

This paper sits at the intersection of the literatures on mental-health
stigma, help-seeking, social norms, and anti-stigma interventions.

A first strand of literature studies stigma as a barrier to acknowledging mental illness
and to engaging with treatment. \citet{BharadwajPaiSuziedelyte2017} show
that mental illness is substantially underreported relative to other health
conditions, which they interpret as evidence of stigma. More broadly,
reviews in psychiatry and public health conclude that stigma discourages
disclosure. It is also shown to delay treatment, and to undermine care engagement. %
\citet{ClementEtAl2015} find a small-to-moderate negative association
between mental-health-related stigma and help-seeking, while %
\citet{CorriganDrussPerlick2014} emphasize that stigma can operate through
anticipated judgment, self-stigma, and treatment avoidance.

A second strand concerns the measurement and behavioral importance of social
norms. \citet{KrupkaWeber2013} provide a widely used framework for eliciting
social norms as shared beliefs about appropriateness. Norms
matter not only because people care intrinsically about appropriateness, but
also because they care about how their choices are interpreted by others.
This makes misperceived norms a plausible source of inefficient behavior, because
individuals privately can hold more accepting views than they attribute to
their peers.

A third strand studies interventions that correct mistaken beliefs about
others' attitudes. \citet{BursztynGonzalezYanagizawaDrott2020} show that
Saudi men systematically underestimate local support for women working
outside the home and that correcting this misperception changes subsequent
labor-market behavior. Their  work illustrates how
pluralistic ignorance can sustain socially costly choices. Our information
treatment is motivated by this type of mechanism. If young adults
overestimate mental-health stigma or underestimate approval of help-seeking,
then informing them about actual descriptive and injunctive norms may reduce
stigma and encourage care.
However, recent experimental evidence cautions that correcting stigma
misperceptions need not increase treatment demand. In a sample of U.S. adults
experiencing depression, information showing that social stigma was lower than
participants believed reduced willingness to pay for online psychotherapy.
Mechanism evidence suggests this occurred because participants became more optimistic about improving
without treatment \citep{RothSchwardmannTripodi2024}. Thus, correcting misperceived norms
may affect help-seeking through perceived need for treatment as well as anticipated
social costs.

A fourth strand studies anti-stigma interventions more directly. Reviews generally find that educational and contact-based interventions can improve
stigma-related attitudes in the short run, though persistence and behavioral
spillovers are less certain. \citet{ThornicroftEtAl2016} conclude that
social contact is among the more promising approaches for reducing
mental-health-related stigma and discrimination. Meta-analytic evidence for
youth populations likewise suggests that anti-stigma interventions can
improve stigma-related outcomes and help-seeking attitudes. However, many
studies rely on short follow-ups and attitudinal measures rather than actual
service use \citep{CorriganEtAl2012,CrockettEtAl2025}. This leaves open the
question of which interventions lead to real-world help-seeking.

Our paper contributes to these literatures in three main ways. First, we study young adults potentially 
seeking help outside the tightly managed school environment. This is
a population for whom the stakes are high, and the evidence base is still
relatively thin. Second, we compare two mechanisms that are
often discussed together but rarely cleanly contrasted in a single
randomized design. We compare objective but impersonal norm information with testimonial exposure to socially similar individuals. Finally, we go beyond momentary attitudes to
examine follow-up outcomes on talking to others, contact with psychologists and nurses/GPs, as well as intentions to use services.

The most closely related studies are therefore not only those documenting
that stigma matters, but also those showing that norm misperceptions and
social distance can be policy-relevant. In that sense, we can show that there may be
a useful qualification to approaches based on norm-correction. When the hurdle to higher use depends on
identification, it may not be enough to tell people what others think. 
They may need to see how similar others confronted
the same problem. That may explain why the testimonial
intervention appears more effective than norm information alone in our setting.

\section{Institutional and social context\label{sec:background} }

\subsection{Organization and financing of health care in Spain}

Spain's health system is organized around the \textit{Sistema Nacional de
Salud} (SNS), a tax-financed national health service that provides virtually
universal coverage and a broad common benefits package. Although the SNS is
national in scope, service delivery is highly decentralized. The 17
autonomous communities plan, finance, and provide most health services through
their respective regional health services, while the Ministry of Health is
responsible for national regulation, coordination, and territorial cohesion. 
Publicly covered medical care is
predominantly delivered by public providers and is generally free at the point
of use; cost sharing is concentrated in outpatient pharmaceuticals and some
supplementary benefits \citep{BernalDelgadoEtAl2024}.


Private provision complements rather than replaces the SNS. Residents may purchase voluntary private insurance or pay providers directly.
In addition, civil servants may choose between public provision and contracted private
providers. Thus, Spain combines universal public entitlement with a sizeable
supplementary private market \citep{BernalDelgadoEtAl2024}.

\subsection{How patients obtain treatment}

Primary care is formally the basic and initial level of the SNS. Individuals
are normally assigned to a family physician and primary-care team at a local
health centre. Primary care acts as the principal
coordinator of care and as a gatekeeper for most non-emergency specialist
services \citep{BernalDelgadoEtAl2024,MinisterioSanidadAtencionPrimaria2026}.

Private coverage is used mainly as a supplement that may offer faster or
more convenient access to selected consultations and tests. In the first wave
of the 2025 Health Barometer \citep{HealthBarometer2025}, 29.4\% of respondents reported some form of
private medical insurance. Nevertheless, 60\% of privately insured respondents
believed that the public system would provide better treatment for a serious
health problem.

\subsection{Mental-health care and treatment pathways}

Mental-health care is formally integrated into the SNS rather than financed
through a separate programme. Primary-care professionals undertake prevention
and promotion activities, detect mental-health problems, and diagnose and
treat common conditions, including adjustment, anxiety, and depressive
disorders. They may prescribe psychotropic medicines and follow patients who
are also being treated by specialist services. When patients' needs exceed
the capacity of primary care, they are referred to specialized mental-health
services \citep{MinisterioSanidadAtencionPrimariaMental2026,BernalDelgadoEtAl2024}.

In practice, the route into care depends on symptoms, preferences, resources,
and local service capacity. A person may initially disclose distress to a
family physician, obtain medication in primary care, receive a referral to
public psychiatry or clinical psychology, use a private insurer, or pay a
private psychologist or psychiatrist directly. The first wave of the 2025
Health Barometer \citep{HealthBarometer2025} found that 20.6\% of respondents had required health care for
a mental-health problem during the preceding year. Among them, 52.0\% used the
public system, 11.6\% used private insurance, and 30.3\% paid directly. Within
the public system, the reported provider was most often a psychiatrist
(38.6\%) or family physician (37.5\%), and less often a psychologist (16.6\%)
\citep{MinisterioSanidadBarometro2025Wave1}. These figures refer to perceived
need and reported use rather than the clinical prevalence of mental disorders,
but they show that private and out-of-pocket provision plays a particularly
large role in mental-health treatment.

Mental health has received greater policy attention since the COVID-19
pandemic. The SNS Mental Health Strategy for 2022--2026 promotes a
community-based and recovery-oriented model, emphasizes patient and family
participation, and identifies gender inequalities, suicide prevention, social
inclusion, and stigma as strategic priorities. The strategy also calls for a
stronger role for primary care and better coordination across health and
social services \citep{MinisterioSanidadEstrategiaMental2022}. This policy
framework is directly relevant to the present experiment because it treats
stigma not only as an attitudinal problem but also as a potential barrier to
recognizing symptoms, disclosing distress, and engaging with treatment.

\subsection{Spain in European and international perspective}

Spain performs favourably on many conventional indicators of population
health. According to the OECD's most recent comparable indicators, life
expectancy in Spain was 84 years, 2.9 years above the OECD average. Preventable
mortality was 92 per 100,000 population, compared with an OECD average of 145,
and treatable mortality was 50 per 100,000, compared with 77. The recorded
suicide rate was 8 per 100,000 population, below the OECD average of 11.

The favourable aggregate picture should not be interpreted as the
absence of health-system constraints. The European Observatory identifies
primary-care staffing, waiting times, territorial variation, and unmet needs
for mental-health, dental, and optical care as continuing challenges \citep{BernalDelgadoEtAl2024,OECDHealthGlanceSpain2025}.

Mental-health pressures in Spain form part of a broader European pattern. The
WHO estimates that approximately one in six people in its European Region live
with a mental-health condition and that as many as one in three people with
such a condition do not receive the treatment they need. 
Among children and adolescents in the
European Region, approximately one in seven live with a mental-health
condition; the estimated prevalence is particularly high among girls aged
15--19, and suicide remains a leading cause of death among young people
\citep{WHOEuropeYouthMentalHealth2025}. At the global level, more than one billion people live with a mental disorder,
mental disorders are among the leading causes of disability, and most affected
people do not receive adequate care \citep{WHOGlobalMentalHealth2025}. 

This institutional context is important for understanding the experimental design. Individuals may
need to recognize a problem, disclose it to a family physician, accept a
specialist referral, choose between medication and psychotherapy, decide
whether to pay for private care, and remain engaged while waiting for or
receiving treatment. Stigma may affect each stage. An intervention that changes
stigma or beliefs about others' reactions can therefore influence not only
whether a person seeks care, but also the provider approached, the timing of
contact, and willingness to continue treatment.

\section{Experimental design, hypotheses and specification\label{sec:design}}

\subsection{Overview and basic procedures}

We study whether simple, low-cost norm-based interventions can reduce stigma
around seeking professional help for mental health problems and increase
help-seeking intentions among young adults. The experiment was conducted online among
a convenience sample of young adults aged 16--34 in Spain, recruited through a survey company. The
experimental design proceeded in three steps. First, we implemented a pilot survey among approximately 1,000 young adults to establish baseline
beliefs about stigma for later use in our information treatment. We exclude these respondents from the RCT analyses. Second, we conducted a large-scale survey with three treatment arms (an information treatment, a testimonial treatment, and a combined treatment) and a control group. In all conditions, participants first answered
questions on demographics and background characteristics. After random assignment to either the control group or one of the three experimental arms, they either were treated or moved immediately to the post-treatment stigma measures, which treated participants answered after the respective treatment. Third, approximately one month later, participants in the main survey were invited to complete a follow-up survey, in which we repeated the stigma measures and asked about mental health help-seeking behavior.

The main experimental sample includes
approximately 5,000 respondents in Round 1, while the follow-up sample includes
approximately 3,000 respondents in Round 2. 

\subsection{Pilot survey and construction of the information treatment}

The information treatment was designed to correct misperceptions about the stigma
associated with professional help-seeking. Participants in the main survey received information about the prevalence of self-stigmatizing beliefs in a comparable population. This constituted a positive information shock as it revealed a relatively low prevalence of self-stigma in the population. To construct the information treatment, participants in the pilot survey completed two versions of the same ten-item stigma questionnaire. The first version elicited their own
beliefs, or first-order stigma: respondents reported how they themselves would
react to seeking professional help for a mental health problem, in terms of opinion about themselves. The second
version elicited perceived social beliefs, or second-order stigma: respondents
reported what they believed other people in the same population would answer to the same questions. 

The ten-item stigma questionnaire is based on the Self-Stigma of Seeking Help scale (SSOSH). The items ask whether seeking professional help would affect dimensions such as the
respondent's self-confidence, self-esteem, intelligence, or self-perception.
Because the same items are used in both versions of the questionnaire, they allow us to compare
respondents' self-reported stigma with their perceived stigma among others. Following the standard procedure, we compute the simple average of the ten items, separately for first- and second-order stigma beliefs. The resulting self-stigma index captures
the respondent's own evaluation of seeking help, while the social-stigma index
captures the respondent's perception of stigma among others.

To ensure that the information provided  constituted a positive shock for a relative majority of participants, we selected the three items with the largest differences between first- and second-order beliefs. In the information treatment, participants then received the true pilot-based
percentage of young people who held each self-stigmatizing view. The three messages used
were:

\begin{enumerate}
    \item Only 28\% of people your age in Spain think that their self-confidence would change if they sought professional help to solve a problem they cannot resolve on their own.
    \item Only 24\% of people your age in Spain think that the way they see themselves would change if they went to a therapist.
    \item Only 39\% of people your age in Spain think they would feel worse about themselves if they were unable to solve their own problems.
\end{enumerate}

This treatment targets misperceptions about the prevalence of self-stigma among
other young people. By reporting the shares observed in the pilot, it makes explicit
that these stigmatizing views are held by only a minority of respondents in the
relevant age group, thereby providing a positive information shock to a substantial percentage of participants while avoiding deception.

\subsection{Control treatment and video treatments}

In the main survey, participants were randomly assigned
to one of four arms: a control group, an information treatment, a testimonial
treatment, or a combined treatment. The information treatment described above was the first treatment arm in the main randomized experiment.

The control group received neutral health information and watched a
neutral video, unrelated to mental health. The neutral information also contained three messages,  reporting
general statistics on satisfaction with Spanish public health services. This was meant to
mirror the structure of the information treatment, while not having any relevance for help seeking in mental health contexts.

The information group received the three norm-correction messages described above, to test whether correcting beliefs about the prevalence of stigma is sufficient to shift attitudes or behavior. 

The testimonial group watched a video in which a socially similar peer --- young in all cases, male or female --- described experiencing mental health problems and seeking professional help. The testimonial content was designed to make help-seeking more concrete, relatable, and socially acceptable. In contrast to the information arm, the testimonial arm does not primarily operate through numerical correction. Instead, it exposes participants to a personal narrative from someone similar to themselves. 

The combined group received both the norm-correction information and the testimonial content. This arm allows us to test whether informational and testimonial interventions are complementary, following the logic of intervention designs that separately identify individual and joint treatment effects \citep[e.g.,][]{Nguyen2008, BaillonEtAl2019, FangEtAl2023}. If the two treatments operate through different channels, the combined arm could produce larger effects than either treatment alone. 
\subsection{Survey}
The survey within which the treatments were embedded included, in addition to our treatments and main outcome variables described in the next section, a set of demographic and behavior-related questions largely drawn from ``Encuesta Nacional de Salud de Espa\~na''.\footnote{https://www.sanidad.gob.es/estadEstudios/estadisticas/encuestaNacional/home.htm} After answering basic demographic questions, participants reported on their general health, both physical and mental, and health-related behavior, such as visits to medical services and satisfaction with those services. The following section collected  information on social media use, employment and education. The final section covered health behaviors, such as sports participation, alcohol consumption, and smoking. The first- and second-order belief questions appeared at the end of the survey. The main survey was identical to the pilot survey, except that the treatment was administered after the demographic and work- and education-related questions. Immediately after the treatment participants completed a Self-Assessment Manikin (SAM) measuring their current emotional state, as a manipulation check before proceeding to the remaining questions on health behaviors. The follow-up survey was shorter and focused on the main behavioral outcomes of interest, as described below.

\subsection{Outcomes}

The pre-registered primary outcome variables are self- and social stigma toward seeking psychological help and self-reported professional help-seeking behavior. Stigma is measured immediately after treatment in Round 1 and again in the follow-up survey. We do not measure a baseline for stigma in the main survey, to avoid repeated measurement in close temporal proximity with the resulting potential for demand effects with respect to the treatment effects. We distinguish self-stigma and social stigma. Self-stigma measures the respondent's own anticipated self-evaluation if they were to seek professional help. Social stigma measures the respondent's perception of how others would evaluate help-seeking. Each index is constructed as the average of the ten stigma items after reverse-coding the relevant questions.

Help-seeking behavior is measured in the follow-up survey. We measure whether respondents visited a psychologist and whether they visited a nurse or general practitioner. We collect these outcomes for different time windows, including visits in the past twelve months, past month, and intentions to seek help in the next three months. The distinction between psychologists and primary care providers is important in the Spanish context because access to specialized psychological care often requires contact with the general health system.

We also consider secondary outcomes that may happen before formal
help-seeking takes place. This is important because the follow-up survey was
conducted only about one month after the intervention. Even if the treatment
changes attitudes towards help-seeking, it may take more time to book an appointment, obtain a
referral, or actually visit a provider. For this reason, we also measure whether
respondents became more open to discussing mental health problems with others.
We asked whether respondents talked about mental health problems
with friends, family, a partner, colleagues, a therapist, or other contacts, as
well as the total number of types of people with whom they discussed mental
health. We also ask about the use of mental-health-related apps and self-assessed
health. The full questionnaire is in the appendix.

\subsection{Hypotheses}

The design tests three main hypotheses. First, if young adults overestimate the prevalence of stigma among their peers, then providing accurate norm information should reduce stigma and increase help-seeking. This hypothesis motivates the information treatment.

Second, testimonials may be more effective than impersonal information because stigma is not only a factual misperception but also a relational and identity-based barrier. Seeing a similar person describe mental health problems and professional help-seeking may reduce shame, increase perceived social acceptability, and make the action feel more feasible. This hypothesis motivates the testimonial treatment.

Third, the combined treatment tests whether the two mechanisms reinforce each other. If norm correction and social identification are complementary, the combined treatment should generate the largest effects. If the testimonial is the main active component, or if adding abstract information weakens the salience of the personal narrative, the combined treatment may be similar to or weaker than the testimonial treatment alone.

\subsection{Empirical specification}

We estimate intention-to-treat effects using the following specification:

\begin{equation}
Y_i = \alpha + \beta_1 \text{Info}_i + \beta_2 \text{Testimony}_i + \beta_3 \text{Both}_i + \mathbf{X}_i'\gamma + \varepsilon_i,
\end{equation}

where $Y_i$ is an outcome for individual $i$. The variables $\text{Info}_i$, $\text{Testimony}_i$, and $\text{Both}_i$ are indicators for assignment to the information-only, testimonial-only, and combined-treatment arms, respectively. The omitted category is the control group. The coefficients $\beta_1$, $\beta_2$, and $\beta_3$ therefore measure the average effect of each treatment arm relative to the control condition.

The vector $\mathbf{X}_i$ includes pre-treatment controls: age, gender, education, current study status, current work status, general health and region fixed effects. Because treatment assignment is randomized, the coefficients can be interpreted as causal effects of assignment to each arm. The controls are included to improve precision and to account for any residual imbalance in pre-treatment characteristics. Standard errors are clustered at the regional level.\footnote{Public health care is a regional responsibility, and there are also regional cultural and institutional differences that make clustering at this level reasonable. The results do not change much without clustering.}

In addition to the average treatment effects, we examine whether the effects
differ across pre-specified respondent characteristics. In particular, we study
heterogeneity by gender, baseline depressive symptoms as measured by the PHQ-9 score,
education, and age. These analyses help assess whether the interventions are
more effective for groups that may face different levels of stigma or different
barriers to help-seeking.

\section{Main effects\label{sec:results}}
\subsection{Stigma}

A central premise of this paper is that stigma constitutes a key barrier to mental health help-seeking among young adults, and that norm-based interventions targeting misperceived social norms may be an effective and low-cost tool to reduce it. 
Table~\ref{tab:main_g1_norms} presents the main treatment effects on self- and social stigma, measured immediately after the intervention and at follow-up one month later. The results provide clear support for the effectiveness of testimonials and no support for impersonal norm information, establishing an important hierarchy among intervention types.

The testimonial treatment (Video Only) is the most effective arm. Immediately after treatment, it reduces self-stigma by  0.106 standard deviations relative to the control group, an effect statistically significant at the 5\% level. The information-only treatment has a small and statistically insignificant effect on immediate self-stigma (-0.013 standard deviations), as does the combined treatment (-0.026 standard deviations). This pattern is consistent with the hypothesis that identification with socially similar others may be more effective in reducing self-stigma than the provision of statistical information about population norms. None of the three treatments produces a statistically significant effect in immediate social stigma, suggesting that changing perceived norms of others is harder to achieve in the short run than reducing one's own self-stigma.

At follow-up, the pattern is broadly consistent with the immediate results, though the magnitudes are smaller and precision is reduced by sample attrition. The testimonial arm yields a marginally significant reduction in social stigma (-0.070 standard deviations, $p < 0.10$), suggesting that the effects of the intervention might propagate over time to also shift perceptions of others' attitudes, even if not immediately. The effects on follow-up self-stigma are negative but no longer statistically significant across all arms. Importantly, the combined treatment does not systematically outperform the testimonial arm alone in any of the four stigma outcomes, suggesting that adding norm information to testimonials does not amplify the latter's effectiveness, and that the two mechanisms may not be complementary in this setting.

These findings are illustrated in Figure~\ref{fig:main_g1_norms_z}, which plots the estimates expressed in control-group standard deviation units, with 95\% confidence intervals. The results confirm that the testimonial content is the main driver of stigma reduction, and that impersonal norm information alone is insufficient to shift attitudes, in line with the interpretation that stigma has a relational component that statistical corrections cannot address.

{\setstretch{1}\renewcommand{\arraystretch}{1.0}%
  \setlength{\abovecaptionskip}{6pt}\setlength{\belowcaptionskip}{2pt}%
  \begin{fullwidthtables}\input{Main_G1_Norms}\end{fullwidthtables}}
\clearpage

{%
  \setstretch{1}%
  \setlength{\abovecaptionskip}{6pt}\setlength{\belowcaptionskip}{2pt}%
  \setlength{\textwidth}{1\fullwidth}%
  \setlength{\columnwidth}{\textwidth}%
  \setlength{\linewidth}{\textwidth}%
  \input{Fig_Main_G1_Norms_z}}
\clearpage

\subsection{Visits}

A key contribution of this paper relative to much of the prior literature on anti-stigma interventions is that we go beyond attitudinal measures to examine self-reported health service utilization. This is particularly important in the Spanish 
context, where access to psychological care through the National Health Service requires a referral from a primary care physician, meaning that any increase in help-seeking must pass through the general health system. Table~\ref{tab:main_g2_helpseeking} 
reports treatment effects on the probability of visiting a psychologist and a nurse or GP, across three time horizons: the 12 months prior to the follow-up survey, the past month, and intentions for the following three months.

The testimonial treatment again emerges as the only arm with consistent and statistically significant effects on actual behavior, reinforcing the conclusion that attitudinal change and behavioral change are driven by the same mechanism. 
In the past month, the Video Only arm increases the probability of having visited a psychologist by 4.6 percentage points relative to a control mean of 0.110, representing an increase of approximately 42\% over the baseline rate (significant at the 1\% level). It also raises the probability of a nurse or GP visit by 3.2 percentage points over a control mean of 0.134, an increase of around 24\% ($p < 0.10$). These are economically meaningful effects for a low-cost, scalable intervention: the testimonial treatment amounts to a short video exposure, yet it generates a substantial increase in the probability of engaging with the health system. The testimonial arm additionally increases the probability of intending to visit a psychologist in the following three months by 3.5 percentage points over a control mean of 0.167, equivalent to a 21\% increase. This estimate is significant at the 10\% level using conventional clustered standard errors, suggesting 
that the effects on intentions persist beyond the immediate post-treatment period. The combined treatment shows a marginally significant positive effect on past-12-month psychologist visits ($+0.031$ over a control mean of 0.176, approximately 18\%, $p < 0.10$) but is otherwise indistinguishable from zero.

By contrast, and consistent with the stigma results, the information-only treatment has no significant effect on any health service utilization outcome, with point estimates close to zero across all time horizons. This null result for the 
information arm is important: it makes it difficult to conclude that simply informing young adults about actual population norms is sufficient to change behavior, and points instead to the relational and narrative dimension of testimonials as a possible active ingredient. Figure~\ref{fig:main_g2_helpseeking} summarizes these results visually, confirming that the behavioral effects on help-seeking are concentrated in the testimonial arm.

{\setstretch{1}\renewcommand{\arraystretch}{1.0}%
  \setlength{\abovecaptionskip}{6pt}\setlength{\belowcaptionskip}{2pt}%
  \begin{fullwidthtables}\input{Main_G2_HelpSeeking}\end{fullwidthtables}}
\clearpage

{%
  \setstretch{1}%
  \setlength{\abovecaptionskip}{6pt}\setlength{\belowcaptionskip}{2pt}%
  \setlength{\textwidth}{1\fullwidth}%
  \setlength{\columnwidth}{\textwidth}%
  \setlength{\linewidth}{\textwidth}%
  \input{Fig_Main_G2_HelpSeeking}}
\clearpage

\subsection{Health}

Table~\ref{tab:main_g3_health} reports treatment effects on two follow-up health outcomes: an indicator for good self-rated physical health and a binary indicator for self-reported mental health conditions (depression, anxiety, or other problems). 
The control group means are 0.956 for good physical health and 0.252 for any mental health condition. None of the three treatment arms produces a statistically significant effect on either outcome, and the point estimates are negligible in 
magnitude relative to these means. While these null results might initially appear at odds with the positive effects on stigma and help-seeking documented above, they are consistent with the paper's timeline: changes in self-assessed health are unlikely to materialize within one month of the intervention, even if upstream barriers to care have been meaningfully reduced. The follow-up window in our study is necessarily short given the design, and detecting health improvements would require a longer horizon and likely a larger sample. Figure~\ref{fig:main_g3_health} confirms the absence of detectable effects across all arms and outcomes.

{\setstretch{1}\renewcommand{\arraystretch}{1.0}%
  \setlength{\abovecaptionskip}{6pt}\setlength{\belowcaptionskip}{2pt}%
  \begin{fullwidthtables}\input{Main_G3_Health}\end{fullwidthtables}}
\clearpage

{%
  \setstretch{1}%
  \setlength{\abovecaptionskip}{6pt}\setlength{\belowcaptionskip}{2pt}%
  \setlength{\textwidth}{1\fullwidth}%
  \setlength{\columnwidth}{\textwidth}%
  \setlength{\linewidth}{\textwidth}%
  \input{Fig_Main_G3_Health}}
\clearpage

\clearpage
\subsection{Communication and informal support}

Beyond formal health service use, the paper also examines whether the interventions affect informal channels of support, which may be an important intermediate step between stigma reduction and professional help-seeking. Table~\ref{tab:main_g4_talking} examines whether the treatments affected communication behavior: talking to friends, family, a partner, colleagues, a therapist, or other contacts about mental health problems, as well as use of online mental health apps. The control group means indicate that approximately 40\% of participants talked to friends, 35\% to family, and 43\% to a partner in the past month, while only 11\% talked to a therapist and fewer than 1\% to other contacts. The average number of people spoken to in the control group is 1.376.

The testimonial treatment produces a marginally significant increase in the total number of people spoken to ($+0.099$ over a control mean of 1.376, an increase of approximately 7\%, $p < 0.10$), a marginally significant increase in talking to a 
partner ($+0.045$ over a control mean of 0.434, approximately 10\%, $p < 0.10$), and a significant increase in talking to other contacts ($+0.011$ over a control mean of 0.008, $p < 0.05$). The information-only treatment has no significant effect on any of these outcomes, and the combined treatment likewise shows no statistically distinguishable effects. Figure~\ref{fig:main_g4_talking} visualizes these results. Taken together, the evidence suggests that testimonials not only shift formal help-seeking, as documented in the previous section, but 
also foster informal communication about mental health, which may further amplify the intervention's downstream effects on well-being and care engagement over time.

{\setstretch{1}\renewcommand{\arraystretch}{1.0}%
  \setlength{\abovecaptionskip}{6pt}\setlength{\belowcaptionskip}{2pt}%
  \begin{fullwidthtables}\input{Main_G4_Talking}\end{fullwidthtables}}
\clearpage

{%
  \setstretch{1}%
  \setlength{\abovecaptionskip}{6pt}\setlength{\belowcaptionskip}{2pt}%
  \setlength{\textwidth}{1\fullwidth}%
  \setlength{\columnwidth}{\textwidth}%
  \setlength{\linewidth}{\textwidth}%
  \input{Fig_Main_G4_Talking}}
\clearpage

\section{Heterogeneity}
\subsection{Heterogeneous results by gender\label{sec:heterogeneity gender}} 

One of the paper's pre-registered research questions concerns heterogeneity in treatment effects by gender. This is motivated by a well-documented pattern in the literature: while women are more likely to experience mental health conditions, men are less likely to seek help, partly because the social stigma associated with help-seeking tends to be stronger for them \citep{ThornicroftEtAl2016,CorriganEtAl2012}. 
Understanding whether our interventions work differently for men and women is therefore both scientifically important and directly relevant for the design of targeted public health policies. Women in our sample report higher baseline levels of depression (mean PHQ-9 score of 7.85 versus 6.21 for men; Table~\ref {tab:desc_summary_by_group} in Appendix) and lower baseline self-stigma (2.35 versus 2.61), consistent with the prior literature.

Table~\ref{tab:gender_g1_norms} and Figure~\ref{fig:gen_g1_norms_z} present treatment effects on stigma outcomes separately for females (Panel A) and males (Panel B). For females, the testimonial treatment reduces immediate self-stigma by 0.083 standard deviations ($p < 0.10$), and the information arm reduces social stigma both immediately (0.086 SD) and at follow-up (0.110 SD), both at 10\% significance level. The combined treatment similarly reduces 
follow-up social stigma among females by 0.102 standard deviations ($p < 0.10$). For males, the point estimates are generally smaller, often positive, and rarely approach statistical significance, suggesting that none of the interventions we test are effective at reducing stigma among men. This is consistent with the broader literature suggesting that men tend to discount norm-based interventions more strongly, possibly because the stigma of help-seeking is more deeply entrenched or operates through different channels for this group \citep{ThornicroftEtAl2016}. The contrast between panels illustrates that the average treatment effect on stigma documented in the previous section is driven almost entirely by the female subsample.

Table~\ref{tab:gender_g2_helpseeking} and Figure~\ref{fig:gen_g2_helpseeking} show that the same pattern holds for health service utilization, reinforcing the conclusion that both the attitudinal and behavioral effects of the interventions are concentrated among women. Among females, the testimonial arm increases the probability of a past-month psychologist visit by 6.5 percentage points over a control mean of 0.110, a relative increase of approximately 59\% ($p < 0.05$), and a past-month nurse or GP visit by 4.6 percentage points over a control mean of 0.134, approximately 34\% ($p < 0.01$). The combined treatment also raises female psychologist visits significantly in the past month ($+0.045$, approximately 41\% over the control mean, $p < 0.05$) and in the past 12 months ($+0.053$ over a control mean of 0.176, approximately 30\%, $p < 0.05$). The information-only treatment raises the probability of a future GP visit for females ($+0.047$ over a control mean of 0.119, approximately 40\%, $p < 0.05$). For males, none of the treatment arms yields significant positive effects on professional help-seeking, with point estimates close to zero across all outcomes. These results have an important implication: the interventions we test, despite being low-cost and scalable, are not sufficient to shift help-seeking behavior among men, suggesting that reaching this group will require approaches tailored to the specific barriers they face, such as stronger social norms against disclosure or greater skepticism toward professional care \citep{CrockettEtAl2025}.

Tables~\ref{tab:gender_g3_health} and~\ref{tab:gender_g4_talking} and Figures~\ref{fig:gen_g3_health} and~\ref{fig:gen_g4_talking} report gender heterogeneity in self-assessed health and communication outcomes. Treatment effects on physical health are small and statistically insignificant for both genders relative to the control mean of 0.956, consistent with the short follow-up window discussed above. For mental health conditions, the testimonial treatment interacts positively and significantly with female gender ($0.059$, $p < 0.01$), though the total effect for females remains imprecisely estimated relative to the control mean of 0.252. In terms of communication, the pattern by gender is less consistent than for stigma and help-seeking outcomes, with no arm producing robust significant effects on any specific communication channel for either gender, suggesting that the main pathway through which testimonials affect behavior is formal help-seeking rather than informal social disclosure.

{\setstretch{1}\renewcommand{\arraystretch}{1.0}%
  \setlength{\abovecaptionskip}{6pt}\setlength{\belowcaptionskip}{2pt}%
  \begin{fullwidthtables}\input{Gender_G1_Norms}\end{fullwidthtables}}
\clearpage
{\setstretch{1}\renewcommand{\arraystretch}{1.0}%
  \setlength{\abovecaptionskip}{6pt}\setlength{\belowcaptionskip}{2pt}%
  \begin{fullwidthtables}\input{Gender_G2_HelpSeeking}\end{fullwidthtables}}
\clearpage
{\setstretch{1}\renewcommand{\arraystretch}{1.0}%
  \setlength{\abovecaptionskip}{6pt}\setlength{\belowcaptionskip}{2pt}%
  \begin{fullwidthtables}\input{Gender_G3_Health}\end{fullwidthtables}}
\clearpage
{\setstretch{1}\renewcommand{\arraystretch}{1.0}%
  \setlength{\abovecaptionskip}{6pt}\setlength{\belowcaptionskip}{2pt}%
  \begin{fullwidthtables}\input{Gender_G4_Talking}\end{fullwidthtables}}
\clearpage

\Needspace{0.6\textheight}

\subsection{Figures}
{%
  \setstretch{1}%
  \setlength{\abovecaptionskip}{6pt}\setlength{\belowcaptionskip}{2pt}%
  \setlength{\textwidth}{1\fullwidth}%
  \setlength{\columnwidth}{\textwidth}%
  \setlength{\linewidth}{\textwidth}%
  \input{Fig_Gen_G1_Norms_z}}
{%
  \setstretch{1}%
  \setlength{\abovecaptionskip}{6pt}\setlength{\belowcaptionskip}{2pt}%
  \setlength{\textwidth}{1\fullwidth}%
  \setlength{\columnwidth}{\textwidth}%
  \setlength{\linewidth}{\textwidth}%
  \input{Fig_Gen_G2_HelpSeeking}}
\clearpage
{%
  \setstretch{1}%
  \setlength{\abovecaptionskip}{6pt}\setlength{\belowcaptionskip}{2pt}%
  \setlength{\textwidth}{1\fullwidth}%
  \setlength{\columnwidth}{\textwidth}%
  \setlength{\linewidth}{\textwidth}%
  \input{Fig_Gen_G3_Health}}
{%
  \setstretch{1}%
  \setlength{\abovecaptionskip}{6pt}\setlength{\belowcaptionskip}{2pt}%
  \setlength{\textwidth}{1\fullwidth}%
  \setlength{\columnwidth}{\textwidth}%
  \setlength{\linewidth}{\textwidth}%
  \input{Fig_Gen_G4_Talking}}

\subsection{Heterogeneous results by age, education, and baseline depression risk\label{sec:heterogeneity other} }

Beyond gender, we examine heterogeneity along three additional dimensions that are relevant for targeting the intervention: baseline depression severity, education level, and age. These analyses speak to the question of which subgroups could benefit most from the intervention, with direct implications for how testimonial-based programs should be designed and deployed in practice. The results are described in detail in the Appendix, but a broad-level conclusion is that there are few and statistically insignificant results across stigma and help-seeking outcomes, suggesting that the effectiveness of the interventions does not vary systematically with those characteristics. This is an encouraging finding from a policy perspective: it implies that testimonial-based interventions can be deployed broadly among young adults without needing to target those with pre-existing symptoms differently.

\section{Robustness to Differential Attrition: Lee Bounds\label{sec:lee_bounds}}
A potential concern with our follow-up results is that treatment may affect not only outcomes but also the probability of responding to the follow-up survey, in which case the naive intention-to-treat (ITT) estimates reported above could reflect selective attrition rather than a genuine treatment effect. To address this concern, we implement the trimming procedure of \citet{lee2009training} for all main outcomes, both for the pooled sample and separately by gender. We do not extend this analysis to other heterogeneity dimensions, as the resulting cell sizes would be too small to support informative bounds.
Appendix C, Tables~\ref{tab:lee_t1_stigmavisits_z}--\ref{tab:lee_t3_talking_m} report, for each treatment arm relative to Control, the naive ITT estimate (OLS on the responding sample, with clustered standard errors and baseline controls, as in our main tables), followed by the corresponding Lee lower and upper bounds. The lower bound trims the highest-outcome respondents in the arm with the higher response rate, yielding the smallest possible effect; the upper bound trims the lowest-outcome respondents, yielding the largest possible effect.

For stigma outcomes, the Lee bounds are not robust to differential attrition: the bounds span from negative to positive values and include zero in all cases, indicating that we cannot rule out the possibility that the naive stigma effects reported in Section~\ref{sec:results} are partly driven by selective attrition rather than a genuine reduction in stigma.
For professional help-seeking at follow-up, by contrast, the bounds are informative and consistent in their direction with our main results: both the lower and upper bounds for psychologist and nurse/GP visits remain positive, suggesting that the increase in help-seeking induced by the testimonial treatment is unlikely to be an artifact of differential attrition.
For self-assessed health and communication outcomes (talking to others), the bounds mostly include zero, consistent with the null results already documented in the main analysis, and we interpret this as further evidence that these interventions do not have detectable effects on these dimensions within our follow-up window.

Splitting the Lee bounds analysis by gender reveals that the robust and beneficial effects identified in the pooled sample are concentrated among women. For females, the bounds on professional help-seeking remain positive and bounded away from zero ([0.022, 0.082] for psychologist visits, and [0.008, 0.053] for nurse appointments), mirroring the pattern in the naive ITT estimates reported in Section~\ref{sec:heterogeneity gender}. For males, the bounds are wide and consistently include zero across outcomes, indicating that we cannot distinguish the (already null) male point estimates from a range of effects that includes both no effect and, in some cases, effects of the opposite sign.
Taken together, this attrition analysis reinforces our main conclusion: while stigma effects should be interpreted with some caution given the sensitivity of these estimates to differential attrition, the effects of testimonials on professional help-seeking, particularly among women, are robust to worst-case assumptions about who selects into responding to the follow-up survey.

\section{Conclusion\label{sec:conclusion}}
In this paper we have shown that the content of interventions to reduce mental health stigma matters for the outcomes. In our setting, to reduce self-stigma and to encourage help-seeking, we find that testimonials from socially similar peers are a more effective tool than impersonal norm information. Our results suggest that stigma is not only a matter of incorrect beliefs about others’ attitudes. Rather, we find that identification with the plight of others and their perceived personal problems matters. Since effects for men are weaker than for women, these results suggest that future interventions may need to account for heterogeneity across groups in mind. One important contribution is to compare information and testimonials within the same experiment. The combined treatment does not systematically outperform the testimonial treatment alone, showing that adding norm information to testimonials does not amplify their effectiveness. We also add to the literature by examining outcomes on both attitudinal and behavioral domains. There are important implications for future research. The most obvious one is the question about the long-term persistence of the effects we find. It would also be interesting to test alternative formats tailored to male participants. A finer examination of which features of testimonials drive impact most strongly would also be desirable. 

\newpage

\clearpage

\bibliographystyle{aer}
\bibliography{ref}

\clearpage
\section{Appendices}
\section*{A. Baseline balance}
\renewcommand{\thetable}{A\arabic{table}}
\setcounter{table}{0}

\input{Bal_A_Demographics}
\clearpage
\input{Bal_B_Health}
\clearpage
\input{Bal_C_HelpSeeking}
\clearpage
\input{Bal_D_CareUse}
\clearpage
\input{Bal_E_MediaLifestyle}
\clearpage

\section*{B. Attrition}
\renewcommand{\thetable}{B\arabic{table}}
\setcounter{table}{0}

\input{Att_Attrition}
\clearpage
{\setstretch{1}\renewcommand{\arraystretch}{1.0}%
  \setlength{\abovecaptionskip}{6pt}\setlength{\belowcaptionskip}{2pt}%
  \begin{fullwidthtables}\input{Att_C_SelfStigma}\end{fullwidthtables}}
\clearpage

\section*{C. Lee bounds}
\renewcommand{\thetable}{C\arabic{table}}
\setcounter{table}{0}
\input{Lee_T1_StigmaVisits_z}
\clearpage
\input{Lee_T1_StigmaVisits_F_z}
\clearpage
\input{Lee_T1_StigmaVisits_M_z}
\clearpage
\input{Lee_T2_Health}
\clearpage
\input{Lee_T2_Health_F}
\clearpage
\input{Lee_T2_Health_M}
\clearpage
\input{Lee_T3_Talking}
\clearpage
\input{Lee_T3_Talking_F}
\clearpage
\input{Lee_T3_Talking_M}
\clearpage

\section*{D. Descriptive statistics by demographic group for heterogeneity analysis}
\renewcommand{\thetable}{D\arabic{table}}
\setcounter{table}{0}
\label{sec:descriptives}

Tables \ref{tab:desc_summary_by_group} characterise the baseline mental health profile of the sample by gender, education, and age group. Depression severity is measured with the PHQ-9 instrument and classified into three categories: minimal (score 0--4), mild to moderate (5--14), and severe (15 or above).

\input{Desc_Summary_By_Group}
\clearpage

\input{Desc_AgeEdu}
\clearpage
\input{Desc_PHQ_Items}
\clearpage

\input{Desc_Living}
\clearpage

\section*{E. Heterogeneity by Other Dimensions}
\renewcommand{\thetable}{E\arabic{table}}
\setcounter{table}{0}
\renewcommand{\thefigure}{E\arabic{figure}}
\setcounter{figure}{0}

\subsection*{I. Heterogeneity: baseline depression severity}
An important design question for anti-stigma interventions is whether they are most effective for those who already show symptoms and may therefore be closest to seeking help, or whether they work equally well across the full distribution of mental health. Tables~\ref{tab:cont_phq_g1_norms}--\ref{tab:cont_phq_g4_talking} and Figures~\ref{fig:phq_g1_norms_z}--\ref{fig:phq_g4_talking} report heterogeneity by baseline PHQ-9 score, entered continuously and standardized. A one standard deviation increase in baseline PHQ-9 is associated with a 0.118 standard deviations increase in immediate self-stigma ($p < 0.01$) over a control mean of 2.443, confirming that those with worse mental health also suffer more from stigma, a pattern consistent with the broader literature on stigma as a barrier to care \citep{ClementEtAl2015,CorriganDrussPerlick2014}. 
However, the interaction terms between PHQ-9 and the treatment arms are generally small and statistically insignificant across stigma and help-seeking outcomes, suggesting that the effectiveness of the interventions does not vary systematically with baseline depression severity. This is an encouraging finding from a policy perspective: it implies that testimonial-based interventions can be deployed broadly among young adults without needing to target those with pre-existing symptoms. One exception is the effect of the testimonial arm on social stigma in the immediate round, where the interaction with PHQ-9 is positive and significant ($0.090$, $p < 0.05$), indicating that individuals with more severe symptoms perceive a slightly less favorable reaction from others after the testimonial relative to the control mean of 2.691. The categorized figures (Panels A--C, distinguishing minimal PHQ-9 scores of 0--4, mild-to-moderate scores of 5--14, and severe scores of 15 and above) confirm that effects are broadly similar across severity groups, with somewhat larger and more dispersed estimates in the severe category, likely reflecting smaller cell sizes.

\subsection*{II. Heterogeneity by  education}

Tables~\ref{tab:edu_g1_norms}--\ref{tab:edu_g4_talking} and 
Figures~\ref{fig:edu_g1_norms_z}--\ref{fig:edu_g4_talking} examine heterogeneity by education level, distinguishing secondary or vocational education, undergraduate, and postgraduate qualifications. This dimension is relevant because more educated individuals may be more receptive to norm-correction messages, or alternatively may already hold less stigmatizing attitudes and therefore have less room for improvement. The total effect of the testimonial treatment on self-stigma is $-0.124$ standard deviations for both undergraduate and postgraduate participants, representing approximately 3\% of the control mean of 2.443. For professional help-seeking, the testimonial arm raises psychologist visits in the past month by 6.0 percentage points among postgraduates over a control mean of 0.110, a relative increase of approximately 55\% ($p < 0.05$), and by a similar magnitude in the past 12 months ($+0.057$ over a control mean of 0.176, approximately 32\%, $p < 0.05$). The pattern for communication outcomes is less consistent. Overall, there is no strong systematic gradient by education level, and the main finding that testimonials outperform information is robust across all educational subgroups.

\subsection*{III. Heterogeneity by age}

Tables~\ref{tab:age_g1_norms}--\ref{tab:age_g4_talking} and 
Figures~\ref{fig:age_g1_norms_z}--\ref{fig:age_g4_talking} report heterogeneity across three age groups: 16--22, 23--28, and 29 and above. Age is a particularly relevant dimension in our setting, given that the paper focuses on young adults as a population for whom mental health problems are common but professional help-seeking remains low. The testimonial arm reduces immediate self-stigma significantly among older participants (age 29+: $-0.122$ SD over a control mean of 2.443, approximately 2.9\%, $p < 0.05$), while effects for the youngest group (16--22) are imprecise, 
possibly because younger participants face greater practical barriers to accessing care independently, even if their attitudes shift. For professional help-seeking, the testimonial arm increases the probability of a past-month psychologist visit 
among the 23--28 age group by 7.5 percentage points over a control mean of 0.110, a relative increase of approximately 68\% ($p < 0.01$), and among the 29+ group by 3.3 percentage points, approximately 30\% ($p < 0.05$). Effects among the youngest group are noisier and generally not statistically significant. These 
patterns suggest that the intervention may be particularly effective among adults who are more autonomous in their health decisions and more likely to already be considering professional help-seeking, though the differences across age groups are not always statistically distinguishable from one another. From a policy perspective, these results suggest that the intervention is most immediately effective for adults in their mid-twenties and beyond, while complementary measures, such as greater integration of mental health services in educational settings, 
may be needed to reach the youngest age group.

{\setstretch{1}\renewcommand{\arraystretch}{1.0}%
  \setlength{\abovecaptionskip}{6pt}\setlength{\belowcaptionskip}{2pt}%
  \begin{fullwidthtables}\input{Cont_PHQ_G1_Norms}\end{fullwidthtables}}
\clearpage
{\setstretch{1}\renewcommand{\arraystretch}{1.0}%
  \setlength{\abovecaptionskip}{6pt}\setlength{\belowcaptionskip}{2pt}%
  \begin{fullwidthtables}\input{Cont_PHQ_G2_HelpSeeking}\end{fullwidthtables}}
\clearpage
{\setstretch{1}\renewcommand{\arraystretch}{1.0}%
  \setlength{\abovecaptionskip}{6pt}\setlength{\belowcaptionskip}{2pt}%
  \begin{fullwidthtables}\input{Cont_PHQ_G3_Health}\end{fullwidthtables}}
\clearpage
{\setstretch{1}\renewcommand{\arraystretch}{1.0}%
  \setlength{\abovecaptionskip}{6pt}\setlength{\belowcaptionskip}{2pt}%
  \begin{fullwidthtables}\input{Cont_PHQ_G4_Talking}\end{fullwidthtables}}
\clearpage
{%
  \setstretch{1}%
  \setlength{\abovecaptionskip}{6pt}\setlength{\belowcaptionskip}{2pt}%
  \setlength{\textwidth}{1\fullwidth}%
  \setlength{\columnwidth}{\textwidth}%
  \setlength{\linewidth}{\textwidth}%
  \input{Fig_PHQ_G1_Norms_z}}
{%
  \setstretch{1}%
  \setlength{\abovecaptionskip}{6pt}\setlength{\belowcaptionskip}{2pt}%
  \setlength{\textwidth}{1\fullwidth}%
  \setlength{\columnwidth}{\textwidth}%
  \setlength{\linewidth}{\textwidth}%
  \input{Fig_PHQ_G2_HelpSeeking}}
\clearpage
{%
  \setstretch{1}%
  \setlength{\abovecaptionskip}{6pt}\setlength{\belowcaptionskip}{2pt}%
  \setlength{\textwidth}{1\fullwidth}%
  \setlength{\columnwidth}{\textwidth}%
  \setlength{\linewidth}{\textwidth}%
  \input{Fig_PHQ_G3_Health}}
{%
  \setstretch{1}%
  \setlength{\abovecaptionskip}{6pt}\setlength{\belowcaptionskip}{2pt}%
  \setlength{\textwidth}{1\fullwidth}%
  \setlength{\columnwidth}{\textwidth}%
  \setlength{\linewidth}{\textwidth}%
  \input{Fig_PHQ_G4_Talking}}
\clearpage

{\setstretch{1}\renewcommand{\arraystretch}{1.0}%
  \setlength{\abovecaptionskip}{6pt}\setlength{\belowcaptionskip}{2pt}%
  \begin{fullwidthtables}\input{Edu_G1_Norms}\end{fullwidthtables}}
\clearpage
{\setstretch{1}\renewcommand{\arraystretch}{1.0}%
  \setlength{\abovecaptionskip}{6pt}\setlength{\belowcaptionskip}{2pt}%
  \begin{fullwidthtables}\input{Edu_G2_HelpSeeking}\end{fullwidthtables}}
\clearpage
{\setstretch{1}\renewcommand{\arraystretch}{1.0}%
  \setlength{\abovecaptionskip}{6pt}\setlength{\belowcaptionskip}{2pt}%
  \begin{fullwidthtables}\input{Edu_G3_Health}\end{fullwidthtables}}
\clearpage
{\setstretch{1}\renewcommand{\arraystretch}{1.0}%
  \setlength{\abovecaptionskip}{6pt}\setlength{\belowcaptionskip}{2pt}%
  \begin{fullwidthtables}\input{Edu_G4_Talking}\end{fullwidthtables}}
\clearpage
{%
  \setstretch{1}%
  \setlength{\abovecaptionskip}{6pt}\setlength{\belowcaptionskip}{2pt}%
  \setlength{\textwidth}{1\fullwidth}%
  \setlength{\columnwidth}{\textwidth}%
  \setlength{\linewidth}{\textwidth}%
  \input{Fig_Edu_G1_Norms_z}}
{%
  \setstretch{1}%
  \setlength{\abovecaptionskip}{6pt}\setlength{\belowcaptionskip}{2pt}%
  \setlength{\textwidth}{1\fullwidth}%
  \setlength{\columnwidth}{\textwidth}%
  \setlength{\linewidth}{\textwidth}%
  \input{Fig_Edu_G2_HelpSeeking}}
\clearpage
{%
  \setstretch{1}%
  \setlength{\abovecaptionskip}{6pt}\setlength{\belowcaptionskip}{2pt}%
  \setlength{\textwidth}{1\fullwidth}%
  \setlength{\columnwidth}{\textwidth}%
  \setlength{\linewidth}{\textwidth}%
  \input{Fig_Edu_G3_Health}}
{%
  \setstretch{1}%
  \setlength{\abovecaptionskip}{6pt}\setlength{\belowcaptionskip}{2pt}%
  \setlength{\textwidth}{1\fullwidth}%
  \setlength{\columnwidth}{\textwidth}%
  \setlength{\linewidth}{\textwidth}%
  \input{Fig_Edu_G4_Talking}}
\clearpage

{\setstretch{1}\renewcommand{\arraystretch}{1.0}%
  \setlength{\abovecaptionskip}{6pt}\setlength{\belowcaptionskip}{2pt}%
  \begin{fullwidthtables}\input{Age_G1_Norms}\end{fullwidthtables}}
\clearpage
{\setstretch{1}\renewcommand{\arraystretch}{1.0}%
  \setlength{\abovecaptionskip}{6pt}\setlength{\belowcaptionskip}{2pt}%
  \begin{fullwidthtables}\input{Age_G2_HelpSeeking}\end{fullwidthtables}}
\clearpage
{\setstretch{1}\renewcommand{\arraystretch}{1.0}%
  \setlength{\abovecaptionskip}{6pt}\setlength{\belowcaptionskip}{2pt}%
  \begin{fullwidthtables}\input{Age_G3_Health}\end{fullwidthtables}}
\clearpage
{\setstretch{1}\renewcommand{\arraystretch}{1.0}%
  \setlength{\abovecaptionskip}{6pt}\setlength{\belowcaptionskip}{2pt}%
  \begin{fullwidthtables}\input{Age_G4_Talking}\end{fullwidthtables}}
\clearpage
{%
  \setstretch{1}%
  \setlength{\abovecaptionskip}{6pt}\setlength{\belowcaptionskip}{2pt}%
  \setlength{\textwidth}{1\fullwidth}%
  \setlength{\columnwidth}{\textwidth}%
  \setlength{\linewidth}{\textwidth}%
  \input{Fig_Age_G1_Norms_z}}
{%
  \setstretch{1}%
  \setlength{\abovecaptionskip}{6pt}\setlength{\belowcaptionskip}{2pt}%
  \setlength{\textwidth}{1\fullwidth}%
  \setlength{\columnwidth}{\textwidth}%
  \setlength{\linewidth}{\textwidth}%
  \input{Fig_Age_G2_HelpSeeking}}
\clearpage
{%
  \setstretch{1}%
  \setlength{\abovecaptionskip}{6pt}\setlength{\belowcaptionskip}{2pt}%
  \setlength{\textwidth}{1\fullwidth}%
  \setlength{\columnwidth}{\textwidth}%
  \setlength{\linewidth}{\textwidth}%
  \input{Fig_Age_G3_Health}}
{%
  \setstretch{1}%
  \setlength{\abovecaptionskip}{6pt}\setlength{\belowcaptionskip}{2pt}%
  \setlength{\textwidth}{1\fullwidth}%
  \setlength{\columnwidth}{\textwidth}%
  \setlength{\linewidth}{\textwidth}%
  \input{Fig_Age_G4_Talking}}
\clearpage

{\setstretch{1}\renewcommand{\arraystretch}{1.0}%
  \setlength{\abovecaptionskip}{6pt}\setlength{\belowcaptionskip}{2pt}%
  \begin{fullwidthtables}\input{Live_G1_Norms}\end{fullwidthtables}}
\clearpage
{\setstretch{1}\renewcommand{\arraystretch}{1.0}%
  \setlength{\abovecaptionskip}{6pt}\setlength{\belowcaptionskip}{2pt}%
  \begin{fullwidthtables}\input{Live_G2_HelpSeeking}\end{fullwidthtables}}
\clearpage
{\setstretch{1}\renewcommand{\arraystretch}{1.0}%
  \setlength{\abovecaptionskip}{6pt}\setlength{\belowcaptionskip}{2pt}%
  \begin{fullwidthtables}\input{Live_G3_Health}\end{fullwidthtables}}
\clearpage
{\setstretch{1}\renewcommand{\arraystretch}{1.0}%
  \setlength{\abovecaptionskip}{6pt}\setlength{\belowcaptionskip}{2pt}%
  \begin{fullwidthtables}\input{Live_G4_Talking}\end{fullwidthtables}}
\clearpage
{%
  \setstretch{1}%
  \setlength{\abovecaptionskip}{6pt}\setlength{\belowcaptionskip}{2pt}%
  \setlength{\textwidth}{1\fullwidth}%
  \setlength{\columnwidth}{\textwidth}%
  \setlength{\linewidth}{\textwidth}%
  \input{Fig_Live_G1_Norms_z}}
{%
  \setstretch{1}%
  \setlength{\abovecaptionskip}{6pt}\setlength{\belowcaptionskip}{2pt}%
  \setlength{\textwidth}{1\fullwidth}%
  \setlength{\columnwidth}{\textwidth}%
  \setlength{\linewidth}{\textwidth}%
  \input{Fig_Live_G2_HelpSeeking}}
\clearpage
{%
  \setstretch{1}%
  \setlength{\abovecaptionskip}{6pt}\setlength{\belowcaptionskip}{2pt}%
  \setlength{\textwidth}{1\fullwidth}%
  \setlength{\columnwidth}{\textwidth}%
  \setlength{\linewidth}{\textwidth}%
  \input{Fig_Live_G3_Health}}
{%
  \setstretch{1}%
  \setlength{\abovecaptionskip}{6pt}\setlength{\belowcaptionskip}{2pt}%
  \setlength{\textwidth}{1\fullwidth}%
  \setlength{\columnwidth}{\textwidth}%
  \setlength{\linewidth}{\textwidth}%
  \input{Fig_Live_G4_Talking}}
\clearpage

\section*{F. Heterogeneity by type of video exposure}\label{sec:mechanisms}
\renewcommand{\thetable}{F\arabic{table}}
\setcounter{table}{0}
\renewcommand{\thefigure}{F\arabic{figure}}
\setcounter{figure}{0}
{%
  \setstretch{1}%
  \setlength{\abovecaptionskip}{6pt}\setlength{\belowcaptionskip}{2pt}%
  \setlength{\textwidth}{1\fullwidth}%
  \setlength{\columnwidth}{\textwidth}%
  \setlength{\linewidth}{\textwidth}%
  \input{Fig_video_selfStigma}}
\clearpage
{\setstretch{1}\renewcommand{\arraystretch}{1.0}%
  \setlength{\abovecaptionskip}{6pt}\setlength{\belowcaptionskip}{2pt}%
  \begin{fullwidthtables}\input{Table_herovideo_self_stigma}\end{fullwidthtables}}
\clearpage
{\setstretch{1}\renewcommand{\arraystretch}{1.0}%
  \setlength{\abovecaptionskip}{6pt}\setlength{\belowcaptionskip}{2pt}%
  \begin{fullwidthtables}\input{Table_herovideo_social_stigma}\end{fullwidthtables}}
\clearpage
{\setstretch{1}\renewcommand{\arraystretch}{1.0}%
  \setlength{\abovecaptionskip}{6pt}\setlength{\belowcaptionskip}{2pt}%
  \begin{fullwidthtables}\input{Table_Mechanisms}\end{fullwidthtables}}
\clearpage
{\setstretch{1}\renewcommand{\arraystretch}{1.0}%
  \setlength{\abovecaptionskip}{6pt}\setlength{\belowcaptionskip}{2pt}%
  \begin{fullwidthtables}\input{Table_Match_Heterogeneity}\end{fullwidthtables}}
\clearpage
{\setstretch{1}\renewcommand{\arraystretch}{1.0}%
  \setlength{\abovecaptionskip}{6pt}\setlength{\belowcaptionskip}{2pt}%
  \begin{fullwidthtables}\input{sub_analysis_self_stigma}\end{fullwidthtables}}
\clearpage
{\setstretch{1}\renewcommand{\arraystretch}{1.0}%
  \setlength{\abovecaptionskip}{6pt}\setlength{\belowcaptionskip}{2pt}%
  \begin{fullwidthtables}\input{sub_analysis_social_stigma}\end{fullwidthtables}}
\clearpage
\input{Het_Video_ActorSimilarity}
\clearpage

\section*{G. Residual demand for care}
\renewcommand{\thetable}{G\arabic{table}}
\setcounter{table}{0}
{\setstretch{1}\renewcommand{\arraystretch}{1.0}%
  \setlength{\abovecaptionskip}{6pt}\setlength{\belowcaptionskip}{2pt}%
  \begin{fullwidthtables}\input{Table_Residual_Demand_Past12m}\end{fullwidthtables}}
\clearpage
{\setstretch{1}\renewcommand{\arraystretch}{1.0}%
  \setlength{\abovecaptionskip}{6pt}\setlength{\belowcaptionskip}{2pt}%
  \begin{fullwidthtables}\input{Table_Residual_Demand_Past1m}\end{fullwidthtables}}
\clearpage
{\setstretch{1}\renewcommand{\arraystretch}{1.0}%
  \setlength{\abovecaptionskip}{6pt}\setlength{\belowcaptionskip}{2pt}%
  \begin{fullwidthtables}\input{Table_Residual_Demand_3m}\end{fullwidthtables}}
\clearpage

\section*{H. Pooled treatment effect}
\renewcommand{\thetable}{H\arabic{table}}
\setcounter{table}{0}
{\setstretch{1}\renewcommand{\arraystretch}{1.0}%
  \setlength{\abovecaptionskip}{6pt}\setlength{\belowcaptionskip}{2pt}%
  \begin{fullwidthtables}\input{Pool_G1_Norms}\end{fullwidthtables}}
\clearpage

\section*{I. Emotional response and follow-up mental health}
\renewcommand{\thetable}{I\arabic{table}}
\setcounter{table}{0}
{\setstretch{1}\renewcommand{\arraystretch}{1.0}%
  \setlength{\abovecaptionskip}{6pt}\setlength{\belowcaptionskip}{2pt}%
  \begin{fullwidthtables}\input{Emotion_SAM}\end{fullwidthtables}}
\clearpage
{\setstretch{1}\renewcommand{\arraystretch}{1.0}%
  \setlength{\abovecaptionskip}{6pt}\setlength{\belowcaptionskip}{2pt}%
  \begin{fullwidthtables}\input{Table_P15fu_scoreOutcomes}\end{fullwidthtables}}
\clearpage

\section*{J. Corrective information shock}
\renewcommand{\thetable}{J\arabic{table}}
\setcounter{table}{0}
\input{Shock_A_Items}
\clearpage
\input{Shock_B_Composite}
\clearpage

\end{document}

%% file: Tables/Main_G1_Norms.tex
\begin{table}[htbp]\centering\footnotesize
\def\sym#1{\ifmmode^{#1}\else\(^{#1}\)\fi}
\caption{Main Treatment Effects on Stigma Outcomes (SD Units)}\label{tab:main_g1_norms}
\begin{threeparttable}
\begin{tabular}{l*{4}{c}}
\toprule
                    &\multicolumn{2}{c}{Immediate (Full)}       &\multicolumn{2}{c}{Follow-up}              \\\cmidrule(lr){2-3}\cmidrule(lr){4-5}
                    &\multicolumn{1}{c}{(1)}&\multicolumn{1}{c}{(2)}&\multicolumn{1}{c}{(3)}&\multicolumn{1}{c}{(4)}\\
                    &\multicolumn{1}{c}{Self stigma}&\multicolumn{1}{c}{Social stigma}&\multicolumn{1}{c}{Self stigma}&\multicolumn{1}{c}{Social stigma}\\
\midrule
Info Only           &      -0.013         &      -0.023         &      -0.050         &      -0.054         \\
                    &     (0.037)         &     (0.032)         &     (0.040)         &     (0.045)         \\
Video Only          &      -0.106\sym{**} &      -0.003         &      -0.061         &      -0.070\sym{*}  \\
                    &     (0.031)         &     (0.039)         &     (0.040)         &     (0.035)         \\
Both                &      -0.026         &       0.070         &      -0.036         &      -0.066         \\
                    &     (0.024)         &     (0.045)         &     (0.047)         &     (0.052)         \\
\midrule
Control mean        &       2.443         &       2.691         &       2.394         &       2.704         \\
Observations        &        4863         &        4863         &        3059         &        3059         \\
\bottomrule
\end{tabular}
\begin{tablenotes}[flushleft]
\item \textit{Notes:} The table reports intention to treat estimates for the information (\emph{Info Only}), testimonial (\emph{Video Only}) and combined (\emph{Both}) arms; the control group is the omitted category. Dependent variables are the self- and social-stigma scores (SSOSH, higher values denote greater stigma), measured immediately after treatment (columns 1--2) and at the follow up one month later (columns 3--4), expressed in control-group standard deviation units; the control mean is on the original 1--5 scale. All regressions include demographic controls and region fixed effects. \emph{Control mean} is the control-group mean of the dependent variable. Standard errors clustered at the CCAA level (17 clusters) are in parentheses. Stars are based on wild cluster bootstrap $p$-values. \sym{*}\,\(p<0.10\), \sym{**}\,\(p<0.05\), \sym{***}\,\(p<0.01\).
\end{tablenotes}
\end{threeparttable}
\end{table}

%% file: Figures/Fig_Main_G1_Norms_z.tex
\begin{figure}[htbp]\centering
\includegraphics[width=\textwidth]{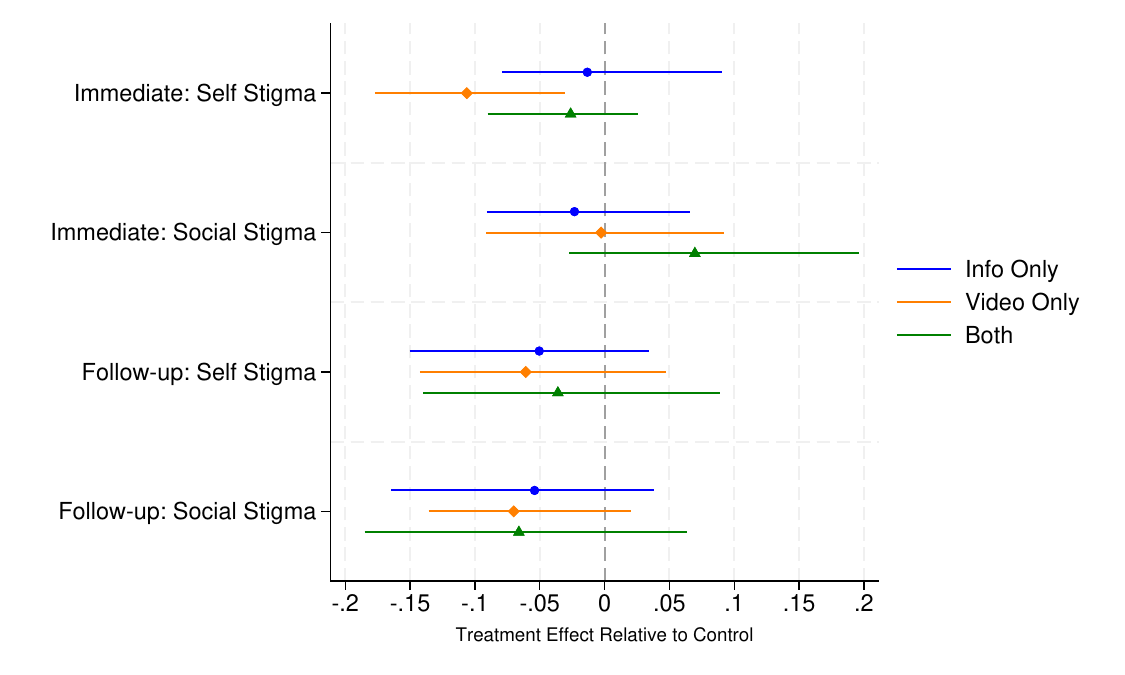}
\begin{minipage}{\textwidth}\vspace{0.5em}\footnotesize
\textit{Notes:} Bars are 95\% confidence intervals from a wild cluster bootstrap over the 17 autonomous communities.
\end{minipage}
\caption{Main Treatment Effects on Stigma Outcomes (SD Units)}
\label{fig:main_g1_norms_z}
\end{figure}

%% file: Tables/Main_G2_HelpSeeking.tex
\begin{table}[htbp]\centering\footnotesize
\def\sym#1{\ifmmode^{#1}\else\(^{#1}\)\fi}
\caption{Main Treatment Effects on Professional Help-Seeking (Follow-Up)}\label{tab:main_g2_helpseeking}
\begin{threeparttable}
\begin{tabular}{l*{6}{c}}
\toprule
                    &\multicolumn{2}{c}{Past 12 Months}         &\multicolumn{2}{c}{Past 1 Month}           &\multicolumn{2}{c}{Future 3 Months}        \\\cmidrule(lr){2-3}\cmidrule(lr){4-5}\cmidrule(lr){6-7}
                    &\multicolumn{1}{c}{(1)}&\multicolumn{1}{c}{(2)}&\multicolumn{1}{c}{(3)}&\multicolumn{1}{c}{(4)}&\multicolumn{1}{c}{(5)}&\multicolumn{1}{c}{(6)}\\
                    &\multicolumn{1}{c}{Psych}&\multicolumn{1}{c}{Nurse/GP}&\multicolumn{1}{c}{Psych}&\multicolumn{1}{c}{Nurse/GP}&\multicolumn{1}{c}{Psych}&\multicolumn{1}{c}{Nurse/GP}\\
\midrule
Info Only           &      -0.008         &       0.002         &      -0.000         &       0.015         &      -0.005         &       0.020         \\
                    &     (0.013)         &     (0.034)         &     (0.010)         &     (0.029)         &     (0.014)         &     (0.014)         \\
Video Only          &       0.039\sym{*}  &       0.034         &       0.046\sym{***}&       0.032\sym{*}  &       0.035         &       0.017         \\
                    &     (0.021)         &     (0.023)         &     (0.013)         &     (0.015)         &     (0.019)         &     (0.014)         \\
Both                &       0.031\sym{*}  &       0.003         &       0.030         &       0.015         &       0.013         &       0.008         \\
                    &     (0.015)         &     (0.021)         &     (0.018)         &     (0.010)         &     (0.020)         &     (0.014)         \\
\midrule
Control mean        &       0.176         &       0.232         &       0.110         &       0.134         &       0.167         &       0.119         \\
Observations        &        2950         &        2928         &        2943         &        2918         &        2556         &        2560         \\
\bottomrule
\end{tabular}
\begin{tablenotes}[flushleft]
\item \textit{Notes:} The table reports intention to treat estimates for the information (\emph{Info Only}), testimonial (\emph{Video Only}) and combined (\emph{Both}) arms; the control group is the omitted category. Dependent variables are indicators for having visited a psychologist or a nurse/GP in the past twelve months and the past month, and for intending to do so in the next three months. All regressions include demographic controls and region fixed effects. \emph{Control mean} is the control-group mean of the dependent variable. Standard errors clustered at the CCAA level (17 clusters) are in parentheses. Stars are based on wild cluster bootstrap $p$-values. \sym{*}\,\(p<0.10\), \sym{**}\,\(p<0.05\), \sym{***}\,\(p<0.01\).
\end{tablenotes}
\end{threeparttable}
\end{table}

%% file: Figures/Fig_Main_G2_HelpSeeking.tex
\begin{figure}[htbp]\centering
\includegraphics[width=\textwidth]{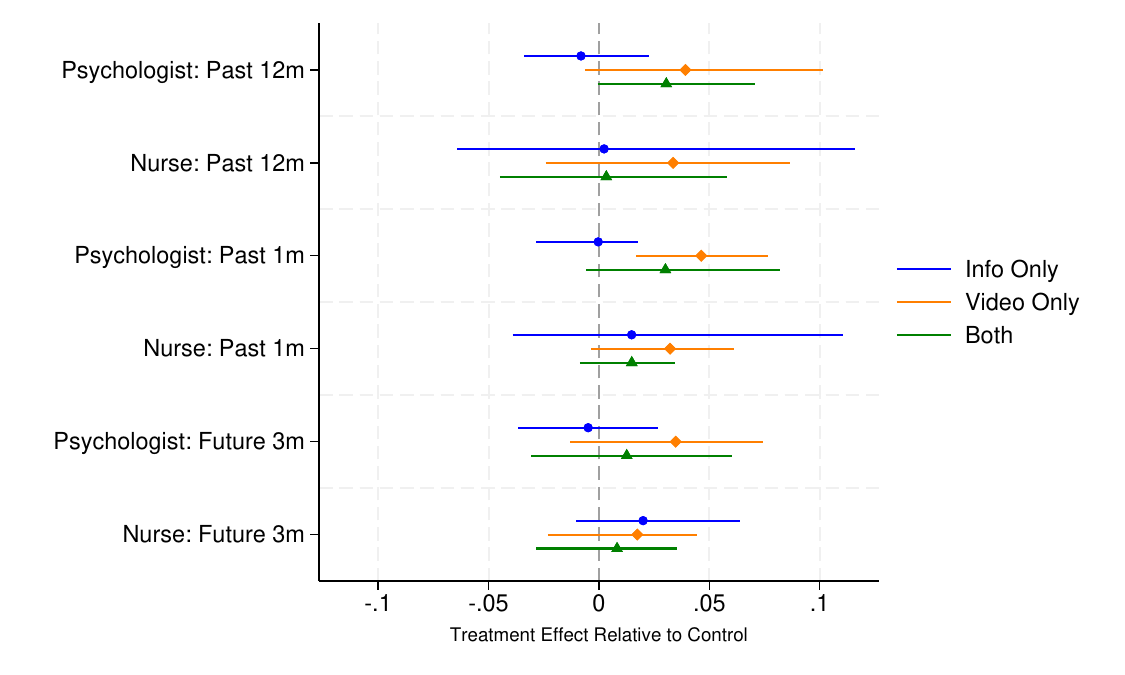}
\begin{minipage}{\textwidth}\vspace{0.5em}\footnotesize
\textit{Notes:} Bars are 95\% confidence intervals from a wild cluster bootstrap over the 17 autonomous communities.
\end{minipage}
\caption{Main Treatment Effects on Professional Help-Seeking (Follow-Up)}
\label{fig:main_g2_helpseeking}
\end{figure}

%% file: Tables/Main_G3_Health.tex
\begin{table}[htbp]\centering\footnotesize
\def\sym#1{\ifmmode^{#1}\else\(^{#1}\)\fi}
\caption{Main Treatment Effects on Self-Assessed Health (Follow-Up)}\label{tab:main_g3_health}
\begin{threeparttable}
\begin{tabular}{l*{2}{c}}
\toprule
                    &\multicolumn{1}{c}{(1)}&\multicolumn{1}{c}{(2)}\\
                    &\multicolumn{1}{c}{Good Physical Health}&\multicolumn{1}{c}{Mental Health Conditions (Any)}\\
\midrule
Info Only           &      -0.004         &      -0.036         \\
                    &     (0.008)         &     (0.025)         \\
Video Only          &      -0.001         &       0.015         \\
                    &     (0.010)         &     (0.025)         \\
Both                &      -0.007         &      -0.024         \\
                    &     (0.007)         &     (0.023)         \\
\midrule
Control mean        &       0.956         &       0.252         \\
Observations        &        3059         &        2982         \\
\bottomrule
\end{tabular}
\begin{tablenotes}[flushleft]
\item \textit{Notes:} The table reports intention to treat estimates for the information (\emph{Info Only}), testimonial (\emph{Video Only}) and combined (\emph{Both}) arms; the control group is the omitted category. Dependent variables are indicators for good self-rated physical health and for any self-reported mental health condition, measured at the follow up one month later. All regressions include demographic controls and region fixed effects. \emph{Control mean} is the control-group mean of the dependent variable. Standard errors clustered at the CCAA level (17 clusters) are in parentheses. Stars are based on wild cluster bootstrap $p$-values. \sym{*}\,\(p<0.10\), \sym{**}\,\(p<0.05\), \sym{***}\,\(p<0.01\).
\end{tablenotes}
\end{threeparttable}
\end{table}

%% file: Figures/Fig_Main_G3_Health.tex
\begin{figure}[htbp]\centering
\includegraphics[width=\textwidth]{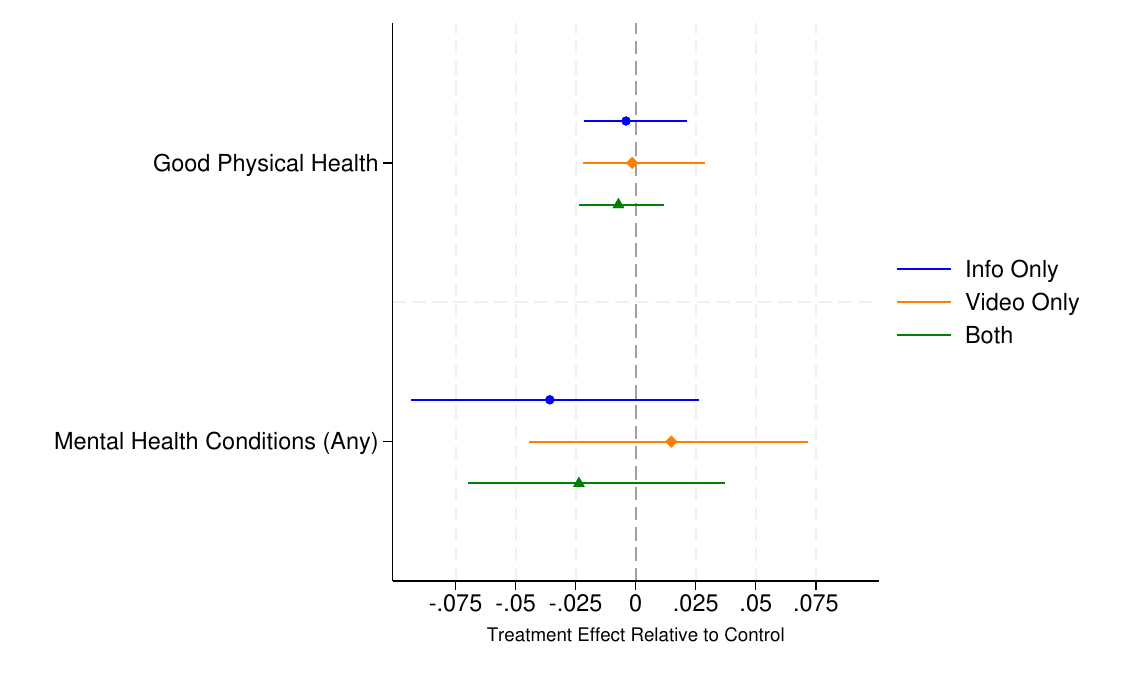}
\begin{minipage}{\textwidth}\vspace{0.5em}\footnotesize
\textit{Notes:} Bars are 95\% confidence intervals from a wild cluster bootstrap over the 17 autonomous communities.
\end{minipage}
\caption{Main Treatment Effects on Self-Assessed Health (Follow-Up)}
\label{fig:main_g3_health}
\end{figure}

%% file: Tables/Main_G4_Talking.tex
\begin{table}[htbp]\centering\scriptsize\setlength{\tabcolsep}{1pt}
\def\sym#1{\ifmmode^{#1}\else\(^{#1}\)\fi}
\caption{Main Treatment Effects on Talking to Others and MH App Use (Follow-Up)}\label{tab:main_g4_talking}
\settowidth{\Lw}{\scriptsize Control mean}\addtolength{\Lw}{3pt}
\setlength{\Cw}{\dimexpr(\textwidth-\Lw)/9-2\tabcolsep\relax}
\begin{threeparttable}
\begin{tabular}{@{}L*{9}{C}@{}}
\toprule
                    &(1)&(2)&(3)&(4)&(5)&(6)&(7)&(8)&(9)\\
                    &Friends&Family&Partner&Colleague&Therapist&Other&Any&Total&MH App\\
\midrule
Info Only           &      -0.026         &      -0.043         &       0.041         &      -0.002         &      -0.008         &       0.005         &       0.016         &      -0.032         &       0.009         \\
                    &     (0.022)         &     (0.022)         &     (0.025)         &     (0.007)         &     (0.013)         &     (0.005)         &     (0.021)         &     (0.048)         &     (0.018)         \\
Video Only          &       0.012         &       0.006         &       0.045\sym{*}  &      -0.000         &       0.026         &       0.011\sym{**} &       0.013         &       0.099\sym{*}  &       0.013         \\
                    &     (0.023)         &     (0.026)         &     (0.024)         &     (0.013)         &     (0.017)         &     (0.005)         &     (0.020)         &     (0.043)         &     (0.013)         \\
Both                &       0.007         &      -0.012         &       0.036         &      -0.007         &      -0.007         &       0.005         &       0.012         &       0.021         &       0.018         \\
                    &     (0.022)         &     (0.027)         &     (0.026)         &     (0.022)         &     (0.013)         &     (0.005)         &     (0.018)         &     (0.056)         &     (0.017)         \\
\midrule
Control mean        &       0.404         &       0.346         &       0.434         &       0.072         &       0.113         &       0.008         &       0.752         &       1.376         &       0.106         \\
Observations        &        3059         &        3059         &        3059         &        3059         &        3059         &        3059         &        3059         &        3059         &        3059         \\
\bottomrule
\end{tabular}
\begin{tablenotes}[flushleft]
\item \textit{Notes:} The table reports intention to treat estimates for the information (\emph{Info Only}), testimonial (\emph{Video Only}) and combined (\emph{Both}) arms; the control group is the omitted category. Dependent variables are indicators for having talked to friends, family, a partner, colleagues, a therapist, or others for support in the last month when feeling sad or stressed (columns 1--6; multiple answers allowed), for having talked to anyone (column 7), the number of contacts (column 8), and use of an online mental health app (column 9), measured at the follow up one month later. All regressions include demographic controls and region fixed effects. \emph{Control mean} is the control-group mean of the dependent variable. Standard errors clustered at the CCAA level (17 clusters) are in parentheses. Stars are based on wild cluster bootstrap $p$-values. \sym{*}\,\(p<0.10\), \sym{**}\,\(p<0.05\), \sym{***}\,\(p<0.01\).
\end{tablenotes}
\end{threeparttable}
\end{table}

%% file: Figures/Fig_Main_G4_Talking.tex
\begin{figure}[htbp]\centering
\includegraphics[width=\textwidth]{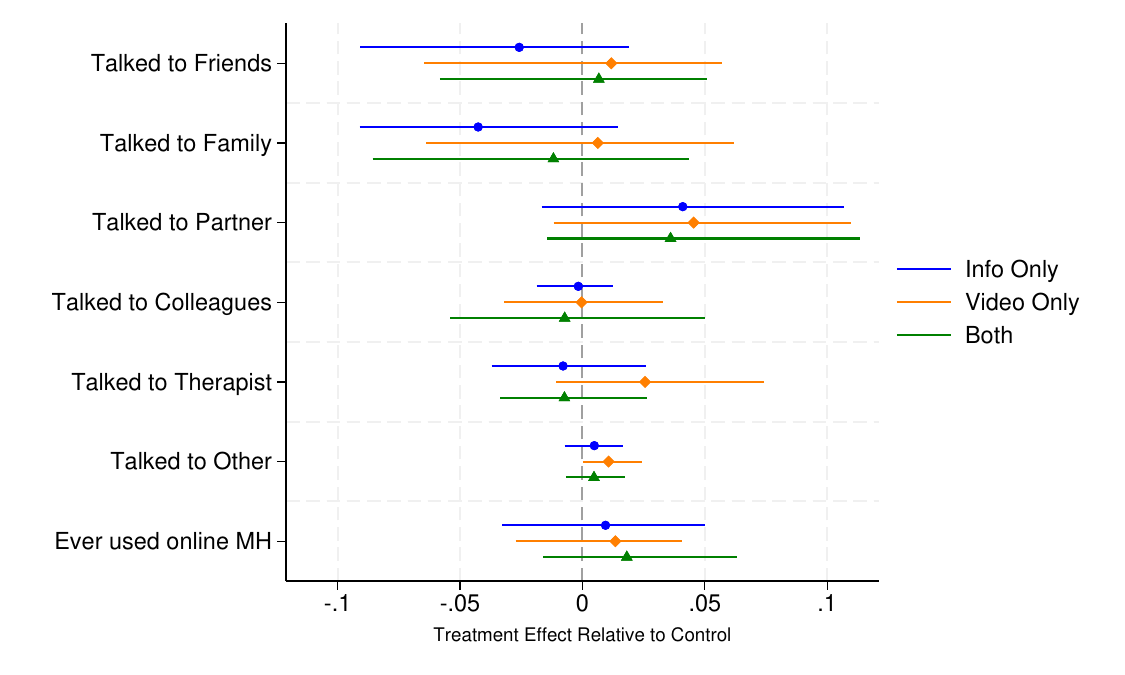}
\begin{minipage}{\textwidth}\vspace{0.5em}\footnotesize
\textit{Notes:} Bars are 95\% confidence intervals from a wild cluster bootstrap over the 17 autonomous communities.
\end{minipage}
\caption{Main Treatment Effects on Talking to Others and MH App Use (Follow-Up)}
\label{fig:main_g4_talking}
\end{figure}

%% file: Tables/Gender_G1_Norms.tex
\begin{table}[htbp]\centering\footnotesize
\def\sym#1{\ifmmode^{#1}\else\(^{#1}\)\fi}
\caption{Gender Heterogeneity — Stigma Outcomes (SD Units)}\label{tab:gender_g1_norms}
\begin{threeparttable}
\begin{tabular}{l*{4}{c}}
\toprule
                    &\multicolumn{2}{c}{Immediate (Full Sample)}&\multicolumn{2}{c}{Follow-up}              \\\cmidrule(lr){2-3}\cmidrule(lr){4-5}
                    &\multicolumn{1}{c}{(1)}&\multicolumn{1}{c}{(2)}&\multicolumn{1}{c}{(3)}&\multicolumn{1}{c}{(4)}\\
                    &\multicolumn{1}{c}{Self stigma}&\multicolumn{1}{c}{Social stigma}&\multicolumn{1}{c}{Self stigma}&\multicolumn{1}{c}{Social stigma}\\
\midrule
Info Only&      -0.034         &       0.091\sym{*}  &      -0.010         &       0.061         \\
                    &     (0.051)         &     (0.050)         &     (0.071)         &     (0.085)         \\
Video Only&      -0.149         &      -0.004         &       0.017         &      -0.052         \\
                    &     (0.083)         &     (0.055)         &     (0.133)         &     (0.077)         \\
Both    &      -0.071         &       0.064         &      -0.045         &       0.008         \\
                    &     (0.036)         &     (0.068)         &     (0.086)         &     (0.102)         \\
Female              &      -0.441\sym{***}&      -0.014         &      -0.279\sym{**} &       0.060         \\
                    &     (0.062)         &     (0.043)         &     (0.107)         &     (0.062)         \\
Info $\times$ Female&       0.032         &      -0.177\sym{***}&      -0.060         &      -0.171         \\
                    &     (0.072)         &     (0.061)         &     (0.095)         &     (0.105)         \\
Video $\times$ Female&       0.066         &       0.002         &      -0.115         &      -0.028         \\
                    &     (0.109)         &     (0.069)         &     (0.172)         &     (0.099)         \\
Both $\times$ Female&       0.069         &       0.009         &       0.011         &      -0.110         \\
                    &     (0.044)         &     (0.075)         &     (0.089)         &     (0.111)         \\
\midrule \multicolumn{5}{l}{\emph{Total effect for Females ($\beta + \gamma$):}} \\
Info, Female        &      -0.002         &-0.086\sym{*}         &      -0.070         &-0.110\sym{*}         \\
                    &     (0.050)         &     (0.042)         &     (0.053)         &     (0.057)         \\
Video, Female       &-0.083\sym{*}         &      -0.002         &      -0.098         &-0.080\sym{*}         \\
                    &     (0.044)         &     (0.049)         &     (0.057)         &     (0.047)         \\
Both, Female        &      -0.001         &       0.073         &      -0.033         &-0.102\sym{*}         \\
                    &     (0.029)         &     (0.051)         &     (0.048)         &     (0.056)         \\
Control mean        &       2.443         &       2.691         &       2.394         &       2.704         \\
Observations        &        4863         &        4863         &        3059         &        3059         \\
\bottomrule
\end{tabular}
\begin{tablenotes}[flushleft]
\item \textit{Notes:} The table reports intention to treat estimates for the information (\emph{Info Only}), testimonial (\emph{Video Only}) and combined (\emph{Both}) arms; the control group is the omitted category. Dependent variables are the self- and social-stigma scores (SSOSH, higher values denote greater stigma), measured immediately after treatment (columns 1--2) and at the follow up one month later (columns 3--4), expressed in control-group standard deviation units; the control mean is on the original 1--5 scale. Reference group: male. Lower-panel entries are total effects (main effect plus interaction). All regressions include demographic controls and region fixed effects. \emph{Control mean} is the control-group mean of the dependent variable. Standard errors clustered at the CCAA level (17 clusters) are in parentheses. Stars are based on wild cluster bootstrap $p$-values. \sym{*}\,\(p<0.10\), \sym{**}\,\(p<0.05\), \sym{***}\,\(p<0.01\).
\end{tablenotes}
\end{threeparttable}
\end{table}

%% file: Tables/Gender_G2_HelpSeeking.tex
\begin{table}[htbp]\centering\footnotesize
\def\sym#1{\ifmmode^{#1}\else\(^{#1}\)\fi}
\caption{Gender Heterogeneity — Professional Help-Seeking (Follow-Up)}\label{tab:gender_g2_helpseeking}
\begin{threeparttable}
\begin{tabular}{l*{6}{c}}
\toprule
                    &\multicolumn{2}{c}{Past 12 Months}         &\multicolumn{2}{c}{Past 1 Month}           &\multicolumn{2}{c}{Future 3 Months}        \\\cmidrule(lr){2-3}\cmidrule(lr){4-5}\cmidrule(lr){6-7}
                    &\multicolumn{1}{c}{(1)}&\multicolumn{1}{c}{(2)}&\multicolumn{1}{c}{(3)}&\multicolumn{1}{c}{(4)}&\multicolumn{1}{c}{(5)}&\multicolumn{1}{c}{(6)}\\
                    &\multicolumn{1}{c}{Psych}&\multicolumn{1}{c}{Nurse}&\multicolumn{1}{c}{Psych}&\multicolumn{1}{c}{Nurse}&\multicolumn{1}{c}{Psych}&\multicolumn{1}{c}{Nurse}\\
\midrule
Info Only&      -0.043         &      -0.064\sym{**} &      -0.025         &      -0.018         &      -0.013         &      -0.033         \\
                    &     (0.034)         &     (0.021)         &     (0.024)         &     (0.023)         &     (0.044)         &     (0.021)         \\
Video Only&      -0.030         &      -0.041         &       0.007         &       0.004         &       0.007         &      -0.010         \\
                    &     (0.034)         &     (0.035)         &     (0.020)         &     (0.021)         &     (0.028)         &     (0.018)         \\
Both    &      -0.018         &      -0.047         &      -0.000         &       0.018         &      -0.014         &      -0.010         \\
                    &     (0.025)         &     (0.033)         &     (0.021)         &     (0.019)         &     (0.024)         &     (0.016)         \\
Female              &       0.014         &       0.014         &       0.027         &       0.028         &       0.038         &       0.019         \\
                    &     (0.040)         &     (0.033)         &     (0.030)         &     (0.021)         &     (0.045)         &     (0.022)         \\
Info $\times$ Female&       0.052         &       0.098\sym{**} &       0.037         &       0.049         &       0.012         &       0.080\sym{**} \\
                    &     (0.050)         &     (0.046)         &     (0.037)         &     (0.042)         &     (0.068)         &     (0.033)         \\
Video $\times$ Female&       0.102         &       0.111\sym{***}&       0.058         &       0.042         &       0.042         &       0.041         \\
                    &     (0.059)         &     (0.039)         &     (0.041)         &     (0.026)         &     (0.040)         &     (0.028)         \\
Both $\times$ Female&       0.071\sym{*}  &       0.075         &       0.045\sym{*}  &      -0.003         &       0.040\sym{*}  &       0.029         \\
                    &     (0.033)         &     (0.049)         &     (0.022)         &     (0.028)         &     (0.020)         &     (0.026)         \\
\midrule \multicolumn{7}{l}{\emph{Total effect for Females ($\beta + \gamma$):}} \\
Info, Female        &       0.009         &       0.035         &       0.012         &       0.031         &      -0.001         &0.047\sym{**}         \\
                    &     (0.022)         &     (0.045)         &     (0.018)         &     (0.039)         &     (0.030)         &     (0.020)         \\
Video, Female       &0.072\sym{*}         &0.070\sym{**}         &0.065\sym{**}         &0.046\sym{*}         &       0.049         &       0.031         \\
                    &     (0.035)         &     (0.025)         &     (0.024)         &     (0.019)         &     (0.026)         &     (0.020)         \\
Both, Female        &0.053\sym{**}         &       0.028         &0.045\sym{**}         &       0.014         &       0.026         &       0.018         \\
                    &     (0.018)         &     (0.029)         &     (0.020)         &     (0.015)         &     (0.021)         &     (0.019)         \\
Control mean        &       0.176         &       0.232         &       0.110         &       0.134         &       0.167         &       0.119         \\
Observations        &        2950         &        2928         &        2943         &        2918         &        2556         &        2560         \\
\bottomrule
\end{tabular}
\begin{tablenotes}[flushleft]
\item \textit{Notes:} The table reports intention to treat estimates for the information (\emph{Info Only}), testimonial (\emph{Video Only}) and combined (\emph{Both}) arms; the control group is the omitted category. Dependent variables are indicators for having visited a psychologist or a nurse/GP in the past twelve months and the past month, and for intending to do so in the next three months. Reference group: male. Lower-panel entries are total effects (main effect plus interaction). All regressions include demographic controls and region fixed effects. \emph{Control mean} is the control-group mean of the dependent variable. Standard errors clustered at the CCAA level (17 clusters) are in parentheses. Stars are based on wild cluster bootstrap $p$-values. \sym{*}\,\(p<0.10\), \sym{**}\,\(p<0.05\), \sym{***}\,\(p<0.01\).
\end{tablenotes}
\end{threeparttable}
\end{table}

%% file: Tables/Gender_G3_Health.tex
\begin{table}[htbp]\centering\footnotesize
\def\sym#1{\ifmmode^{#1}\else\(^{#1}\)\fi}
\caption{Gender Heterogeneity — Self-Assessed Health (Follow-Up)}\label{tab:gender_g3_health}
\begin{threeparttable}
\begin{tabular}{l*{2}{c}}
\toprule
                    &\multicolumn{1}{c}{(1)}&\multicolumn{1}{c}{(2)}\\
                    &\multicolumn{1}{c}{Good Physical Health}&\multicolumn{1}{c}{Mental Health Conditions (Any)}\\
\midrule
Info Only&      -0.017         &      -0.035         \\
                    &     (0.023)         &     (0.035)         \\
Video Only&      -0.017         &      -0.025         \\
                    &     (0.011)         &     (0.026)         \\
Both    &      -0.017         &      -0.032         \\
                    &     (0.013)         &     (0.027)         \\
Female              &       0.001         &       0.068\sym{*}  \\
                    &     (0.016)         &     (0.025)         \\
Info $\times$ Female&       0.019         &      -0.001         \\
                    &     (0.029)         &     (0.033)         \\
Video $\times$ Female&       0.023         &       0.059\sym{***}\\
                    &     (0.013)         &     (0.017)         \\
Both $\times$ Female&       0.015         &       0.013         \\
                    &     (0.017)         &     (0.033)         \\
\midrule \multicolumn{3}{l}{\emph{Total effect for Females ($\beta + \gamma$):}} \\
Info, Female        &       0.002         &      -0.036         \\
                    &     (0.012)         &     (0.026)         \\
Video, Female       &       0.006         &       0.034         \\
                    &     (0.011)         &     (0.026)         \\
Both, Female        &      -0.002         &      -0.019         \\
                    &     (0.010)         &     (0.027)         \\
Control mean        &       0.956         &       0.252         \\
Observations        &        3059         &        2982         \\
\bottomrule
\end{tabular}
\begin{tablenotes}[flushleft]
\item \textit{Notes:} The table reports intention to treat estimates for the information (\emph{Info Only}), testimonial (\emph{Video Only}) and combined (\emph{Both}) arms; the control group is the omitted category. Dependent variables are indicators for good self-rated physical health and for any self-reported mental health condition, measured at the follow up one month later. Reference group: male. Lower-panel entries are total effects (main effect plus interaction). All regressions include demographic controls and region fixed effects. \emph{Control mean} is the control-group mean of the dependent variable. Standard errors clustered at the CCAA level (17 clusters) are in parentheses. Stars are based on wild cluster bootstrap $p$-values. \sym{*}\,\(p<0.10\), \sym{**}\,\(p<0.05\), \sym{***}\,\(p<0.01\).
\end{tablenotes}
\end{threeparttable}
\end{table}

%% file: Tables/Gender_G4_Talking.tex
\begin{table}[htbp]\centering\scriptsize\setlength{\tabcolsep}{1pt}
\def\sym#1{\ifmmode^{#1}\else\(^{#1}\)\fi}
\caption{Gender Heterogeneity — Talking to Others and MH App Use (Follow-Up)}\label{tab:gender_g4_talking}
\settowidth{\Lw}{\scriptsize Video $\times$ Female}\addtolength{\Lw}{3pt}
\setlength{\Cw}{\dimexpr(\textwidth-\Lw)/9-2\tabcolsep\relax}
\begin{threeparttable}
\begin{tabular}{@{}L*{9}{C}@{}}
\toprule
                    &(1)&(2)&(3)&(4)&(5)&(6)&(7)&(8)&(9)\\
                    &Friends&Family&Partner&Colleague&Therapist&Other&Any&Total&MH App\\
\midrule
Info Only&      -0.018         &      -0.089         &       0.051         &      -0.022         &      -0.037         &      -0.001         &       0.008         &      -0.116         &       0.007         \\
                    &     (0.053)         &     (0.046)         &     (0.040)         &     (0.025)         &     (0.027)         &     (0.009)         &     (0.043)         &     (0.115)         &     (0.030)         \\
Video Only&       0.053         &      -0.013         &       0.043         &       0.018         &      -0.008         &       0.007         &       0.029         &       0.101         &       0.022         \\
                    &     (0.045)         &     (0.038)         &     (0.031)         &     (0.030)         &     (0.017)         &     (0.008)         &     (0.021)         &     (0.059)         &     (0.032)         \\
Both    &       0.001         &      -0.011         &       0.002         &       0.001         &      -0.048\sym{**} &       0.008         &       0.022         &      -0.046         &       0.045         \\
                    &     (0.037)         &     (0.019)         &     (0.029)         &     (0.031)         &     (0.018)         &     (0.010)         &     (0.028)         &     (0.055)         &     (0.028)         \\
Female              &       0.128\sym{**} &       0.028         &       0.106\sym{**} &      -0.026         &       0.005         &      -0.002         &       0.122\sym{***}&       0.239\sym{***}&       0.020         \\
                    &     (0.047)         &     (0.036)         &     (0.040)         &     (0.025)         &     (0.028)         &     (0.006)         &     (0.026)         &     (0.101)         &     (0.026)         \\
Info $\times$ Female&      -0.011         &       0.069         &      -0.015         &       0.029         &       0.044         &       0.008         &       0.012         &       0.125         &       0.003         \\
                    &     (0.061)         &     (0.044)         &     (0.044)         &     (0.034)         &     (0.047)         &     (0.009)         &     (0.047)         &     (0.126)         &     (0.048)         \\
Video $\times$ Female&      -0.060         &       0.028         &       0.004         &      -0.027         &       0.050         &       0.005         &      -0.023         &      -0.000         &      -0.013         \\
                    &     (0.048)         &     (0.042)         &     (0.062)         &     (0.030)         &     (0.035)         &     (0.009)         &     (0.024)         &     (0.060)         &     (0.047)         \\
Both $\times$ Female&       0.008         &      -0.001         &       0.050         &      -0.012         &       0.060\sym{**} &      -0.005         &      -0.015         &       0.099         &      -0.040         \\
                    &     (0.051)         &     (0.039)         &     (0.040)         &     (0.026)         &     (0.021)         &     (0.010)         &     (0.035)         &     (0.083)         &     (0.030)         \\
\midrule \multicolumn{10}{l}{\emph{Total effect for Females ($\beta + \gamma$):}} \\
Info, Female        &      -0.030         &      -0.020         &       0.036         &       0.008         &       0.007         &       0.008         &       0.020         &       0.009         &       0.010         \\
                    &     (0.023)         &     (0.017)         &     (0.029)         &     (0.012)         &     (0.025)         &     (0.005)         &     (0.022)         &     (0.046)         &     (0.028)         \\
Video, Female       &      -0.007         &       0.016         &       0.047         &      -0.009         &       0.042         &0.012\sym{**}         &       0.006         &0.100\sym{*}         &       0.009         \\
                    &     (0.024)         &     (0.030)         &     (0.040)         &     (0.009)         &     (0.026)         &     (0.006)         &     (0.024)         &     (0.047)         &     (0.021)         \\
Both, Female        &       0.009         &      -0.012         &       0.052         &      -0.011         &       0.012         &       0.003         &       0.007         &       0.053         &       0.006         \\
                    &     (0.030)         &     (0.037)         &     (0.032)         &     (0.021)         &     (0.015)         &     (0.006)         &     (0.023)         &     (0.074)         &     (0.018)         \\
Control mean        &       0.404         &       0.346         &       0.434         &       0.072         &       0.113         &       0.008         &       0.752         &       1.376         &       0.106         \\
Observations        &        3059         &        3059         &        3059         &        3059         &        3059         &        3059         &        3059         &        3059         &        3059         \\
\bottomrule
\end{tabular}
\begin{tablenotes}[flushleft]
\item \textit{Notes:} The table reports intention to treat estimates for the information (\emph{Info Only}), testimonial (\emph{Video Only}) and combined (\emph{Both}) arms; the control group is the omitted category. Dependent variables are indicators for having talked to friends, family, a partner, colleagues, a therapist, or others for support in the last month when feeling sad or stressed (columns 1--6; multiple answers allowed), for having talked to anyone (column 7), the number of contacts (column 8), and use of an online mental health app (column 9), measured at the follow up one month later. Reference group: male. Lower-panel entries are total effects (main effect plus interaction). All regressions include demographic controls and region fixed effects. \emph{Control mean} is the control-group mean of the dependent variable. Standard errors clustered at the CCAA level (17 clusters) are in parentheses. Stars are based on wild cluster bootstrap $p$-values. \sym{*}\,\(p<0.10\), \sym{**}\,\(p<0.05\), \sym{***}\,\(p<0.01\).
\end{tablenotes}
\end{threeparttable}
\end{table}

%% file: Figures/Fig_Gen_G1_Norms_z.tex
\begin{figure}[htbp]\centering
\includegraphics[width=\textwidth]{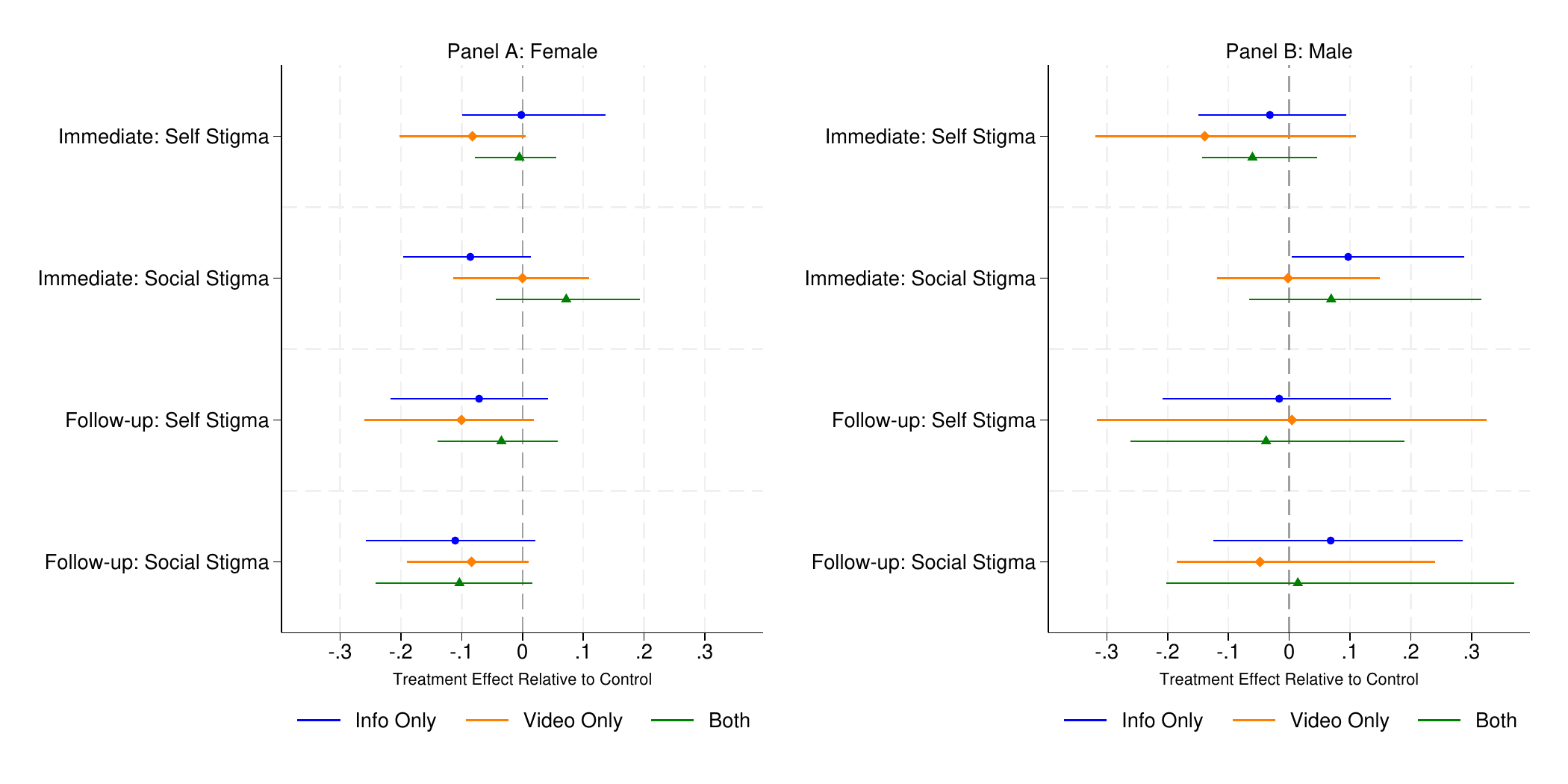}
\begin{minipage}{\textwidth}\vspace{0.5em}\footnotesize
\textit{Notes:} Bars are 95\% confidence intervals from a wild cluster bootstrap over the 17 autonomous communities. Each panel is one subgroup
\end{minipage}
\caption{Gender Heterogeneity — Stigma Outcomes (SD Units)}
\label{fig:gen_g1_norms_z}
\end{figure}

%% file: Figures/Fig_Gen_G2_HelpSeeking.tex
\begin{figure}[htbp]\centering
\includegraphics[width=\textwidth]{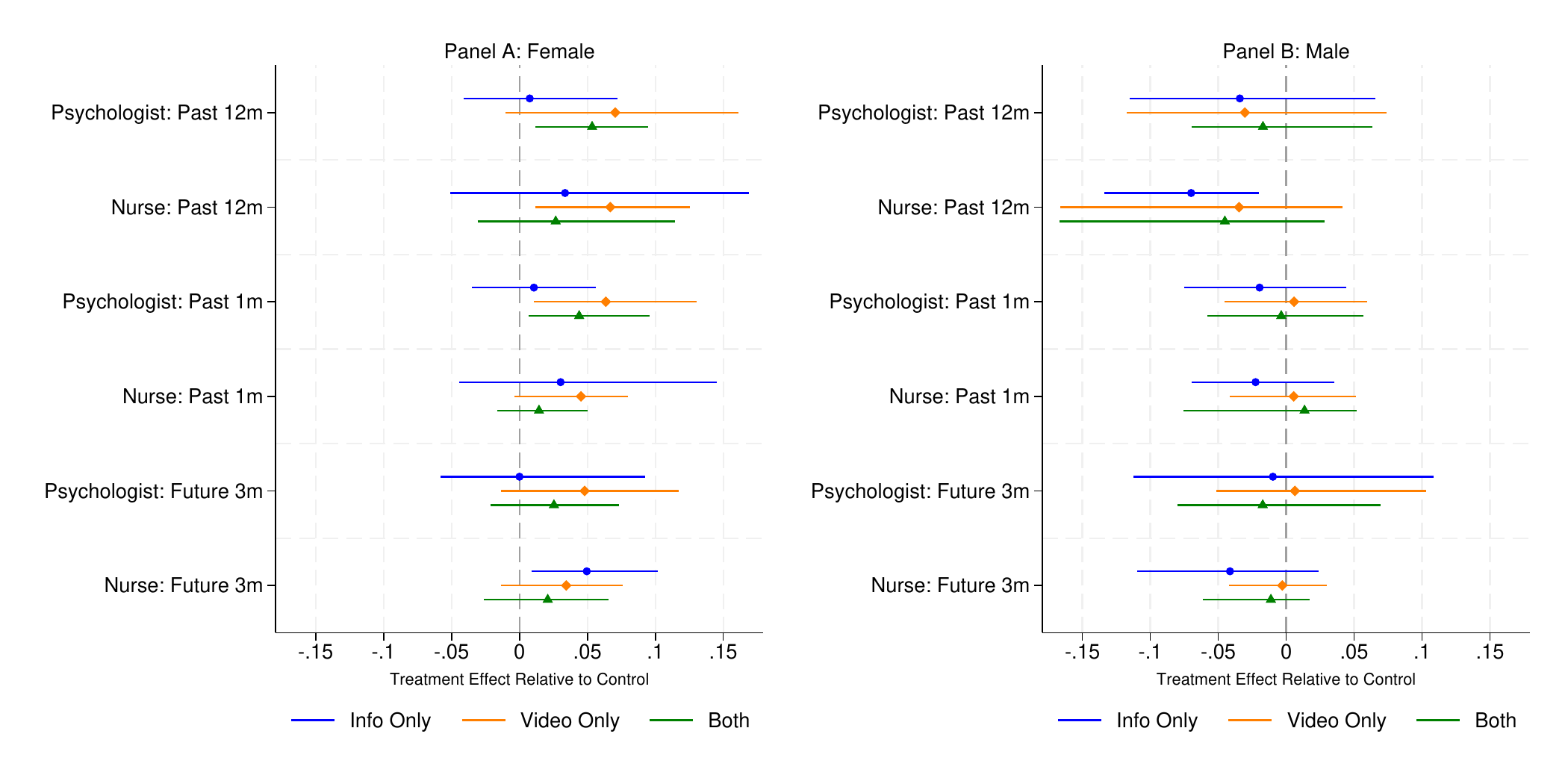}
\begin{minipage}{\textwidth}\vspace{0.5em}\footnotesize
\textit{Notes:} Bars are 95\% confidence intervals from a wild cluster bootstrap over the 17 autonomous communities. Each panel is one subgroup
\end{minipage}
\caption{Gender Heterogeneity — Professional Help-Seeking (Follow-Up)}
\label{fig:gen_g2_helpseeking}
\end{figure}

%% file: Figures/Fig_Gen_G3_Health.tex
\begin{figure}[htbp]\centering
\includegraphics[width=\textwidth]{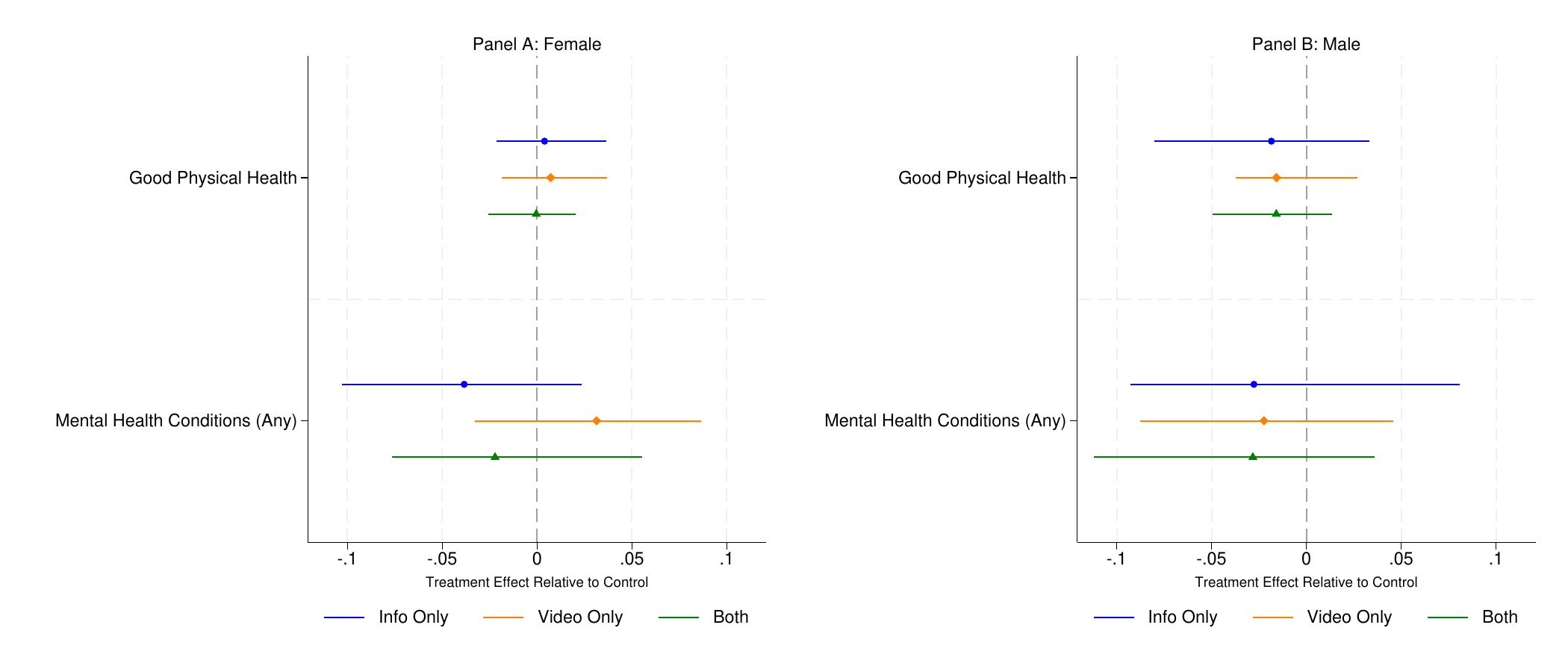}
\begin{minipage}{\textwidth}\vspace{0.5em}\footnotesize
\textit{Notes:} Bars are 95\% confidence intervals from a wild cluster bootstrap over the 17 autonomous communities. Each panel is one subgroup
\end{minipage}
\caption{Gender Heterogeneity — Self-Assessed Health (Follow-Up)}
\label{fig:gen_g3_health}
\end{figure}

%% file: Figures/Fig_Gen_G4_Talking.tex
\begin{figure}[htbp]\centering
\includegraphics[width=\textwidth]{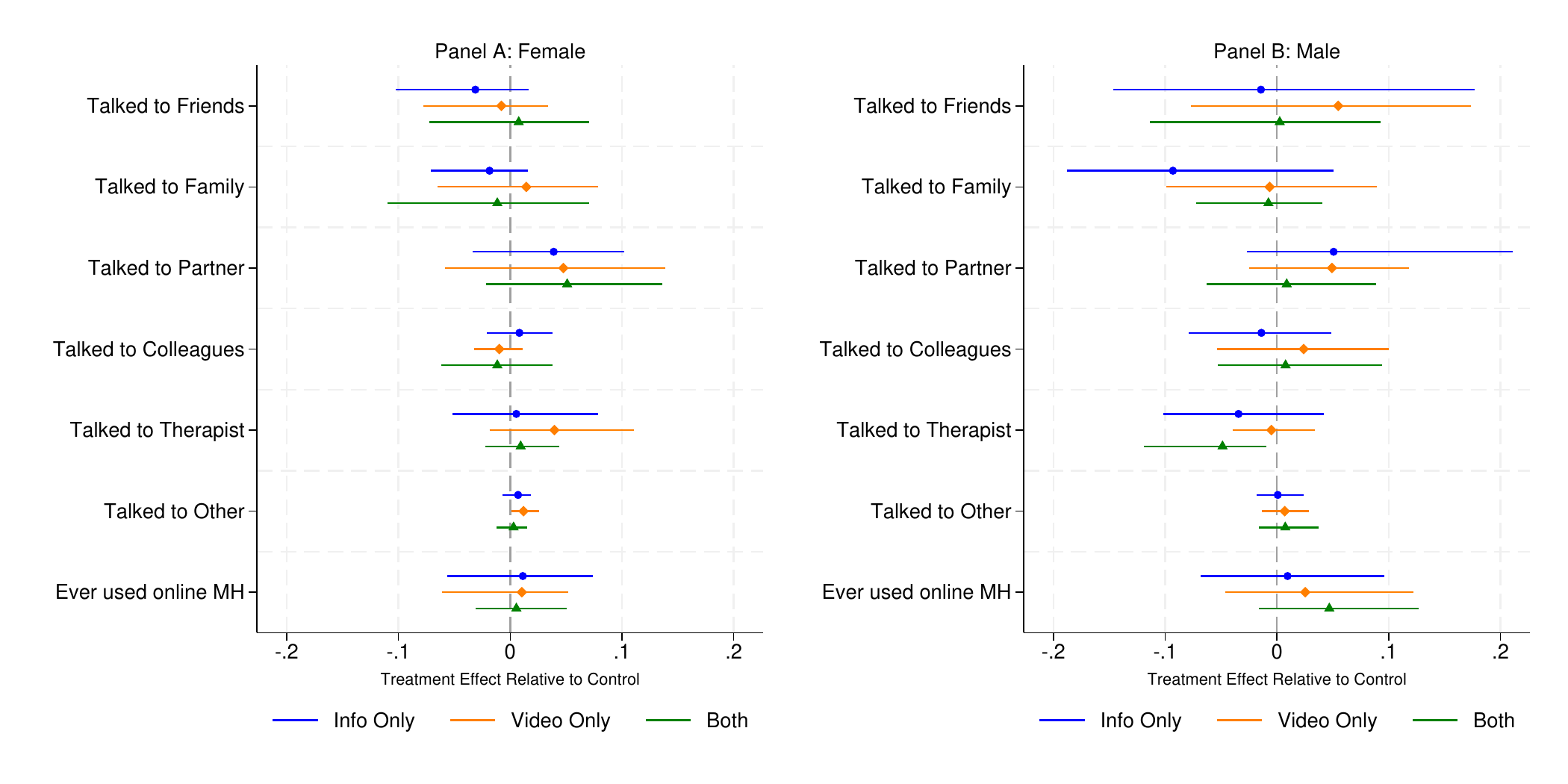}
\begin{minipage}{\textwidth}\vspace{0.5em}\footnotesize
\textit{Notes:} Bars are 95\% confidence intervals from a wild cluster bootstrap over the 17 autonomous communities. Each panel is one subgroup
\end{minipage}
\caption{Gender Heterogeneity — Talking to Others and MH App Use (Follow-Up)}
\label{fig:gen_g4_talking}
\end{figure}

%% file: Tables/Bal_A_Demographics.tex
\begin{table}[htbp]\centering\footnotesize
\caption{Baseline Characteristics: Demographics and Activity}\label{tab:bal_a_demographics}

\setlength{\tabcolsep}{3pt}
\begin{tabular*}{\textwidth}{@{\extracolsep{\fill}}>{\raggedright\arraybackslash}p{0.30\textwidth}cccccccc}
\toprule
 & \multicolumn{4}{c}{Group means} & & \multicolumn{3}{c}{Difference from control} \\
\cmidrule(lr){2-5}\cmidrule(lr){7-9}
 & Control & Info Only & Video Only & Both & Obs & Info Only & Video Only & Both \\
 & (1) & (2) & (3) & (4) & & (2)$-$(1) & (3)$-$(1) & (4)$-$(1) \\
\midrule
\multicolumn{9}{l}{\textit{Demographics}} \\
Female & 0.644 & 0.644 & 0.643 & 0.644 & 5,001 & 0.000 & -0.001 & 0.000 \\
 &  &  &  &  &  & (0.850) & (0.850) & (0.850) \\
Age & 27.448 & 27.097 & 27.528 & 27.489 & 5,001 & -0.352* & 0.080 & 0.040 \\
 &  &  &  &  &  & (0.050) & (0.800) & (0.750) \\
Tertiary education & 0.592 & 0.570 & 0.573 & 0.588 & 5,001 & -0.023*** & -0.020 & -0.005 \\
 &  &  &  &  &  & (0.000) & (0.300) & (0.800) \\
Spanish nationality & 0.923 & 0.912 & 0.912 & 0.919 & 4,954 & -0.011 & -0.011 & -0.005 \\
 &  &  &  &  &  & (0.200) & (0.100) & (0.650) \\
\addlinespace
\multicolumn{9}{l}{\textit{Living arrangement}} \\
Lives with partner & 0.434 & 0.400 & 0.432 & 0.416 & 5,001 & -0.034 & -0.002 & -0.018 \\
 &  &  &  &  &  & (0.350) & (0.950) & (0.450) \\
Lives with friends & 0.054 & 0.066 & 0.062 & 0.054 & 5,001 & 0.012 & 0.008 & -0.000 \\
 &  &  &  &  &  & (0.300) & (0.900) & (0.850) \\
Lives with relatives & 0.431 & 0.462 & 0.428 & 0.435 & 5,001 & 0.032 & -0.003 & 0.004 \\
 &  &  &  &  &  & (0.400) & (0.850) & (0.850) \\
Other living arrangement & 0.109 & 0.099 & 0.096 & 0.107 & 5,001 & -0.010 & -0.013*** & -0.002 \\
 &  &  &  &  &  & (0.250) & (0.000) & (0.850) \\
\addlinespace
\multicolumn{9}{l}{\textit{Study and work}} \\
Currently studying & 0.363 & 0.349 & 0.348 & 0.373 & 5,001 & -0.014 & -0.015 & 0.010 \\
 &  &  &  &  &  & (0.600) & (0.750) & (0.500) \\
Currently working & 0.680 & 0.677 & 0.701 & 0.677 & 5,001 & -0.003 & 0.021 & -0.003 \\
 &  &  &  &  &  & (0.850) & (0.250) & (0.700) \\
Hours worked per week (workers only) & 34.953 & 35.616 & 35.254 & 35.319 & 3,414 & 0.663* & 0.301 & 0.366 \\
 &  &  &  &  &  & (0.050) & (0.650) & (0.600) \\
\bottomrule
\end{tabular*}
\par\vspace{0.5em}
\begin{minipage}{\textwidth}\footnotesize
\textit{Notes:} Columns (1)--(4) report group means. \textit{Obs} is the number of respondents with a valid answer for that row; it differs across rows because respondents could answer \textit{don't know} or decline to answer any individual item. The last three columns report the difference between each treatment arm and the control group, with the $p$ value of the difference in parentheses underneath. Standard errors clustered at the CCAA level (17 clusters) are in parentheses. Stars are based on wild cluster bootstrap $p$-values. \sym{*}\,\(p<0.10\), \sym{**}\,\(p<0.05\), \sym{***}\,\(p<0.01\).
\end{minipage}
\end{table}

%% file: Tables/Bal_B_Health.tex
\begin{table}[htbp]\centering\footnotesize
\caption{Baseline Characteristics: Health}\label{tab:bal_b_health}

\setlength{\tabcolsep}{3pt}
\begin{tabular*}{\textwidth}{@{\extracolsep{\fill}}>{\raggedright\arraybackslash}p{0.30\textwidth}cccccccc}
\toprule
 & \multicolumn{4}{c}{Group means} & & \multicolumn{3}{c}{Difference from control} \\
\cmidrule(lr){2-5}\cmidrule(lr){7-9}
 & Control & Info Only & Video Only & Both & Obs & Info Only & Video Only & Both \\
 & (1) & (2) & (3) & (4) & & (2)$-$(1) & (3)$-$(1) & (4)$-$(1) \\
\midrule
\multicolumn{9}{l}{\textit{General health and activity limitation}} \\
General health (1=very bad, 5=very good) & 3.832 & 3.869 & 3.750 & 3.734 & 4,906 & 0.037 & -0.082*** & -0.098* \\
 &  &  &  &  &  & (0.450) & (0.000) & (0.050) \\
Chronic illness & 0.204 & 0.148 & 0.214 & 0.171 & 4,805 & -0.056* & 0.010 & -0.033* \\
 &  &  &  &  &  & (0.050) & (0.450) & (0.050) \\
Diagnosed illness, last 12m & 0.322 & 0.282 & 0.286 & 0.338 & 944 & -0.040 & -0.036 & 0.016 \\
 &  &  &  &  &  & (0.250) & (0.400) & (0.600) \\
Limited by health (last 6m) & 0.254 & 0.231 & 0.292 & 0.287 & 4,619 & -0.023 & 0.038*** & 0.033*** \\
 &  &  &  &  &  & (0.300) & (0.000) & (0.000) \\
Limited: physical only & 0.106 & 0.099 & 0.119 & 0.117 & 4,564 & -0.007 & 0.012 & 0.011 \\
 &  &  &  &  &  & (0.350) & (0.400) & (0.500) \\
Limited: mental only & 0.064 & 0.055 & 0.078 & 0.071 & 4,564 & -0.009 & 0.014 & 0.007 \\
 &  &  &  &  &  & (0.400) & (0.200) & (0.600) \\
Limited: both & 0.075 & 0.067 & 0.087 & 0.089 & 4,564 & -0.007 & 0.013 & 0.015 \\
 &  &  &  &  &  & (0.800) & (0.200) & (0.150) \\
\addlinespace
\multicolumn{9}{l}{\textit{Conditions suffered in the last 12 months}} \\
Chronic allergies & 0.259 & 0.242 & 0.248 & 0.226 & 4,708 & -0.017 & -0.011 & -0.033*** \\
 &  &  &  &  &  & (0.400) & (0.400) & (0.000) \\
Asthma & 0.126 & 0.108 & 0.127 & 0.112 & 4,778 & -0.019* & 0.001 & -0.015 \\
 &  &  &  &  &  & (0.050) & (0.850) & (0.200) \\
Chronic skin problems & 0.130 & 0.136 & 0.151 & 0.143 & 4,720 & 0.006 & 0.021 & 0.013 \\
 &  &  &  &  &  & (0.400) & (0.200) & (0.400) \\
Depression & 0.174 & 0.161 & 0.222 & 0.188 & 4,226 & -0.013 & 0.049*** & 0.014 \\
 &  &  &  &  &  & (0.300) & (0.000) & (0.200) \\
Chronic anxiety & 0.198 & 0.179 & 0.216 & 0.212 & 4,404 & -0.019 & 0.018 & 0.014 \\
 &  &  &  &  &  & (0.200) & (0.250) & (0.700) \\
Other mental health problem & 0.101 & 0.111 & 0.133 & 0.109 & 4,459 & 0.010 & 0.032* & 0.007 \\
 &  &  &  &  &  & (0.250) & (0.050) & (0.400) \\
Migraine & 0.304 & 0.282 & 0.329 & 0.321 & 4,740 & -0.022 & 0.025 & 0.017 \\
 &  &  &  &  &  & (0.400) & (0.400) & (0.500) \\
\addlinespace
\multicolumn{9}{l}{\textit{Depressive symptoms}} \\
PHQ-9 score (0-27) & 7.061 & 7.040 & 7.528 & 7.408 & 3,852 & -0.021 & 0.466 & 0.347 \\
 &  &  &  &  &  & (0.700) & (0.100) & (0.150) \\
\bottomrule
\end{tabular*}
\par\vspace{0.5em}
\begin{minipage}{\textwidth}\footnotesize
\textit{Notes:} Columns (1)--(4) report group means. \textit{Obs} is the number of respondents with a valid answer for that row; it differs across rows because respondents could answer \textit{don't know} or decline to answer any individual item. The last three columns report the difference between each treatment arm and the control group, with the $p$ value of the difference in parentheses underneath. Standard errors clustered at the CCAA level (17 clusters) are in parentheses. Stars are based on wild cluster bootstrap $p$-values. \sym{*}\,\(p<0.10\), \sym{**}\,\(p<0.05\), \sym{***}\,\(p<0.01\).
\end{minipage}
\end{table}

%% file: Tables/Bal_C_HelpSeeking.tex
\begin{table}[htbp]\centering\footnotesize
\caption{Baseline Characteristics: Social Support and Professional Visits}\label{tab:bal_c_helpseeking}

\setlength{\tabcolsep}{3pt}
\begin{tabular*}{\textwidth}{@{\extracolsep{\fill}}>{\raggedright\arraybackslash}p{0.30\textwidth}cccccccc}
\toprule
 & \multicolumn{4}{c}{Group means} & & \multicolumn{3}{c}{Difference from control} \\
\cmidrule(lr){2-5}\cmidrule(lr){7-9}
 & Control & Info Only & Video Only & Both & Obs & Info Only & Video Only & Both \\
 & (1) & (2) & (3) & (4) & & (2)$-$(1) & (3)$-$(1) & (4)$-$(1) \\
\midrule
\multicolumn{9}{l}{\textit{Talked to for support when feeling sad or stressed (last month)}} \\
Friends & 0.400 & 0.377 & 0.369 & 0.358 & 5,001 & -0.023*** & -0.031 & -0.042*** \\
 &  &  &  &  &  & (0.000) & (0.100) & (0.000) \\
Family & 0.329 & 0.317 & 0.340 & 0.325 & 5,001 & -0.012 & 0.011 & -0.004 \\
 &  &  &  &  &  & (0.400) & (0.600) & (0.700) \\
Partner & 0.426 & 0.412 & 0.446 & 0.453 & 5,001 & -0.014 & 0.020 & 0.027 \\
 &  &  &  &  &  & (0.550) & (0.250) & (0.200) \\
Colleagues & 0.064 & 0.083 & 0.078 & 0.078 & 5,001 & 0.019 & 0.014 & 0.014 \\
 &  &  &  &  &  & (0.150) & (0.250) & (0.300) \\
Therapist & 0.099 & 0.098 & 0.130 & 0.099 & 5,001 & -0.002 & 0.031*** & -0.000 \\
 &  &  &  &  &  & (0.800) & (0.000) & (0.950) \\
No one & 0.178 & 0.179 & 0.177 & 0.181 & 5,001 & 0.001 & -0.001 & 0.004 \\
 &  &  &  &  &  & (0.850) & (0.950) & (0.800) \\
Other & 0.015 & 0.015 & 0.015 & 0.010 & 5,001 & -0.000 & -0.000 & -0.005 \\
 &  &  &  &  &  & (0.700) & (0.850) & (0.350) \\
Did not feel sad or stressed & 0.074 & 0.078 & 0.061 & 0.073 & 5,001 & 0.004 & -0.014 & -0.001 \\
 &  &  &  &  &  & (0.550) & (0.200) & (0.850) \\
\addlinespace
\multicolumn{9}{l}{\textit{Visited in the last 12 months}} \\
Physiotherapist & 0.286 & 0.260 & 0.277 & 0.307 & 4,823 & -0.027* & -0.009 & 0.020 \\
 &  &  &  &  &  & (0.050) & (0.550) & (0.300) \\
Psychologist or psychiatrist & 0.204 & 0.201 & 0.240 & 0.217 & 4,837 & -0.002 & 0.036*** & 0.014 \\
 &  &  &  &  &  & (0.650) & (0.000) & (0.300) \\
Nurse or midwife & 0.308 & 0.310 & 0.323 & 0.320 & 4,835 & 0.002 & 0.016 & 0.012 \\
 &  &  &  &  &  & (0.950) & (0.550) & (0.550) \\
\bottomrule
\end{tabular*}
\par\vspace{0.5em}
\begin{minipage}{\textwidth}\footnotesize
\textit{Notes:} Columns (1)--(4) report group means. \textit{Obs} is the number of respondents with a valid answer for that row; it differs across rows because respondents could answer \textit{don't know} or decline to answer any individual item. The last three columns report the difference between each treatment arm and the control group, with the $p$ value of the difference in parentheses underneath. Standard errors clustered at the CCAA level (17 clusters) are in parentheses. Stars are based on wild cluster bootstrap $p$-values. \sym{*}\,\(p<0.10\), \sym{**}\,\(p<0.05\), \sym{***}\,\(p<0.01\).
\end{minipage}
\end{table}

%% file: Tables/Bal_D_CareUse.tex
\begin{table}[htbp]\centering\footnotesize
\caption{Baseline Characteristics: Medication and Unmet Medical Need}\label{tab:bal_d_careuse}

\setlength{\tabcolsep}{3pt}
\begin{tabular*}{\textwidth}{@{\extracolsep{\fill}}>{\raggedright\arraybackslash}p{0.30\textwidth}cccccccc}
\toprule
 & \multicolumn{4}{c}{Group means} & & \multicolumn{3}{c}{Difference from control} \\
\cmidrule(lr){2-5}\cmidrule(lr){7-9}
 & Control & Info Only & Video Only & Both & Obs & Info Only & Video Only & Both \\
 & (1) & (2) & (3) & (4) & & (2)$-$(1) & (3)$-$(1) & (4)$-$(1) \\
\midrule
\multicolumn{9}{l}{\textit{Medication consumed in the last two weeks}} \\
Cold or flu & 0.184 & 0.175 & 0.194 & 0.202 & 5,001 & -0.009 & 0.009 & 0.018 \\
 &  &  &  &  &  & (0.650) & (0.150) & (0.450) \\
Pain relief & 0.327 & 0.335 & 0.346 & 0.339 & 5,001 & 0.008 & 0.019 & 0.011 \\
 &  &  &  &  &  & (0.500) & (0.350) & (0.550) \\
Fever reducing & 0.092 & 0.092 & 0.086 & 0.106 & 5,001 & -0.000 & -0.006 & 0.014 \\
 &  &  &  &  &  & (0.950) & (0.750) & (0.550) \\
Tranquilizers, sleeping pills & 0.122 & 0.110 & 0.128 & 0.123 & 5,001 & -0.012 & 0.006 & 0.001 \\
 &  &  &  &  &  & (0.200) & (0.600) & (0.900) \\
Antidepressants, stimulants & 0.059 & 0.062 & 0.074 & 0.065 & 5,001 & 0.002 & 0.014* & 0.005 \\
 &  &  &  &  &  & (0.450) & (0.050) & (0.750) \\
Weight loss & 0.025 & 0.025 & 0.026 & 0.018 & 5,001 & -0.000 & 0.002 & -0.007 \\
 &  &  &  &  &  & (0.950) & (0.650) & (0.100) \\
Amphetamines & 0.009 & 0.011 & 0.018 & 0.013 & 5,001 & 0.002 & 0.009 & 0.004*** \\
 &  &  &  &  &  & (0.900) & (0.250) & (0.000) \\
Natural or herbal & 0.135 & 0.106 & 0.108 & 0.124 & 5,001 & -0.029*** & -0.027 & -0.011 \\
 &  &  &  &  &  & (0.000) & (0.100) & (0.350) \\
Other & 0.070 & 0.064 & 0.059 & 0.060 & 5,001 & -0.006 & -0.011 & -0.011 \\
 &  &  &  &  &  & (0.650) & (0.200) & (0.350) \\
\addlinespace
\multicolumn{9}{l}{\textit{Unmet medical need}} \\
Delayed or lacking medical care & 0.272 & 0.274 & 0.268 & 0.288 & 5,001 & 0.001 & -0.004 & 0.016 \\
 &  &  &  &  &  & (0.750) & (0.900) & (0.400) \\
Could not afford: health care & 0.006 & 0.006 & 0.010 & 0.010 & 4,989 & -0.001 & 0.003 & 0.004 \\
 &  &  &  &  &  & (0.700) & (0.600) & (0.250) \\
Could not afford: dental care & 0.012 & 0.010 & 0.013 & 0.016 & 4,994 & -0.002 & 0.001 & 0.004 \\
 &  &  &  &  &  & (0.700) & (0.950) & (0.300) \\
Could not afford: medication & 0.003 & 0.006 & 0.006 & 0.007 & 4,986 & 0.003 & 0.003 & 0.004 \\
 &  &  &  &  &  & (0.150) & (0.250) & (0.150) \\
Could not afford: mental health care & 0.015 & 0.010 & 0.020 & 0.015 & 4,987 & -0.006 & 0.005 & 0.000 \\
 &  &  &  &  &  & (0.150) & (0.400) & (0.950) \\
Waiting list: health care & 0.057 & 0.055 & 0.076 & 0.065 & 4,919 & -0.003 & 0.019* & 0.007 \\
 &  &  &  &  &  & (0.600) & (0.050) & (0.300) \\
Waiting list: dental care & 0.040 & 0.028 & 0.051 & 0.048 & 4,957 & -0.012 & 0.011 & 0.008 \\
 &  &  &  &  &  & (0.250) & (0.300) & (0.350) \\
Waiting list: medication & 0.019 & 0.015 & 0.032 & 0.022 & 4,927 & -0.004 & 0.014*** & 0.003 \\
 &  &  &  &  &  & (0.300) & (0.000) & (0.250) \\
Waiting list: mental health care & 0.046 & 0.046 & 0.061 & 0.067 & 4,919 & 0.000 & 0.015 & 0.022*** \\
 &  &  &  &  &  & (0.900) & (0.150) & (0.000) \\
\bottomrule
\end{tabular*}
\par\vspace{0.5em}
\begin{minipage}{\textwidth}\footnotesize
\textit{Notes:} Columns (1)--(4) report group means. \textit{Obs} is the number of respondents with a valid answer for that row; it differs across rows because respondents could answer \textit{don't know} or decline to answer any individual item. The last three columns report the difference between each treatment arm and the control group, with the $p$ value of the difference in parentheses underneath. Standard errors clustered at the CCAA level (17 clusters) are in parentheses. Stars are based on wild cluster bootstrap $p$-values. \sym{*}\,\(p<0.10\), \sym{**}\,\(p<0.05\), \sym{***}\,\(p<0.01\).
\end{minipage}
\end{table}

%% file: Tables/Bal_E_MediaLifestyle.tex
\begin{table}[htbp]\centering\footnotesize
\caption{Baseline Characteristics: Social Media, Workplace and Lifestyle}\label{tab:bal_e_medialifestyle}

\setlength{\tabcolsep}{3pt}
\begin{tabular*}{\textwidth}{@{\extracolsep{\fill}}>{\raggedright\arraybackslash}p{0.30\textwidth}cccccccc}
\toprule
 & \multicolumn{4}{c}{Group means} & & \multicolumn{3}{c}{Difference from control} \\
\cmidrule(lr){2-5}\cmidrule(lr){7-9}
 & Control & Info Only & Video Only & Both & Obs & Info Only & Video Only & Both \\
 & (1) & (2) & (3) & (4) & & (2)$-$(1) & (3)$-$(1) & (4)$-$(1) \\
\midrule
\multicolumn{9}{l}{\textit{Social media and online services}} \\
Social media use (1=none, 6=4h+ per day) & 3.651 & 3.674 & 3.698 & 3.663 & 5,001 & 0.023 & 0.047 & 0.012 \\
 &  &  &  &  &  & (0.600) & (0.400) & (0.950) \\
Has ever used online MH services & 0.108 & 0.110 & 0.126 & 0.138 & 5,001 & 0.002 & 0.018 & 0.030*** \\
 &  &  &  &  &  & (0.950) & (0.200) & (0.000) \\
Negative feelings from social media (1-5) & 2.589 & 2.608 & 2.653 & 2.646 & 4,825 & 0.019 & 0.064*** & 0.057 \\
 &  &  &  &  &  & (0.400) & (0.000) & (0.200) \\
\addlinespace
\multicolumn{9}{l}{\textit{Workplace}} \\
Employer takes positive steps & 0.424 & 0.422 & 0.435 & 0.423 & 3,716 & -0.002 & 0.011 & -0.001 \\
 &  &  &  &  &  & (0.750) & (0.600) & (0.700) \\
Employer supports mental health (1-5) & 3.307 & 3.266 & 3.283 & 3.210 & 5,001 & -0.042 & -0.024 & -0.097 \\
 &  &  &  &  &  & (0.250) & (0.350) & (0.100) \\
Encouraged to talk openly (1-5) & 3.149 & 3.121 & 3.143 & 3.091 & 5,001 & -0.028 & -0.006 & -0.058 \\
 &  &  &  &  &  & (0.400) & (0.900) & (0.150) \\
Would feel safe telling boss (1-5) & 2.986 & 3.023 & 3.022 & 2.938 & 5,001 & 0.038 & 0.037 & -0.048 \\
 &  &  &  &  &  & (0.400) & (0.550) & (0.350) \\
\addlinespace
\multicolumn{9}{l}{\textit{Lifestyle}} \\
Smoking (1=never, 4=daily) & 1.536 & 1.527 & 1.622 & 1.524 & 4,865 & -0.009 & 0.086* & -0.011 \\
 &  &  &  &  &  & (0.600) & (0.050) & (0.750) \\
Alcohol frequency (1=never, 9=daily) & 3.972 & 3.983 & 4.008 & 3.888 & 4,806 & 0.010 & 0.036 & -0.084 \\
 &  &  &  &  &  & (0.900) & (0.550) & (0.550) \\
Binge drinking (1=never, 9=daily) & 2.777 & 2.757 & 2.790 & 2.642 & 4,731 & -0.020 & 0.012 & -0.136*** \\
 &  &  &  &  &  & (0.700) & (0.900) & (0.000) \\
Days of exercise per week & 3.399 & 3.276 & 3.225 & 3.239 & 3,885 & -0.123 & -0.174*** & -0.160*** \\
 &  &  &  &  &  & (0.400) & (0.000) & (0.000) \\
\bottomrule
\end{tabular*}
\par\vspace{0.5em}
\begin{minipage}{\textwidth}\footnotesize
\textit{Notes:} Columns (1)--(4) report group means. \textit{Obs} is the number of respondents with a valid answer for that row; it differs across rows because respondents could answer \textit{don't know} or decline to answer any individual item. The last three columns report the difference between each treatment arm and the control group, with the $p$ value of the difference in parentheses underneath. Standard errors clustered at the CCAA level (17 clusters) are in parentheses. Stars are based on wild cluster bootstrap $p$-values. \sym{*}\,\(p<0.10\), \sym{**}\,\(p<0.05\), \sym{***}\,\(p<0.01\).
\end{minipage}
\end{table}

%% file: Tables/Att_Attrition.tex
\begin{table}[htbp]\centering\footnotesize
\caption{Attrition and the Composition of the Follow-Up Sample}\label{tab:att_attrition}

\setlength{\tabcolsep}{3pt}
\begin{tabular*}{\textwidth}{@{\extracolsep{\fill}}>{\raggedright\arraybackslash}p{0.30\textwidth}cccccccc}
\toprule
 & \multicolumn{4}{c}{Group means} & & \multicolumn{3}{c}{Difference from control} \\
\cmidrule(lr){2-5}\cmidrule(lr){7-9}
 & Control & Info Only & Video Only & Both & Obs & Info Only & Video Only & Both \\
 & (1) & (2) & (3) & (4) & & (2)$-$(1) & (3)$-$(1) & (4)$-$(1) \\
\midrule
\multicolumn{9}{l}{\textit{Attrition rate (full sample)}} \\
Attrited (not observed at follow up) & 0.389 & 0.376 & 0.370 & 0.360 & 5,001 & -0.013 & -0.020 & -0.029 \\
 &  &  &  &  &  & (0.700) & (0.500) & (0.100) \\
\addlinespace
\multicolumn{9}{l}{\textit{Pre-determined characteristics of the follow up sample}} \\
Female & 0.666 & 0.671 & 0.685 & 0.687 & 3,132 & 0.005 & 0.019 & 0.021 \\
 &  &  &  &  &  & (0.700) & (0.600) & (0.300) \\
Age & 28.440 & 28.053 & 28.423 & 28.481 & 3,132 & -0.388* & -0.018 & 0.040 \\
 &  &  &  &  &  & (0.050) & (0.750) & (0.700) \\
Tertiary education & 0.637 & 0.635 & 0.646 & 0.640 & 3,132 & -0.002 & 0.009 & 0.003 \\
 &  &  &  &  &  & (0.950) & (0.500) & (0.900) \\
Spanish nationality & 0.938 & 0.955 & 0.937 & 0.942 & 3,107 & 0.017 & -0.000 & 0.004 \\
 &  &  &  &  &  & (0.100) & (0.750) & (0.750) \\
\bottomrule
\end{tabular*}
\par\vspace{0.5em}
\begin{minipage}{\textwidth}\footnotesize
\textit{Notes:} Columns (1)--(4) report group means. The upper panel uses the full Round 1 sample; the lower panel is restricted to participants observed at the follow up one month later, which is why \textit{Obs} differs between the two panels. Within the lower panel it differs across rows because a few respondents declined to answer an individual item. The last three columns report the difference between each treatment arm and the control group, with the $p$ value of the difference in parentheses underneath. Standard errors clustered at the CCAA level (17 clusters) are in parentheses. Stars are based on wild cluster bootstrap $p$-values. \sym{*}\,\(p<0.10\), \sym{**}\,\(p<0.05\), \sym{***}\,\(p<0.01\).
\end{minipage}
\end{table}

%% file: Tables/Att_C_SelfStigma.tex
\begin{table}[htbp]\centering\footnotesize
\def\sym#1{\ifmmode^{#1}\else\(^{#1}\)\fi}
\caption{Attrition and Effects on Self Stigma (SD Units)}\label{tab:att_c_selfstigma}
\begin{threeparttable}
\begin{tabular}{l*{4}{c}}
\toprule
                    &\multicolumn{3}{c}{Immediate (Round 1)}                          &\multicolumn{1}{c}{Follow-up (1 month)}\\\cmidrule(lr){2-4}\cmidrule(lr){5-5}
                    &\multicolumn{1}{c}{(1)}&\multicolumn{1}{c}{(2)}&\multicolumn{1}{c}{(3)}&\multicolumn{1}{c}{(4)}\\
                    &\multicolumn{1}{c}{All}&\multicolumn{1}{c}{Stayers}&\multicolumn{1}{c}{Attriters}&\multicolumn{1}{c}{Stayers}\\
\midrule
Info Only           &      -0.013         &       0.032         &      -0.099         &      -0.019         \\
                    &     (0.037)         &     (0.046)         &     (0.069)         &     (0.037)         \\
Video Only          &      -0.106\sym{**} &      -0.092\sym{**} &      -0.152\sym{*}  &      -0.074         \\
                    &     (0.031)         &     (0.032)         &     (0.062)         &     (0.038)         \\
Both                &      -0.026         &      -0.007         &      -0.075         &      -0.033         \\
                    &     (0.024)         &     (0.051)         &     (0.041)         &     (0.048)         \\
\midrule
Control Mean        &       2.443         &       2.409         &       2.497         &       2.394         \\
Observations        &        4863         &        3045         &        1818         &        3045         \\
\bottomrule
\end{tabular}
\begin{tablenotes}[flushleft]
\item \textit{Notes:} Columns (1)--(3) use the Round 1 measure, which is observed for attriters and non-attriters alike; column (4) uses the follow-up measure one month later, on the same participants as column (2). Standard errors clustered at the CCAA level (17 clusters) are in parentheses. Stars are based on wild cluster bootstrap $p$-values. \sym{*}\,\(p<0.10\), \sym{**}\,\(p<0.05\), \sym{***}\,\(p<0.01\).
\end{tablenotes}
\end{threeparttable}
\end{table}

%% file: Tables/Lee_T1_StigmaVisits_z.tex
\begin{table}[htbp]\centering\footnotesize
\caption{Lee Bounds: Stigma Outcomes and Professional Help-Seeking (Follow-Up)}\label{tab:lee_t1_stigmavisits_z}
\setlength{\tabcolsep}{4pt}
\sbox0{%
\begin{tabular}{l*{8}{c}}
\toprule
& \multicolumn{2}{c}{Stigma} & \multicolumn{6}{c}{Professional Help-Seeking} \\ \cmidrule(lr){2-3}\cmidrule(lr){4-9}
 & \multicolumn{1}{c}{Self} & \multicolumn{1}{c}{Social} & \multicolumn{1}{c}{Psych 12m} & \multicolumn{1}{c}{Nurse 12m} & \multicolumn{1}{c}{Psych 1m} & \multicolumn{1}{c}{Nurse 1m} & \multicolumn{1}{c}{Psych Fut} & \multicolumn{1}{c}{Nurse Fut} \\
\midrule
\multicolumn{9}{l}{\textit{Panel: Info Only vs Control}} \\
\addlinespace
Treated & -0.055 & -0.062 & -0.009 & 0.003 & -0.001 & 0.019 & -0.003 & 0.025 \\
 & [0.038] & [0.045] & [0.015] & [0.035] & [0.011] & [0.029] & [0.014] & [0.015] \\
Treated (Lower bound) & -0.079 & -0.074 & -0.028 & -0.006 & -0.023 & 0.008 & -0.053 & -0.039 \\
 & [0.053] & [0.068] & [0.022] & [0.033] & [0.026] & [0.027] & [0.034] & [0.040] \\
Treated (Upper bound) & 0.029 & 0.011 & -0.000 & 0.005 & 0.004 & 0.016 & 0.001 & 0.022 \\
 & [0.063] & [0.056] & [0.010] & [0.030] & [0.010] & [0.028] & [0.017] & [0.017] \\
Observations (ITT) & 1,506 & 1,506 & 1,454 & 1,440 & 1,451 & 1,434 & 1,248 & 1,278 \\
Observations (Lee bounds) & 1,527 & 1,527 & 1,457 & 1,455 & 1,455 & 1,451 & 1,232 & 1,259 \\
\midrule
\multicolumn{9}{l}{\textit{Panel: Video Only vs Control}} \\
\addlinespace
Treated & -0.061 & -0.071* & 0.041* & 0.033 & 0.046*** & 0.031* & 0.034 & 0.017 \\
 & [0.039] & [0.035] & [0.020] & [0.021] & [0.013] & [0.015] & [0.019] & [0.013] \\
Treated (Lower bound) & -0.129* & -0.116* & 0.016 & 0.023 & 0.021 & 0.017 & -0.017 & 0.002 \\
 & [0.072] & [0.059] & [0.035] & [0.025] & [0.026] & [0.020] & [0.026] & [0.023] \\
Treated (Upper bound) & 0.023 & 0.012 & 0.052** & 0.042* & 0.056*** & 0.037** & 0.053** & 0.017 \\
 & [0.066] & [0.054] & [0.023] & [0.024] & [0.014] & [0.017] & [0.023] & [0.018] \\
Observations (ITT) & 1,516 & 1,516 & 1,463 & 1,450 & 1,460 & 1,446 & 1,259 & 1,250 \\
Observations (Lee bounds) & 1,527 & 1,527 & 1,457 & 1,455 & 1,455 & 1,451 & 1,232 & 1,259 \\
\midrule
\multicolumn{9}{l}{\textit{Panel: Both vs Control}} \\
\addlinespace
Treated & -0.028 & -0.060 & 0.032* & 0.004 & 0.032* & 0.017* & 0.016 & 0.010 \\
 & [0.044] & [0.051] & [0.016] & [0.021] & [0.019] & [0.009] & [0.020] & [0.014] \\
Treated (Lower bound) & -0.118* & -0.185** & -0.002 & -0.035 & -0.005 & -0.030 & -0.048 & -0.041 \\
 & [0.058] & [0.064] & [0.025] & [0.026] & [0.029] & [0.021] & [0.031] & [0.028] \\
Treated (Upper bound) & 0.057 & 0.041 & 0.043** & 0.019 & 0.040** & 0.024** & 0.032 & 0.012 \\
 & [0.091] & [0.066] & [0.016] & [0.020] & [0.019] & [0.011] & [0.025] & [0.017] \\
Observations (ITT) & 1,527 & 1,527 & 1,465 & 1,470 & 1,462 & 1,466 & 1,261 & 1,270 \\
Observations (Lee bounds) & 1,528 & 1,528 & 1,458 & 1,456 & 1,456 & 1,452 & 1,233 & 1,260 \\
\bottomrule
\end{tabular}}
\makebox[\textwidth][c]{\usebox0}
\par\vspace{0.5em}
\makebox[\textwidth][c]{\begin{minipage}{\wd0}
\textit{Notes:} Each panel compares one treatment arm to Control; standard errors in brackets. Stigma columns are in control-group SD units, help seeking columns are raw probabilities. \textit{Treated} is the main specification ITT (baseline controls; SEs clustered at the CCAA level, 17 clusters; stars from wild cluster bootstrap $p$ values). The Lee (2009) bound estimates are calculated by trimming observations from either the treatment or control group, whichever has the lower rate of missing data, in order to equalize the missing rate across groups; the lower bound trims that group's highest outcome respondents and the upper bound its lowest. Bounds use the treatment indicator only, with SEs from a pairs cluster bootstrap over CCAAs and stars from $t(16)$. \textit{Observations (ITT)} is the ITT sample; \textit{Observations (Lee bounds)} is the responding sample after trimming. Standard errors in brackets. Stars for \emph{Treated} are based on wild cluster bootstrap $p$-values and stars for the bounds on $t(16)$. \sym{*}\,\(p<0.10\), \sym{**}\,\(p<0.05\), \sym{***}\,\(p<0.01\).
\end{minipage}}
\end{table}

%% file: Tables/Lee_T1_StigmaVisits_F_z.tex
\begin{table}[htbp]\centering\footnotesize
\caption{Lee Bounds: Stigma Outcomes and Professional Help-Seeking (Follow-Up), Women}\label{tab:lee_t1_stigmavisits_f_z}
\setlength{\tabcolsep}{4pt}
\sbox0{%
\begin{tabular}{l*{8}{c}}
\toprule
& \multicolumn{2}{c}{Stigma} & \multicolumn{6}{c}{Professional Help-Seeking} \\ \cmidrule(lr){2-3}\cmidrule(lr){4-9}
 & \multicolumn{1}{c}{Self} & \multicolumn{1}{c}{Social} & \multicolumn{1}{c}{Psych 12m} & \multicolumn{1}{c}{Nurse 12m} & \multicolumn{1}{c}{Psych 1m} & \multicolumn{1}{c}{Nurse 1m} & \multicolumn{1}{c}{Psych Fut} & \multicolumn{1}{c}{Nurse Fut} \\
\midrule
\multicolumn{9}{l}{\textit{Panel: Info Only vs Control}} \\
\addlinespace
Treated & -0.081 & -0.118* & 0.007 & 0.032 & 0.011 & 0.036 & 0.007 & 0.058** \\
 & [0.054] & [0.060] & [0.026] & [0.045] & [0.019] & [0.039] & [0.031] & [0.020] \\
Treated (Lower bound) & -0.082 & -0.125 & -0.015 & 0.028 & -0.017 & 0.028 & -0.068 & -0.025 \\
 & [0.086] & [0.096] & [0.030] & [0.044] & [0.034] & [0.043] & [0.043] & [0.054] \\
Treated (Upper bound) & 0.031 & -0.034 & 0.018 & 0.041 & 0.016 & 0.035 & 0.010 & 0.050* \\
 & [0.070] & [0.058] & [0.019] & [0.040] & [0.016] & [0.040] & [0.029] & [0.024] \\
Observations (ITT) & 1,012 & 1,012 & 983 & 968 & 981 & 963 & 829 & 853 \\
Observations (Lee bounds) & 1,017 & 1,017 & 981 & 975 & 979 & 973 & 809 & 833 \\
\midrule
\multicolumn{9}{l}{\textit{Panel: Video Only vs Control}} \\
\addlinespace
Treated & -0.106* & -0.085* & 0.072* & 0.064** & 0.061** & 0.044* & 0.047 & 0.031 \\
 & [0.062] & [0.047] & [0.035] & [0.024] & [0.026] & [0.018] & [0.031] & [0.019] \\
Treated (Lower bound) & -0.204** & -0.184** & 0.033 & 0.037 & 0.022 & 0.008 & -0.035 & -0.029 \\
 & [0.090] & [0.079] & [0.046] & [0.035] & [0.038] & [0.028] & [0.029] & [0.037] \\
Treated (Upper bound) & 0.044 & 0.071 & 0.094** & 0.084*** & 0.082*** & 0.053** & 0.079** & 0.031 \\
 & [0.101] & [0.073] & [0.033] & [0.026] & [0.023] & [0.022] & [0.034] & [0.026] \\
Observations (ITT) & 1,027 & 1,027 & 997 & 984 & 994 & 981 & 843 & 845 \\
Observations (Lee bounds) & 1,016 & 1,016 & 980 & 974 & 978 & 972 & 808 & 832 \\
\midrule
\multicolumn{9}{l}{\textit{Panel: Both vs Control}} \\
\addlinespace
Treated & -0.018 & -0.088 & 0.057** & 0.028 & 0.045** & 0.016 & 0.030 & 0.025 \\
 & [0.044] & [0.058] & [0.020] & [0.028] & [0.021] & [0.015] & [0.021] & [0.020] \\
Treated (Lower bound) & -0.173** & -0.222** & -0.002 & -0.039 & -0.018 & -0.062** & -0.072** & -0.072* \\
 & [0.065] & [0.076] & [0.029] & [0.037] & [0.035] & [0.025] & [0.033] & [0.035] \\
Treated (Upper bound) & 0.217** & 0.099 & 0.077*** & 0.055* & 0.061*** & 0.032* & 0.061** & 0.028 \\
 & [0.082] & [0.065] & [0.019] & [0.026] & [0.020] & [0.016] & [0.027] & [0.023] \\
Observations (ITT) & 1,037 & 1,037 & 1,003 & 1,005 & 1,001 & 1,003 & 849 & 859 \\
Observations (Lee bounds) & 1,017 & 1,017 & 981 & 975 & 979 & 973 & 809 & 833 \\
\bottomrule
\end{tabular}}
\makebox[\textwidth][c]{\usebox0}
\par\vspace{0.5em}
\makebox[\textwidth][c]{\begin{minipage}{\wd0}
\textit{Notes:} Each panel compares one treatment arm to Control; standard errors in brackets. Stigma columns are in control-group SD units, help seeking columns are raw probabilities. \textit{Treated} is the main specification ITT (baseline controls; SEs clustered at the CCAA level, 17 clusters; stars from wild cluster bootstrap $p$ values). The Lee (2009) bound estimates are calculated by trimming observations from either the treatment or control group, whichever has the lower rate of missing data, in order to equalize the missing rate across groups; the lower bound trims that group's highest outcome respondents and the upper bound its lowest. Bounds use the treatment indicator only, with SEs from a pairs cluster bootstrap over CCAAs and stars from $t(16)$. \textit{Observations (ITT)} is the ITT sample; \textit{Observations (Lee bounds)} is the responding sample after trimming. Standard errors in brackets. Stars for \emph{Treated} are based on wild cluster bootstrap $p$-values and stars for the bounds on $t(16)$. \sym{*}\,\(p<0.10\), \sym{**}\,\(p<0.05\), \sym{***}\,\(p<0.01\).
\end{minipage}}
\end{table}

%% file: Tables/Lee_T1_StigmaVisits_M_z.tex
\begin{table}[htbp]\centering\footnotesize
\caption{Lee Bounds: Stigma Outcomes and Professional Help-Seeking (Follow-Up), Men}\label{tab:lee_t1_stigmavisits_m_z}
\setlength{\tabcolsep}{4pt}
\sbox0{%
\begin{tabular}{l*{8}{c}}
\toprule
& \multicolumn{2}{c}{Stigma} & \multicolumn{6}{c}{Professional Help-Seeking} \\ \cmidrule(lr){2-3}\cmidrule(lr){4-9}
 & \multicolumn{1}{c}{Self} & \multicolumn{1}{c}{Social} & \multicolumn{1}{c}{Psych 12m} & \multicolumn{1}{c}{Nurse 12m} & \multicolumn{1}{c}{Psych 1m} & \multicolumn{1}{c}{Nurse 1m} & \multicolumn{1}{c}{Psych Fut} & \multicolumn{1}{c}{Nurse Fut} \\
\midrule
\multicolumn{9}{l}{\textit{Panel: Info Only vs Control}} \\
\addlinespace
Treated & -0.027 & 0.059 & -0.042 & -0.070** & -0.019 & -0.022 & -0.018 & -0.046 \\
 & [0.080] & [0.087] & [0.037] & [0.022] & [0.024] & [0.022] & [0.046] & [0.027] \\
Treated (Lower bound) & -0.017 & 0.047 & -0.055 & -0.075** & -0.034 & -0.033 & -0.024 & -0.066** \\
 & [0.091] & [0.107] & [0.044] & [0.029] & [0.032] & [0.031] & [0.047] & [0.029] \\
Treated (Upper bound) & 0.024 & 0.100 & -0.038 & -0.067** & -0.021 & -0.021 & -0.014 & -0.033 \\
 & [0.093] & [0.123] & [0.039] & [0.025] & [0.031] & [0.028] & [0.045] & [0.024] \\
Observations (ITT) & 494 & 494 & 471 & 472 & 470 & 471 & 419 & 425 \\
Observations (Lee bounds) & 510 & 510 & 476 & 480 & 476 & 478 & 424 & 426 \\
\midrule
\multicolumn{9}{l}{\textit{Panel: Video Only vs Control}} \\
\addlinespace
Treated & -0.005 & -0.042 & -0.027 & -0.034 & 0.007 & 0.004 & 0.005 & -0.004 \\
 & [0.127] & [0.081] & [0.036] & [0.032] & [0.022] & [0.016] & [0.030] & [0.019] \\
Treated (Lower bound) & -0.058 & -0.166 & -0.034 & -0.044 & 0.004 & 0.004 & 0.004 & -0.010 \\
 & [0.137] & [0.098] & [0.040] & [0.041] & [0.027] & [0.029] & [0.038] & [0.024] \\
Treated (Upper bound) & 0.080 & -0.032 & -0.019 & -0.007 & 0.019 & 0.037 & 0.016 & 0.068 \\
 & [0.156] & [0.106] & [0.048] & [0.044] & [0.034] & [0.039] & [0.048] & [0.043] \\
Observations (ITT) & 489 & 489 & 466 & 466 & 466 & 465 & 416 & 405 \\
Observations (Lee bounds) & 495 & 495 & 469 & 463 & 469 & 463 & 420 & 396 \\
\midrule
\multicolumn{9}{l}{\textit{Panel: Both vs Control}} \\
\addlinespace
Treated & -0.032 & 0.023 & -0.020 & -0.054 & -0.006 & 0.011 & -0.016 & -0.017 \\
 & [0.092] & [0.099] & [0.026] & [0.037] & [0.022] & [0.022] & [0.025] & [0.016] \\
Treated (Lower bound) & -0.086 & -0.048 & -0.026 & -0.056 & -0.005 & 0.008 & -0.024 & -0.020 \\
 & [0.112] & [0.120] & [0.033] & [0.046] & [0.030] & [0.032] & [0.036] & [0.026] \\
Treated (Upper bound) & 0.003 & 0.037 & -0.002 & -0.028 & 0.024 & 0.036 & -0.003 & 0.022 \\
 & [0.101] & [0.120] & [0.040] & [0.051] & [0.036] & [0.041] & [0.047] & [0.039] \\
Observations (ITT) & 490 & 490 & 462 & 465 & 461 & 463 & 412 & 411 \\
Observations (Lee bounds) & 501 & 501 & 465 & 467 & 463 & 465 & 416 & 410 \\
\bottomrule
\end{tabular}}
\makebox[\textwidth][c]{\usebox0}
\par\vspace{0.5em}
\makebox[\textwidth][c]{\begin{minipage}{\wd0}
\textit{Notes:} Each panel compares one treatment arm to Control; standard errors in brackets. Stigma columns are in control-group SD units, help seeking columns are raw probabilities. \textit{Treated} is the main specification ITT (baseline controls; SEs clustered at the CCAA level, 17 clusters; stars from wild cluster bootstrap $p$ values). The Lee (2009) bound estimates are calculated by trimming observations from either the treatment or control group, whichever has the lower rate of missing data, in order to equalize the missing rate across groups; the lower bound trims that group's highest outcome respondents and the upper bound its lowest. Bounds use the treatment indicator only, with SEs from a pairs cluster bootstrap over CCAAs and stars from $t(16)$. \textit{Observations (ITT)} is the ITT sample; \textit{Observations (Lee bounds)} is the responding sample after trimming. Standard errors in brackets. Stars for \emph{Treated} are based on wild cluster bootstrap $p$-values and stars for the bounds on $t(16)$. \sym{*}\,\(p<0.10\), \sym{**}\,\(p<0.05\), \sym{***}\,\(p<0.01\).
\end{minipage}}
\end{table}

%% file: Tables/Lee_T2_Health.tex
\begin{table}[htbp]\centering\footnotesize
\caption{Lee Bounds: Self-Assessed Health (Follow-Up)}\label{tab:lee_t2_health}
\setlength{\tabcolsep}{4pt}
\sbox0{%
\begin{tabular*}{\textwidth}{@{\extracolsep{\fill}}l*{2}{c}}
\toprule
 & \multicolumn{1}{c}{Good Physical Health} & \multicolumn{1}{c}{MH Conditions} \\
\midrule
\multicolumn{3}{l}{\textit{Panel: Info Only vs Control}} \\
\addlinespace
Treated & -0.005 & -0.036 \\
 & [0.008] & [0.026] \\
Treated (Lower bound) & -0.015 & -0.032 \\
 & [0.015] & [0.027] \\
Treated (Upper bound) & 0.005 & -0.024 \\
 & [0.023] & [0.027] \\
Observations (ITT) & 1,506 & 1,467 \\
Observations (Lee bounds) & 1,503 & 1,487 \\
\midrule
\multicolumn{3}{l}{\textit{Panel: Video Only vs Control}} \\
\addlinespace
Treated & -0.003 & 0.017 \\
 & [0.009] & [0.026] \\
Treated (Lower bound) & -0.011 & 0.009 \\
 & [0.012] & [0.025] \\
Treated (Upper bound) & 0.022 & 0.037 \\
 & [0.016] & [0.027] \\
Observations (ITT) & 1,516 & 1,484 \\
Observations (Lee bounds) & 1,503 & 1,487 \\
\midrule
\multicolumn{3}{l}{\textit{Panel: Both vs Control}} \\
\addlinespace
Treated & -0.006 & -0.021 \\
 & [0.008] & [0.024] \\
Treated (Lower bound) & -0.024** & -0.038 \\
 & [0.010] & [0.025] \\
Treated (Upper bound) & 0.023 & 0.006 \\
 & [0.017] & [0.023] \\
Observations (ITT) & 1,527 & 1,491 \\
Observations (Lee bounds) & 1,504 & 1,488 \\
\bottomrule
\end{tabular*}}
\makebox[\textwidth][c]{\usebox0}
\par\vspace{0.5em}
\makebox[\textwidth][c]{\begin{minipage}{\wd0}
\textit{Notes:} Each panel compares one treatment arm to Control; standard errors in brackets. Outcomes are indicators for good self-rated physical health and for any self-reported mental health condition. \textit{Treated} is the main specification ITT (baseline controls; SEs clustered at the CCAA level, 17 clusters; stars from wild cluster bootstrap $p$ values). The Lee (2009) bound estimates are calculated by trimming observations from either the treatment or control group, whichever has the lower rate of missing data, in order to equalize the missing rate across groups; the lower bound trims that group's highest outcome respondents and the upper bound its lowest. Bounds use the treatment indicator only, with SEs from a pairs cluster bootstrap over CCAAs and stars from $t(16)$. \textit{Observations (ITT)} is the ITT sample; \textit{Observations (Lee bounds)} is the responding sample after trimming. Standard errors in brackets. Stars for \emph{Treated} are based on wild cluster bootstrap $p$-values and stars for the bounds on $t(16)$. \sym{*}\,\(p<0.10\), \sym{**}\,\(p<0.05\), \sym{***}\,\(p<0.01\).
\end{minipage}}
\end{table}

%% file: Tables/Lee_T2_Health_F.tex
\begin{table}[htbp]\centering\footnotesize
\caption{Lee Bounds: Self-Assessed Health (Follow-Up), Women}\label{tab:lee_t2_health_f}
\setlength{\tabcolsep}{4pt}
\sbox0{%
\begin{tabular*}{\textwidth}{@{\extracolsep{\fill}}l*{2}{c}}
\toprule
 & \multicolumn{1}{c}{Good Physical Health} & \multicolumn{1}{c}{MH Conditions} \\
\midrule
\multicolumn{3}{l}{\textit{Panel: Info Only vs Control}} \\
\addlinespace
Treated & 0.001 & -0.035 \\
 & [0.011] & [0.027] \\
Treated (Lower bound) & -0.010 & -0.033 \\
 & [0.016] & [0.037] \\
Treated (Upper bound) & 0.015 & -0.018 \\
 & [0.023] & [0.032] \\
Observations (ITT) & 1,012 & 985 \\
Observations (Lee bounds) & 1,005 & 991 \\
\midrule
\multicolumn{3}{l}{\textit{Panel: Video Only vs Control}} \\
\addlinespace
Treated & 0.002 & 0.036 \\
 & [0.011] & [0.028] \\
Treated (Lower bound) & -0.014 & 0.016 \\
 & [0.017] & [0.034] \\
Treated (Upper bound) & 0.044** & 0.073** \\
 & [0.019] & [0.032] \\
Observations (ITT) & 1,027 & 1,003 \\
Observations (Lee bounds) & 1,004 & 990 \\
\midrule
\multicolumn{3}{l}{\textit{Panel: Both vs Control}} \\
\addlinespace
Treated & -0.002 & -0.023 \\
 & [0.011] & [0.028] \\
Treated (Lower bound) & -0.028** & -0.051 \\
 & [0.013] & [0.040] \\
Treated (Upper bound) & 0.044*** & 0.032 \\
 & [0.012] & [0.026] \\
Observations (ITT) & 1,037 & 1,014 \\
Observations (Lee bounds) & 1,005 & 991 \\
\bottomrule
\end{tabular*}}
\makebox[\textwidth][c]{\usebox0}
\par\vspace{0.5em}
\makebox[\textwidth][c]{\begin{minipage}{\wd0}
\textit{Notes:} Each panel compares one treatment arm to Control; standard errors in brackets. Outcomes are indicators for good self-rated physical health and for any self-reported mental health condition. \textit{Treated} is the main specification ITT (baseline controls; SEs clustered at the CCAA level, 17 clusters; stars from wild cluster bootstrap $p$ values). The Lee (2009) bound estimates are calculated by trimming observations from either the treatment or control group, whichever has the lower rate of missing data, in order to equalize the missing rate across groups; the lower bound trims that group's highest outcome respondents and the upper bound its lowest. Bounds use the treatment indicator only, with SEs from a pairs cluster bootstrap over CCAAs and stars from $t(16)$. \textit{Observations (ITT)} is the ITT sample; \textit{Observations (Lee bounds)} is the responding sample after trimming. Standard errors in brackets. Stars for \emph{Treated} are based on wild cluster bootstrap $p$-values and stars for the bounds on $t(16)$. \sym{*}\,\(p<0.10\), \sym{**}\,\(p<0.05\), \sym{***}\,\(p<0.01\).
\end{minipage}}
\end{table}

%% file: Tables/Lee_T2_Health_M.tex
\begin{table}[htbp]\centering\footnotesize
\caption{Lee Bounds: Self-Assessed Health (Follow-Up), Men}\label{tab:lee_t2_health_m}
\setlength{\tabcolsep}{4pt}
\sbox0{%
\begin{tabular*}{\textwidth}{@{\extracolsep{\fill}}l*{2}{c}}
\toprule
 & \multicolumn{1}{c}{Good Physical Health} & \multicolumn{1}{c}{MH Conditions} \\
\midrule
\multicolumn{3}{l}{\textit{Panel: Info Only vs Control}} \\
\addlinespace
Treated & -0.018 & -0.039 \\
 & [0.024] & [0.036] \\
Treated (Lower bound) & -0.024 & -0.037 \\
 & [0.031] & [0.036] \\
Treated (Upper bound) & -0.016 & -0.028 \\
 & [0.035] & [0.037] \\
Observations (ITT) & 494 & 482 \\
Observations (Lee bounds) & 498 & 492 \\
\midrule
\multicolumn{3}{l}{\textit{Panel: Video Only vs Control}} \\
\addlinespace
Treated & -0.013 & -0.020 \\
 & [0.012] & [0.029] \\
Treated (Lower bound) & -0.023 & -0.034 \\
 & [0.019] & [0.041] \\
Treated (Upper bound) & -0.004 & -0.006 \\
 & [0.014] & [0.047] \\
Observations (ITT) & 489 & 481 \\
Observations (Lee bounds) & 489 & 483 \\
\midrule
\multicolumn{3}{l}{\textit{Panel: Both vs Control}} \\
\addlinespace
Treated & -0.010 & -0.021 \\
 & [0.011] & [0.027] \\
Treated (Lower bound) & -0.026 & -0.046 \\
 & [0.019] & [0.041] \\
Treated (Upper bound) & -0.016 & -0.015 \\
 & [0.025] & [0.036] \\
Observations (ITT) & 490 & 477 \\
Observations (Lee bounds) & 493 & 481 \\
\bottomrule
\end{tabular*}}
\makebox[\textwidth][c]{\usebox0}
\par\vspace{0.5em}
\makebox[\textwidth][c]{\begin{minipage}{\wd0}
\textit{Notes:} Each panel compares one treatment arm to Control; standard errors in brackets. Outcomes are indicators for good self-rated physical health and for any self-reported mental health condition. \textit{Treated} is the main specification ITT (baseline controls; SEs clustered at the CCAA level, 17 clusters; stars from wild cluster bootstrap $p$ values). The Lee (2009) bound estimates are calculated by trimming observations from either the treatment or control group, whichever has the lower rate of missing data, in order to equalize the missing rate across groups; the lower bound trims that group's highest outcome respondents and the upper bound its lowest. Bounds use the treatment indicator only, with SEs from a pairs cluster bootstrap over CCAAs and stars from $t(16)$. \textit{Observations (ITT)} is the ITT sample; \textit{Observations (Lee bounds)} is the responding sample after trimming. Standard errors in brackets. Stars for \emph{Treated} are based on wild cluster bootstrap $p$-values and stars for the bounds on $t(16)$. \sym{*}\,\(p<0.10\), \sym{**}\,\(p<0.05\), \sym{***}\,\(p<0.01\).
\end{minipage}}
\end{table}

%% file: Tables/Lee_T3_Talking.tex
\begin{table}[htbp]\centering\footnotesize
\caption{Lee Bounds: Talking to Others and MH App Use (Follow-Up)}\label{tab:lee_t3_talking}
\setlength{\tabcolsep}{4pt}
\sbox0{%
\begin{tabular}{l*{9}{c}}
\toprule
 & \multicolumn{1}{c}{Friends} & \multicolumn{1}{c}{Family} & \multicolumn{1}{c}{Partner} & \multicolumn{1}{c}{Colleague} & \multicolumn{1}{c}{Therapist} & \multicolumn{1}{c}{Other} & \multicolumn{1}{c}{Any} & \multicolumn{1}{c}{Total} & \multicolumn{1}{c}{MH App} \\
\midrule
\multicolumn{10}{l}{\textit{Panel: Info Only vs Control}} \\
\addlinespace
Treated & -0.027 & -0.043 & 0.037 & 0.003 & -0.007 & 0.005 & 0.016 & -0.032 & 0.011 \\
 & [0.021] & [0.024] & [0.026] & [0.007] & [0.014] & [0.005] & [0.022] & [0.050] & [0.018] \\
Treated (Lower bound) & -0.038 & -0.054** & 0.024 & -0.019 & -0.029 & -0.008 & 0.007 & -0.093 & -0.003 \\
 & [0.029] & [0.024] & [0.027] & [0.019] & [0.025] & [0.006] & [0.021] & [0.067] & [0.026] \\
Treated (Upper bound) & -0.016 & -0.033 & 0.045 & 0.003 & -0.008 & 0.005 & 0.028 & -0.004 & 0.018 \\
 & [0.027] & [0.024] & [0.028] & [0.010] & [0.013] & [0.006] & [0.025] & [0.054] & [0.018] \\
Observations (ITT) & 1,506 & 1,506 & 1,506 & 1,506 & 1,506 & 1,506 & 1,506 & 1,506 & 1,506 \\
Observations (Lee bounds) & 1,527 & 1,527 & 1,527 & 1,527 & 1,527 & 1,527 & 1,527 & 1,527 & 1,527 \\
\midrule
\multicolumn{10}{l}{\textit{Panel: Video Only vs Control}} \\
\addlinespace
Treated & 0.013 & 0.006 & 0.045* & -0.000 & 0.026 & 0.011* & 0.013 & 0.101* & 0.011 \\
 & [0.024] & [0.026] & [0.023] & [0.013] & [0.018] & [0.005] & [0.020] & [0.041] & [0.014] \\
Treated (Lower bound) & -0.009 & -0.018 & 0.028 & -0.031 & -0.001 & -0.008 & 0.002 & 0.007 & -0.011 \\
 & [0.025] & [0.030] & [0.029] & [0.024] & [0.032] & [0.010] & [0.023] & [0.074] & [0.021] \\
Treated (Upper bound) & 0.023 & 0.014 & 0.060** & 0.001 & 0.031 & 0.012* & 0.033 & 0.142** & 0.021 \\
 & [0.033] & [0.029] & [0.023] & [0.015] & [0.020] & [0.006] & [0.026] & [0.064] & [0.015] \\
Observations (ITT) & 1,516 & 1,516 & 1,516 & 1,516 & 1,516 & 1,516 & 1,516 & 1,516 & 1,516 \\
Observations (Lee bounds) & 1,527 & 1,527 & 1,527 & 1,527 & 1,527 & 1,527 & 1,527 & 1,527 & 1,527 \\
\midrule
\multicolumn{10}{l}{\textit{Panel: Both vs Control}} \\
\addlinespace
Treated & 0.005 & -0.013 & 0.035 & -0.007 & -0.007 & 0.004 & 0.007 & 0.016 & 0.018 \\
 & [0.022] & [0.027] & [0.028] & [0.020] & [0.013] & [0.005] & [0.017] & [0.055] & [0.016] \\
Treated (Lower bound) & -0.025 & -0.047 & 0.008 & -0.051** & -0.049* & -0.008 & -0.003 & -0.092 & -0.015 \\
 & [0.030] & [0.031] & [0.032] & [0.022] & [0.027] & [0.005] & [0.025] & [0.078] & [0.021] \\
Treated (Upper bound) & 0.023 & 0.000 & 0.055* & -0.004 & -0.002 & 0.008 & 0.044* & 0.080 & 0.032* \\
 & [0.026] & [0.027] & [0.026] & [0.021] & [0.014] & [0.005] & [0.024] & [0.064] & [0.018] \\
Observations (ITT) & 1,527 & 1,527 & 1,527 & 1,527 & 1,527 & 1,527 & 1,527 & 1,527 & 1,527 \\
Observations (Lee bounds) & 1,528 & 1,528 & 1,528 & 1,528 & 1,528 & 1,528 & 1,528 & 1,528 & 1,528 \\
\bottomrule
\end{tabular}}
\makebox[\textwidth][c]{\usebox0}
\par\vspace{0.5em}
\makebox[\textwidth][c]{\begin{minipage}{\wd0}
\textit{Notes:} Each panel compares one treatment arm to Control; standard errors in brackets. Outcomes are indicators for having talked to each type of contact for support in the last month, the number of contacts named, and mental health app use. \textit{Treated} is the main specification ITT (baseline controls; SEs clustered at the CCAA level, 17 clusters; stars from wild cluster bootstrap $p$ values). The Lee (2009) bound estimates are calculated by trimming observations from either the treatment or control group, whichever has the lower rate of missing data, in order to equalize the missing rate across groups; the lower bound trims that group's highest outcome respondents and the upper bound its lowest. Bounds use the treatment indicator only, with SEs from a pairs cluster bootstrap over CCAAs and stars from $t(16)$. \textit{Observations (ITT)} is the ITT sample; \textit{Observations (Lee bounds)} is the responding sample after trimming. Standard errors in brackets. Stars for \emph{Treated} are based on wild cluster bootstrap $p$-values and stars for the bounds on $t(16)$. \sym{*}\,\(p<0.10\), \sym{**}\,\(p<0.05\), \sym{***}\,\(p<0.01\).
\end{minipage}}
\end{table}

%% file: Tables/Lee_T3_Talking_F.tex
\begin{table}[htbp]\centering\footnotesize
\caption{Lee Bounds: Talking to Others and MH App Use (Follow-Up), Women}\label{tab:lee_t3_talking_f}
\setlength{\tabcolsep}{4pt}
\sbox0{%
\begin{tabular}{l*{9}{c}}
\toprule
 & \multicolumn{1}{c}{Friends} & \multicolumn{1}{c}{Family} & \multicolumn{1}{c}{Partner} & \multicolumn{1}{c}{Colleague} & \multicolumn{1}{c}{Therapist} & \multicolumn{1}{c}{Other} & \multicolumn{1}{c}{Any} & \multicolumn{1}{c}{\#} & \multicolumn{1}{c}{Ever used} \\
\midrule
\multicolumn{10}{l}{\textit{Panel: Info Only vs Control}} \\
\addlinespace
Treated & -0.031 & -0.013 & 0.029 & 0.013 & 0.007 & 0.008 & 0.018 & 0.014 & 0.013 \\
 & [0.024] & [0.021] & [0.033] & [0.014] & [0.026] & [0.005] & [0.025] & [0.051] & [0.029] \\
Treated (Lower bound) & -0.045 & -0.035 & 0.012 & -0.018 & -0.022 & -0.006 & 0.008 & -0.074 & -0.005 \\
 & [0.032] & [0.025] & [0.033] & [0.031] & [0.035] & [0.007] & [0.024] & [0.086] & [0.029] \\
Treated (Upper bound) & -0.016 & -0.006 & 0.041 & 0.010 & 0.006 & 0.010 & 0.036 & 0.043 & 0.023 \\
 & [0.027] & [0.021] & [0.029] & [0.016] & [0.024] & [0.006] & [0.025] & [0.052] & [0.027] \\
Observations (ITT) & 1,012 & 1,012 & 1,012 & 1,012 & 1,012 & 1,012 & 1,012 & 1,012 & 1,012 \\
Observations (Lee bounds) & 1,017 & 1,017 & 1,017 & 1,017 & 1,017 & 1,017 & 1,017 & 1,017 & 1,017 \\
\midrule
\multicolumn{10}{l}{\textit{Panel: Video Only vs Control}} \\
\addlinespace
Treated & -0.009 & 0.014 & 0.050 & -0.010 & 0.040 & 0.011** & 0.002 & 0.096* & 0.010 \\
 & [0.024] & [0.029] & [0.041] & [0.011] & [0.029] & [0.006] & [0.024] & [0.047] & [0.022] \\
Treated (Lower bound) & -0.045 & -0.030 & 0.006 & -0.063** & -0.010 & -0.006 & -0.016 & -0.053 & -0.037 \\
 & [0.026] & [0.029] & [0.055] & [0.022] & [0.044] & [0.007] & [0.029] & [0.085] & [0.027] \\
Treated (Upper bound) & 0.018 & 0.033 & 0.069* & -0.006 & 0.053* & 0.016** & 0.047 & 0.183** & 0.026 \\
 & [0.038] & [0.033] & [0.035] & [0.013] & [0.025] & [0.007] & [0.029] & [0.071] & [0.025] \\
Observations (ITT) & 1,027 & 1,027 & 1,027 & 1,027 & 1,027 & 1,027 & 1,027 & 1,027 & 1,027 \\
Observations (Lee bounds) & 1,016 & 1,016 & 1,016 & 1,016 & 1,016 & 1,016 & 1,016 & 1,016 & 1,016 \\
\midrule
\multicolumn{10}{l}{\textit{Panel: Both vs Control}} \\
\addlinespace
Treated & 0.007 & -0.014 & 0.053 & -0.012 & 0.009 & 0.002 & -0.001 & 0.044 & 0.009 \\
 & [0.033] & [0.040] & [0.034] & [0.020] & [0.016] & [0.005] & [0.022] & [0.080] & [0.017] \\
Treated (Lower bound) & -0.040 & -0.069** & 0.001 & -0.063*** & -0.059* & -0.006* & -0.017 & -0.116 & -0.053* \\
 & [0.028] & [0.030] & [0.044] & [0.014] & [0.028] & [0.003] & [0.027] & [0.079] & [0.026] \\
Treated (Upper bound) & 0.040 & 0.011 & 0.081** & -0.006 & 0.021 & 0.008 & 0.063* & 0.155 & 0.027 \\
 & [0.038] & [0.042] & [0.031] & [0.022] & [0.015] & [0.006] & [0.032] & [0.106] & [0.019] \\
Observations (ITT) & 1,037 & 1,037 & 1,037 & 1,037 & 1,037 & 1,037 & 1,037 & 1,037 & 1,037 \\
Observations (Lee bounds) & 1,017 & 1,017 & 1,017 & 1,017 & 1,017 & 1,017 & 1,017 & 1,017 & 1,017 \\
\bottomrule
\end{tabular}}
\makebox[\textwidth][c]{\usebox0}
\par\vspace{0.5em}
\makebox[\textwidth][c]{\begin{minipage}{\wd0}
\textit{Notes:} Each panel compares one treatment arm to Control; standard errors in brackets. Outcomes are indicators for having talked to each type of contact for support in the last month, the number of contacts named, and mental health app use. \textit{Treated} is the main specification ITT (baseline controls; SEs clustered at the CCAA level, 17 clusters; stars from wild cluster bootstrap $p$ values). The Lee (2009) bound estimates are calculated by trimming observations from either the treatment or control group, whichever has the lower rate of missing data, in order to equalize the missing rate across groups; the lower bound trims that group's highest outcome respondents and the upper bound its lowest. Bounds use the treatment indicator only, with SEs from a pairs cluster bootstrap over CCAAs and stars from $t(16)$. \textit{Observations (ITT)} is the ITT sample; \textit{Observations (Lee bounds)} is the responding sample after trimming. Standard errors in brackets. Stars for \emph{Treated} are based on wild cluster bootstrap $p$-values and stars for the bounds on $t(16)$. \sym{*}\,\(p<0.10\), \sym{**}\,\(p<0.05\), \sym{***}\,\(p<0.01\).
\end{minipage}}
\end{table}

%% file: Tables/Lee_T3_Talking_M.tex
\begin{table}[htbp]\centering\footnotesize
\caption{Lee Bounds: Talking to Others and MH App Use (Follow-Up), Men}\label{tab:lee_t3_talking_m}
\setlength{\tabcolsep}{4pt}
\sbox0{%
\begin{tabular}{l*{9}{c}}
\toprule
 & \multicolumn{1}{c}{Friends} & \multicolumn{1}{c}{Family} & \multicolumn{1}{c}{Partner} & \multicolumn{1}{c}{Colleague} & \multicolumn{1}{c}{Therapist} & \multicolumn{1}{c}{Other} & \multicolumn{1}{c}{Any} & \multicolumn{1}{c}{\#} & \multicolumn{1}{c}{Ever used} \\
\midrule
\multicolumn{10}{l}{\textit{Panel: Info Only vs Control}} \\
\addlinespace
Treated & -0.017 & -0.099 & 0.048 & -0.012 & -0.034 & -0.000 & 0.011 & -0.114 & 0.011 \\
 & [0.057] & [0.052] & [0.041] & [0.024] & [0.029] & [0.010] & [0.046] & [0.127] & [0.029] \\
Treated (Lower bound) & -0.024 & -0.094* & 0.047 & -0.020 & -0.043 & -0.012 & 0.004 & -0.133 & -0.000 \\
 & [0.061] & [0.053] & [0.038] & [0.037] & [0.031] & [0.007] & [0.051] & [0.129] & [0.034] \\
Treated (Upper bound) & -0.016 & -0.086* & 0.055 & -0.012 & -0.035 & -0.004 & 0.012 & -0.098 & 0.008 \\
 & [0.056] & [0.049] & [0.052] & [0.035] & [0.030] & [0.008] & [0.058] & [0.136] & [0.034] \\
Observations (ITT) & 494 & 494 & 494 & 494 & 494 & 494 & 494 & 494 & 494 \\
Observations (Lee bounds) & 510 & 510 & 510 & 510 & 510 & 510 & 510 & 510 & 510 \\
\midrule
\multicolumn{10}{l}{\textit{Panel: Video Only vs Control}} \\
\addlinespace
Treated & 0.058 & 0.000 & 0.051 & 0.022 & -0.005 & 0.008 & 0.043 & 0.134** & 0.024 \\
 & [0.051] & [0.042] & [0.035] & [0.028] & [0.017] & [0.008] & [0.028] & [0.060] & [0.035] \\
Treated (Lower bound) & 0.036 & -0.025 & 0.044 & 0.016 & -0.012 & 0.004 & 0.007 & 0.062 & 0.012 \\
 & [0.052] & [0.047] & [0.039] & [0.033] & [0.024] & [0.011] & [0.032] & [0.090] & [0.032] \\
Treated (Upper bound) & 0.066 & 0.006 & 0.074* & 0.046 & 0.018 & 0.016* & 0.037 & 0.184 & 0.042 \\
 & [0.059] & [0.054] & [0.041] & [0.044] & [0.040] & [0.009] & [0.032] & [0.122] & [0.045] \\
Observations (ITT) & 489 & 489 & 489 & 489 & 489 & 489 & 489 & 489 & 489 \\
Observations (Lee bounds) & 495 & 495 & 495 & 495 & 495 & 495 & 495 & 495 & 495 \\
\midrule
\multicolumn{10}{l}{\textit{Panel: Both vs Control}} \\
\addlinespace
Treated & 0.003 & -0.011 & 0.007 & 0.010 & -0.049** & 0.005 & 0.021 & -0.034 & 0.035 \\
 & [0.040] & [0.022] & [0.035] & [0.032] & [0.021] & [0.009] & [0.028] & [0.057] & [0.028] \\
Treated (Lower bound) & -0.013 & -0.021 & 0.003 & -0.000 & -0.048 & 0.008 & 0.006 & -0.071 & 0.044 \\
 & [0.040] & [0.034] & [0.036] & [0.032] & [0.029] & [0.013] & [0.041] & [0.079] & [0.028] \\
Treated (Upper bound) & 0.006 & -0.002 & 0.021 & 0.018 & -0.030 & 0.020 & 0.025 & 0.002 & 0.062** \\
 & [0.047] & [0.037] & [0.032] & [0.035] & [0.041] & [0.011] & [0.033] & [0.089] & [0.026] \\
Observations (ITT) & 490 & 490 & 490 & 490 & 490 & 490 & 490 & 490 & 490 \\
Observations (Lee bounds) & 501 & 501 & 501 & 501 & 501 & 501 & 501 & 501 & 501 \\
\bottomrule
\end{tabular}}
\makebox[\textwidth][c]{\usebox0}
\par\vspace{0.5em}
\makebox[\textwidth][c]{\begin{minipage}{\wd0}
\textit{Notes:} Each panel compares one treatment arm to Control; standard errors in brackets. Outcomes are indicators for having talked to each type of contact for support in the last month, the number of contacts named, and mental health app use. \textit{Treated} is the main specification ITT (baseline controls; SEs clustered at the CCAA level, 17 clusters; stars from wild cluster bootstrap $p$ values). The Lee (2009) bound estimates are calculated by trimming observations from either the treatment or control group, whichever has the lower rate of missing data, in order to equalize the missing rate across groups; the lower bound trims that group's highest outcome respondents and the upper bound its lowest. Bounds use the treatment indicator only, with SEs from a pairs cluster bootstrap over CCAAs and stars from $t(16)$. \textit{Observations (ITT)} is the ITT sample; \textit{Observations (Lee bounds)} is the responding sample after trimming. Standard errors in brackets. Stars for \emph{Treated} are based on wild cluster bootstrap $p$-values and stars for the bounds on $t(16)$. \sym{*}\,\(p<0.10\), \sym{**}\,\(p<0.05\), \sym{***}\,\(p<0.01\).
\end{minipage}}
\end{table}

%% file: Tables/Desc_Summary_By_Group.tex
\begin{table}[htbp]\centering\footnotesize
\caption{Mental Health and Stigma by Demographic Subgroup}\label{tab:desc_summary_by_group}

\setlength{\tabcolsep}{5pt}
\begin{tabular*}{\textwidth}{@{\extracolsep{\fill}}lcccccccc}
\toprule
 & & \multicolumn{4}{c}{PHQ-9 score (0--27)} & \multicolumn{3}{c}{Stigma, control group} \\
\cmidrule(lr){3-6}\cmidrule(lr){7-9}
 & & & \multicolumn{3}{c}{Severity band (\%)} & & & \\
\cmidrule(lr){4-6}
Subgroup & $N$ & Mean & 0--4 & 5--14 & 15+ & $N$ & Self & Social \\
\midrule
\multicolumn{9}{l}{\textit{Panel A: Gender}} \\
\quad Male & 1,396 & 6.21 & 49.9 & 37.8 & 12.3 & 445 & 2.609 & 2.694 \\
\quad Female & 2,456 & 7.85 & 38.2 & 44.3 & 17.5 & 804 & 2.351 & 2.689 \\
\addlinespace
\multicolumn{9}{l}{\textit{Panel B: Education}} \\
\quad Secondary/Voc & 1,493 & 8.22 & 37.0 & 42.7 & 20.3 & 509 & 2.525 & 2.666 \\
\quad Undergrad & 1,246 & 6.94 & 43.5 & 42.3 & 14.2 & 408 & 2.409 & 2.699 \\
\quad Postgrad & 1,113 & 6.33 & 48.3 & 40.7 & 11.0 & 332 & 2.358 & 2.720 \\
\addlinespace
\multicolumn{9}{l}{\textit{Panel C: Age group}} \\
\quad Age 16-22 & 698 & 8.78 & 32.8 & 44.7 & 22.5 & 249 & 2.583 & 2.717 \\
\quad Age 23-28 & 1,186 & 7.02 & 43.8 & 41.1 & 15.2 & 388 & 2.425 & 2.660 \\
\quad Age 29+ & 1,968 & 6.86 & 45.0 & 41.6 & 13.5 & 612 & 2.397 & 2.700 \\
\bottomrule
\end{tabular*}
\par\vspace{0.5em}
\begin{minipage}{\textwidth}\footnotesize
\textit{Notes:} The PHQ-9 asks how often, over the past two weeks, the respondent has been bothered by each of nine depressive symptoms. Each item is scored 0 (\textit{not at all}), 1 (\textit{several days}), 2 (\textit{more than half the days}) or 3 (\textit{nearly every day}), and the nine items are summed, so the score runs from 0 to 27 with higher values indicating more severe symptoms. The three bands are the conventional cut-offs: 0--4 minimal, 5--14 mild to moderate, 15 or above moderately severe to severe. Descriptive only: they do not represent a clinical diagnosis. Shares sum to 100 within each subgroup. Self stigma and social stigma are composite indices on the original 1--5 item scale, with higher values denoting more stigma, reported for the control group only. Regression tables report treatment effects in control group standard deviations of these indices: one standard deviation is 0.576 points of self-stigma and 0.647 points of social stigma on the 1--5 scale. The PHQ-9 sample is the respondents who answered all nine items, partial responses are excluded.
\end{minipage}
\end{table}

%% file: Tables/Desc_AgeEdu.tex
\begin{table}[htbp]\centering\footnotesize
\caption{Sample Composition by Age and Education}\label{tab:desc_ageedu}

\setlength{\tabcolsep}{5pt}
\begin{tabular*}{\textwidth}{@{\extracolsep{\fill}}llcccc}
\toprule
Age & & \multicolumn{3}{c}{Education} & \\
\cmidrule(lr){3-5}
 & & Sec./Voc & Undergrad & Postgrad & Total \\
\midrule
\multirow{4}{*}{Age 16--22} & $N$ & 713 & 260 & 28 & 1001 \\
 & Share (\%) & 71.2 & 26.0 & 2.8 & 100.0 \\
 & Mean PHQ-9 & 9.05 & 8.20 & 7.65 & 8.78 \\
 & \% Female & 61.4 & 73.5 & 67.9 & 64.7 \\
\addlinespace
\multirow{4}{*}{Age 23--28} & $N$ & 607 & 571 & 384 & 1562 \\
 & Share (\%) & 38.9 & 36.6 & 24.6 & 100.0 \\
 & Mean PHQ-9 & 7.64 & 6.43 & 7.04 & 7.02 \\
 & \% Female & 58.3 & 68.1 & 74.0 & 65.7 \\
\addlinespace
\multirow{4}{*}{Age 29+} & $N$ & 777 & 776 & 885 & 2438 \\
 & Share (\%) & 31.9 & 31.8 & 36.3 & 100.0 \\
 & Mean PHQ-9 & 7.94 & 6.92 & 6.00 & 6.86 \\
 & \% Female & 57.8 & 64.6 & 67.1 & 63.3 \\
\bottomrule
\end{tabular*}
\par\vspace{0.5em}
\begin{minipage}{\textwidth}\footnotesize
\textit{Notes:} Each block reports, for one age band, the number of respondents in each education group, their share of the age band, their mean PHQ-9 score and the share of women. The table shows how far the three heterogeneity dimensions overlap: education is strongly related to age, so the education and age splits are not independent cuts of the sample. Mean PHQ-9 is computed over respondents with a complete PHQ-9.
\end{minipage}
\end{table}

%% file: Tables/Desc_PHQ_Items.tex
\begin{table}[htbp]\centering\footnotesize
\caption{PHQ-9 Item Means by Symptom Severity}\label{tab:desc_phq_items}

\setlength{\tabcolsep}{5pt}
\begin{tabular*}{\textwidth}{@{\extracolsep{\fill}}lccc}
\toprule
PHQ-9 item & Minimal (0--4) & Mild/mod. (5--14) & Severe (15+) \\
\midrule
Little interest or pleasure & 0.19 & 1.03 & 2.31 \\
Feeling down or hopeless & 0.15 & 0.94 & 2.34 \\
Sleep problems & 0.32 & 1.25 & 2.34 \\
Fatigue or low energy & 0.58 & 1.48 & 2.56 \\
Poor appetite or overeating & 0.22 & 1.10 & 2.25 \\
Feeling bad about yourself & 0.11 & 0.81 & 2.25 \\
Concentration difficulties & 0.19 & 0.97 & 2.11 \\
Moving or speaking slowly/restlessly & 0.04 & 0.48 & 1.63 \\
Thoughts of self-harm & 0.01 & 0.24 & 1.42 \\
\midrule
\textit{Total PHQ-9 score} & \textit{1.82} & \textit{8.30} & \textit{19.21} \\
Observations & 1,633 & 1,617 & 602 \\
\bottomrule
\end{tabular*}
\par\vspace{0.5em}
\begin{minipage}{\textwidth}\footnotesize
\textit{Notes:} Respondents are divided into three groups by their total PHQ-9 score: minimal (0–4), mild to moderate (5–14), and severe (15+). Each cell reports the average score on a PHQ-9 item within the group, where each item ranges from 0 (not at all) to 3 (nearly every day). The groups are based on standard PHQ-9 cutoffs and reflect symptom severity, not a clinical diagnosis. Average scores rise from the minimal to the severe group on every item, not only on the total score.
\end{minipage}
\end{table}

%% file: Tables/Desc_Living.tex
\begin{table}[htbp]\centering\footnotesize
\caption{Living Arrangements at Baseline}\label{tab:desc_living}

\setlength{\tabcolsep}{5pt}
\begin{tabular*}{\textwidth}{@{\extracolsep{\fill}}lcccc}
\toprule
\multicolumn{5}{l}{\textit{Panel A. Overlap between the four response options}} \\
\addlinespace[2pt]
 & Partner & Friends & Family & Other \\
\cmidrule(lr){2-5}
\quad Partner & 2,103 & 15 & 59 & 7 \\
\quad Friends &  & 293 & 21 & 3 \\
\quad Family &  &  & 2,195 & 6 \\
\quad Other &  &  &  & 514 \\
\addlinespace
\multicolumn{5}{l}{\textit{Panel B. Categories used in the heterogeneity analysis}} \\
\addlinespace[2pt]
Category & $N$ & Share (\%) & Also another & (\%) \\
\cmidrule(lr){2-3}\cmidrule(lr){4-5}
\quad Family & 2,195 & 43.9 & 80 & 3.6 \\
\quad Friends or Partner & 2,305 & 46.1 & 18 & 0.8 \\
\quad Other/Alone & 501 & 10.0 & 0 & 0.0 \\
Total & 5,001 & 100.0 & 98 & 2.0 \\
\bottomrule
\end{tabular*}
\par\vspace{0.5em}
\begin{minipage}{\textwidth}\footnotesize
\textit{Notes:} Baseline (R1) sample. All respondents answered the item. It asks whom the respondent lives with and allows multiple responses, so the Panel A categories are not mutually exclusive: the diagonal counts everyone reporting only that arrangement and the off-diagonal cells count the respondents reporting both. \textit{Other} collects every arrangement outside the three named categories, including living alone. Panel B reports \texttt{live\_3cat}, the mutually exclusive variable used in the heterogeneity tables and figures: respondents reporting more than one arrangement are assigned by the priority relatives $>$ partner/friends $>$ other, and the last two columns give the number and share of each category that this rule had to move. Partner and friends are pooled into one category because only 293 respondents live with friends, too few to support a separate group in a wild cluster bootstrap over 17 clusters.
\end{minipage}
\end{table}

%% file: Tables/Cont_PHQ_G1_Norms.tex
\begin{table}[htbp]\centering\footnotesize
\def\sym#1{\ifmmode^{#1}\else\(^{#1}\)\fi}
\caption{PHQ-9 Heterogeneity (Continuous) — Stigma Outcomes (SD Units)}\label{tab:cont_phq_g1_norms}
\begin{threeparttable}
\begin{tabular}{l*{4}{c}}
\toprule
                    &\multicolumn{2}{c}{Immediate (Full Sample)}&\multicolumn{2}{c}{Follow-up}              \\\cmidrule(lr){2-3}\cmidrule(lr){4-5}
                    &\multicolumn{1}{c}{(1)}&\multicolumn{1}{c}{(2)}&\multicolumn{1}{c}{(3)}&\multicolumn{1}{c}{(4)}\\
                    &\multicolumn{1}{c}{Self stigma}&\multicolumn{1}{c}{Social stigma}&\multicolumn{1}{c}{Self stigma}&\multicolumn{1}{c}{Social stigma}\\
\midrule
Info Only&       0.012         &      -0.020         &      -0.027         &      -0.039         \\
                    &     (0.038)         &     (0.034)         &     (0.033)         &     (0.052)         \\
Video Only&      -0.120\sym{**} &       0.006         &      -0.096\sym{*}  &      -0.074         \\
                    &     (0.042)         &     (0.052)         &     (0.040)         &     (0.043)         \\
Both    &      -0.020         &       0.090\sym{*}  &      -0.025         &      -0.056         \\
                    &     (0.031)         &     (0.047)         &     (0.038)         &     (0.072)         \\
PHQ-9 (Std.)        &       0.118\sym{***}&       0.028         &       0.160\sym{**} &       0.018         \\
                    &     (0.038)         &     (0.025)         &     (0.048)         &     (0.051)         \\
Info $\times$ PHQ-9&      -0.053         &       0.003         &      -0.117         &       0.044         \\
                    &     (0.059)         &     (0.045)         &     (0.084)         &     (0.058)         \\
Video $\times$ PHQ-9&       0.017         &       0.090\sym{**} &      -0.091         &       0.057         \\
                    &     (0.057)         &     (0.028)         &     (0.055)         &     (0.061)         \\
Both $\times$ PHQ-9&       0.009         &       0.043         &      -0.050         &      -0.038         \\
                    &     (0.048)         &     (0.042)         &     (0.065)         &     (0.071)         \\
\midrule \multicolumn{5}{l}{\emph{Total effect ($\beta + \gamma$) at PHQ mean+1SD:}} \\
Info Only           &      -0.041         &      -0.017         &      -0.144         &       0.005         \\
                    &     (0.070)         &     (0.065)         &     (0.098)         &     (0.086)         \\
Video Only          &-0.103\sym{**}         &0.097\sym{**}         &-0.187\sym{*}         &      -0.017         \\
                    &     (0.048)         &     (0.046)         &     (0.072)         &     (0.063)         \\
Both                &      -0.011         &0.133\sym{**}         &      -0.075         &      -0.094         \\
                    &     (0.043)         &     (0.049)         &     (0.093)         &     (0.063)         \\
Control mean        &       2.443         &       2.691         &       2.394         &       2.704         \\
Observations        &        3809         &        3809         &        2438         &        2438         \\
\bottomrule
\end{tabular}
\begin{tablenotes}[flushleft]
\item \textit{Notes:} The table reports intention to treat estimates for the information (\emph{Info Only}), testimonial (\emph{Video Only}) and combined (\emph{Both}) arms; the control group is the omitted category. Dependent variables are the self- and social-stigma scores (SSOSH, higher values denote greater stigma), measured immediately after treatment (columns 1--2) and at the follow up one month later (columns 3--4), expressed in control-group standard deviation units; the control mean is on the original 1--5 scale. \emph{PHQ-9 (Std.)} is the standardized baseline PHQ-9 score; total effects are evaluated one standard deviation above the mean. Lower-panel entries are total effects (main effect plus interaction). All regressions include demographic controls and region fixed effects. \emph{Control mean} is the control-group mean of the dependent variable. Standard errors clustered at the CCAA level (17 clusters) are in parentheses. Stars are based on wild cluster bootstrap $p$-values. \sym{*}\,\(p<0.10\), \sym{**}\,\(p<0.05\), \sym{***}\,\(p<0.01\).
\end{tablenotes}
\end{threeparttable}
\end{table}

%% file: Tables/Cont_PHQ_G2_HelpSeeking.tex
\begin{table}[htbp]\centering\footnotesize
\def\sym#1{\ifmmode^{#1}\else\(^{#1}\)\fi}
\caption{PHQ-9 Heterogeneity (Continuous) — Professional Help-Seeking (Follow-Up)}\label{tab:cont_phq_g2_helpseeking}
\begin{threeparttable}
\begin{tabular}{l*{6}{c}}
\toprule
                    &\multicolumn{2}{c}{Past 12 Months}         &\multicolumn{2}{c}{Past 1 Month}           &\multicolumn{2}{c}{Future 3 Months}        \\\cmidrule(lr){2-3}\cmidrule(lr){4-5}\cmidrule(lr){6-7}
                    &\multicolumn{1}{c}{(1)}&\multicolumn{1}{c}{(2)}&\multicolumn{1}{c}{(3)}&\multicolumn{1}{c}{(4)}&\multicolumn{1}{c}{(5)}&\multicolumn{1}{c}{(6)}\\
                    &\multicolumn{1}{c}{Psych}&\multicolumn{1}{c}{Nurse}&\multicolumn{1}{c}{Psych}&\multicolumn{1}{c}{Nurse}&\multicolumn{1}{c}{Psych}&\multicolumn{1}{c}{Nurse}\\
\midrule
Info Only&      -0.001         &      -0.005         &       0.004         &       0.016         &       0.003         &       0.010         \\
                    &     (0.017)         &     (0.038)         &     (0.010)         &     (0.027)         &     (0.018)         &     (0.015)         \\
Video Only&       0.041         &       0.031         &       0.047\sym{**} &       0.034\sym{*}  &       0.038         &      -0.002         \\
                    &     (0.025)         &     (0.021)         &     (0.018)         &     (0.017)         &     (0.023)         &     (0.017)         \\
Both    &       0.031\sym{*}  &      -0.000         &       0.031         &       0.019         &       0.007         &       0.006         \\
                    &     (0.015)         &     (0.021)         &     (0.018)         &     (0.015)         &     (0.025)         &     (0.019)         \\
PHQ-9 (Std.)        &       0.072\sym{**} &       0.025         &       0.052\sym{**} &       0.026\sym{*}  &       0.075\sym{***}&      -0.001         \\
                    &     (0.020)         &     (0.024)         &     (0.015)         &     (0.012)         &     (0.016)         &     (0.018)         \\
Info $\times$ PHQ-9&       0.021         &      -0.017         &       0.032         &      -0.017         &       0.019         &       0.011         \\
                    &     (0.026)         &     (0.034)         &     (0.018)         &     (0.027)         &     (0.026)         &     (0.028)         \\
Video $\times$ PHQ-9&       0.006         &      -0.016         &      -0.006         &       0.001         &       0.013         &       0.006         \\
                    &     (0.024)         &     (0.025)         &     (0.023)         &     (0.016)         &     (0.021)         &     (0.022)         \\
Both $\times$ PHQ-9&      -0.020         &      -0.000         &      -0.016         &      -0.000         &      -0.002         &       0.014         \\
                    &     (0.026)         &     (0.030)         &     (0.020)         &     (0.020)         &     (0.021)         &     (0.015)         \\
\midrule \multicolumn{7}{l}{\emph{Total effect ($\beta + \gamma$) at PHQ mean+1SD:}} \\
Info Only           &       0.020         &      -0.022         &       0.036         &      -0.002         &       0.022         &       0.021         \\
                    &     (0.036)         &     (0.059)         &     (0.021)         &     (0.044)         &     (0.035)         &     (0.033)         \\
Video Only          &       0.046         &       0.016         &       0.041         &       0.035         &0.051\sym{*}         &       0.004         \\
                    &     (0.039)         &     (0.036)         &     (0.036)         &     (0.022)         &     (0.026)         &     (0.025)         \\
Both                &       0.011         &      -0.001         &       0.015         &       0.019         &       0.005         &       0.020         \\
                    &     (0.036)         &     (0.050)         &     (0.032)         &     (0.032)         &     (0.034)         &     (0.022)         \\
Control mean        &       0.176         &       0.232         &       0.110         &       0.134         &       0.167         &       0.119         \\
Observations        &        2377         &        2357         &        2370         &        2351         &        2083         &        2082         \\
\bottomrule
\end{tabular}
\begin{tablenotes}[flushleft]
\item \textit{Notes:} The table reports intention to treat estimates for the information (\emph{Info Only}), testimonial (\emph{Video Only}) and combined (\emph{Both}) arms; the control group is the omitted category. Dependent variables are indicators for having visited a psychologist or a nurse/GP in the past twelve months and the past month, and for intending to do so in the next three months. \emph{PHQ-9 (Std.)} is the standardized baseline PHQ-9 score; total effects are evaluated one standard deviation above the mean. Lower-panel entries are total effects (main effect plus interaction). All regressions include demographic controls and region fixed effects. \emph{Control mean} is the control-group mean of the dependent variable. Standard errors clustered at the CCAA level (17 clusters) are in parentheses. Stars are based on wild cluster bootstrap $p$-values. \sym{*}\,\(p<0.10\), \sym{**}\,\(p<0.05\), \sym{***}\,\(p<0.01\).
\end{tablenotes}
\end{threeparttable}
\end{table}

%% file: Tables/Cont_PHQ_G3_Health.tex
\begin{table}[htbp]\centering\footnotesize
\def\sym#1{\ifmmode^{#1}\else\(^{#1}\)\fi}
\caption{PHQ-9 Heterogeneity (Continuous) — Self-Assessed Health (Follow-Up)}\label{tab:cont_phq_g3_health}
\begin{threeparttable}
\begin{tabular}{l*{2}{c}}
\toprule
                    &\multicolumn{1}{c}{(1)}&\multicolumn{1}{c}{(2)}\\
                    &\multicolumn{1}{c}{Good Physical Health}&\multicolumn{1}{c}{Mental Health Conditions (Any)}\\
\midrule
Info Only&      -0.005         &      -0.038\sym{*}  \\
                    &     (0.010)         &     (0.019)         \\
Video Only&       0.008         &      -0.006         \\
                    &     (0.011)         &     (0.022)         \\
Both    &      -0.000         &      -0.017         \\
                    &     (0.009)         &     (0.026)         \\
PHQ-9 (Std.)        &      -0.004         &       0.149\sym{***}\\
                    &     (0.012)         &     (0.014)         \\
Info $\times$ PHQ-9&      -0.009         &      -0.004         \\
                    &     (0.018)         &     (0.024)         \\
Video $\times$ PHQ-9&      -0.001         &      -0.011         \\
                    &     (0.015)         &     (0.017)         \\
Both $\times$ PHQ-9&       0.003         &       0.006         \\
                    &     (0.013)         &     (0.020)         \\
\midrule \multicolumn{3}{l}{\emph{Total effect ($\beta + \gamma$) at PHQ mean+1SD:}} \\
Info Only           &      -0.013         &      -0.042         \\
                    &     (0.028)         &     (0.032)         \\
Video Only          &       0.006         &      -0.016         \\
                    &     (0.025)         &     (0.030)         \\
Both                &       0.003         &      -0.010         \\
                    &     (0.019)         &     (0.039)         \\
Control mean        &       0.956         &       0.252         \\
Observations        &        2438         &        2395         \\
\bottomrule
\end{tabular}
\begin{tablenotes}[flushleft]
\item \textit{Notes:} The table reports intention to treat estimates for the information (\emph{Info Only}), testimonial (\emph{Video Only}) and combined (\emph{Both}) arms; the control group is the omitted category. Dependent variables are indicators for good self-rated physical health and for any self-reported mental health condition, measured at the follow up one month later. \emph{PHQ-9 (Std.)} is the standardized baseline PHQ-9 score; total effects are evaluated one standard deviation above the mean. Lower-panel entries are total effects (main effect plus interaction). All regressions include demographic controls and region fixed effects. \emph{Control mean} is the control-group mean of the dependent variable. Standard errors clustered at the CCAA level (17 clusters) are in parentheses. Stars are based on wild cluster bootstrap $p$-values. \sym{*}\,\(p<0.10\), \sym{**}\,\(p<0.05\), \sym{***}\,\(p<0.01\).
\end{tablenotes}
\end{threeparttable}
\end{table}

%% file: Tables/Cont_PHQ_G4_Talking.tex
\begin{table}[htbp]\centering\scriptsize\setlength{\tabcolsep}{1pt}
\def\sym#1{\ifmmode^{#1}\else\(^{#1}\)\fi}
\caption{PHQ-9 Heterogeneity (Continuous) — Talking to Others and MH App Use (Follow-Up)}\label{tab:cont_phq_g4_talking}
\settowidth{\Lw}{\scriptsize Video $\times$ PHQ-9}\addtolength{\Lw}{3pt}
\setlength{\Cw}{\dimexpr(\textwidth-\Lw)/9-2\tabcolsep\relax}
\begin{threeparttable}
\begin{tabular}{@{}L*{9}{C}@{}}
\toprule
                    &(1)&(2)&(3)&(4)&(5)&(6)&(7)&(8)&(9)\\
                    &Friends&Family&Partner&Colleague&Therapist&Other&Any&Total&MH App\\
\midrule
Info Only&      -0.022         &      -0.059         &       0.031         &       0.005         &       0.004         &       0.004         &       0.012         &      -0.037         &       0.034\sym{*}  \\
                    &     (0.025)         &     (0.030)         &     (0.027)         &     (0.009)         &     (0.018)         &     (0.006)         &     (0.024)         &     (0.067)         &     (0.018)         \\
Video Only&       0.018         &      -0.006         &       0.048         &       0.005         &       0.033         &       0.008         &       0.015         &       0.106\sym{*}  &       0.038\sym{**} \\
                    &     (0.030)         &     (0.031)         &     (0.030)         &     (0.009)         &     (0.019)         &     (0.004)         &     (0.026)         &     (0.056)         &     (0.014)         \\
Both    &       0.017         &      -0.014         &       0.034         &      -0.002         &      -0.001         &       0.001         &       0.023         &       0.035         &       0.032\sym{**} \\
                    &     (0.024)         &     (0.029)         &     (0.027)         &     (0.019)         &     (0.015)         &     (0.005)         &     (0.024)         &     (0.054)         &     (0.016)         \\
PHQ-9 (Std.)        &      -0.036         &      -0.038         &      -0.014         &      -0.018\sym{*}  &       0.032\sym{*}  &       0.001         &      -0.016         &      -0.072         &       0.012         \\
                    &     (0.017)         &     (0.023)         &     (0.024)         &     (0.009)         &     (0.017)         &     (0.004)         &     (0.020)         &     (0.041)         &     (0.012)         \\
Info $\times$ PHQ-9&       0.050\sym{*}  &       0.042         &      -0.035         &       0.031\sym{**} &       0.031         &      -0.007         &       0.017         &       0.112         &       0.043\sym{*}  \\
                    &     (0.027)         &     (0.030)         &     (0.034)         &     (0.013)         &     (0.022)         &     (0.004)         &     (0.028)         &     (0.069)         &     (0.017)         \\
Video $\times$ PHQ-9&       0.048\sym{**} &      -0.007         &      -0.012         &       0.051\sym{**} &       0.010         &       0.001         &       0.011         &       0.091\sym{*}  &       0.030         \\
                    &     (0.023)         &     (0.021)         &     (0.023)         &     (0.014)         &     (0.021)         &     (0.006)         &     (0.024)         &     (0.044)         &     (0.030)         \\
Both $\times$ PHQ-9&       0.040         &      -0.020         &       0.006         &       0.032\sym{*}  &      -0.002         &      -0.007         &      -0.013         &       0.049         &       0.022         \\
                    &     (0.029)         &     (0.022)         &     (0.029)         &     (0.015)         &     (0.018)         &     (0.005)         &     (0.034)         &     (0.064)         &     (0.018)         \\
\midrule \multicolumn{10}{l}{\emph{Total effect ($\beta + \gamma$) at PHQ mean+1SD:}} \\
Info Only           &       0.028         &      -0.017         &      -0.004         &0.036\sym{*}         &       0.035         &      -0.003         &       0.030         &       0.075         &0.078\sym{*}         \\
                    &     (0.034)         &     (0.051)         &     (0.051)         &     (0.019)         &     (0.032)         &     (0.006)         &     (0.043)         &     (0.110)         &     (0.031)         \\
Video Only          &       0.065         &      -0.012         &       0.037         &0.056\sym{**}         &       0.043         &       0.008         &       0.026         &0.197\sym{*}         &       0.068         \\
                    &     (0.045)         &     (0.036)         &     (0.042)         &     (0.012)         &     (0.032)         &     (0.008)         &     (0.041)         &     (0.080)         &     (0.040)         \\
Both                &       0.057         &      -0.035         &       0.040         &       0.030         &      -0.003         &      -0.006         &       0.010         &       0.083         &       0.054         \\
                    &     (0.041)         &     (0.034)         &     (0.046)         &     (0.032)         &     (0.026)         &     (0.006)         &     (0.045)         &     (0.086)         &     (0.026)         \\
Control mean        &       0.404         &       0.346         &       0.434         &       0.072         &       0.113         &       0.008         &       0.752         &       1.376         &       0.106         \\
Observations        &        2438         &        2438         &        2438         &        2438         &        2438         &        2438         &        2438         &        2438         &        2438         \\
\bottomrule
\end{tabular}
\begin{tablenotes}[flushleft]
\item \textit{Notes:} The table reports intention to treat estimates for the information (\emph{Info Only}), testimonial (\emph{Video Only}) and combined (\emph{Both}) arms; the control group is the omitted category. Dependent variables are indicators for having talked to friends, family, a partner, colleagues, a therapist, or others for support in the last month when feeling sad or stressed (columns 1--6; multiple answers allowed), for having talked to anyone (column 7), the number of contacts (column 8), and use of an online mental health app (column 9), measured at the follow up one month later. \emph{PHQ-9 (Std.)} is the standardized baseline PHQ-9 score; total effects are evaluated one standard deviation above the mean. Lower-panel entries are total effects (main effect plus interaction). All regressions include demographic controls and region fixed effects. \emph{Control mean} is the control-group mean of the dependent variable. Standard errors clustered at the CCAA level (17 clusters) are in parentheses. Stars are based on wild cluster bootstrap $p$-values. \sym{*}\,\(p<0.10\), \sym{**}\,\(p<0.05\), \sym{***}\,\(p<0.01\).
\end{tablenotes}
\end{threeparttable}
\end{table}

%% file: Figures/Fig_PHQ_G1_Norms_z.tex
\begin{figure}[htbp]\centering
\includegraphics[width=\textwidth]{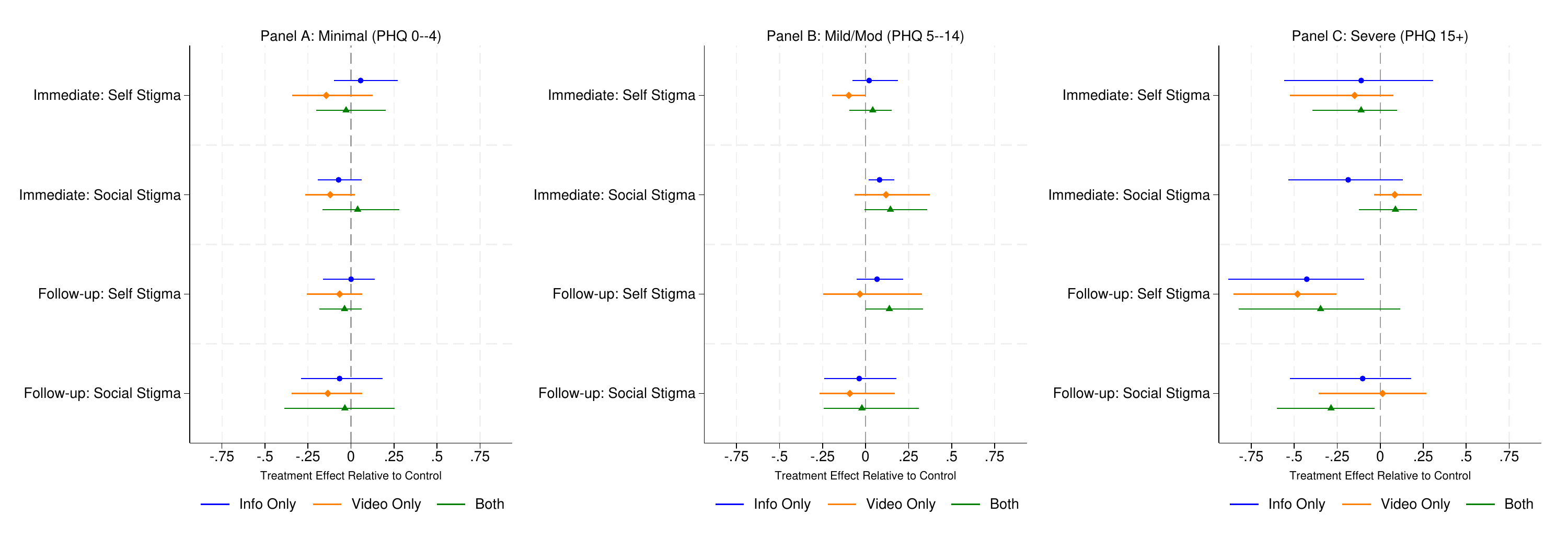}
\begin{minipage}{\textwidth}\vspace{0.5em}\footnotesize
\textit{Notes:} Bars are 95\% confidence intervals from a wild cluster bootstrap over the 17 autonomous communities. Each panel is one subgroup
\end{minipage}
\caption{PHQ-9 Heterogeneity (Severity Bands) — Stigma Outcomes (SD Units)}
\label{fig:phq_g1_norms_z}
\end{figure}

%% file: Figures/Fig_PHQ_G2_HelpSeeking.tex
\begin{figure}[htbp]\centering
\includegraphics[width=\textwidth]{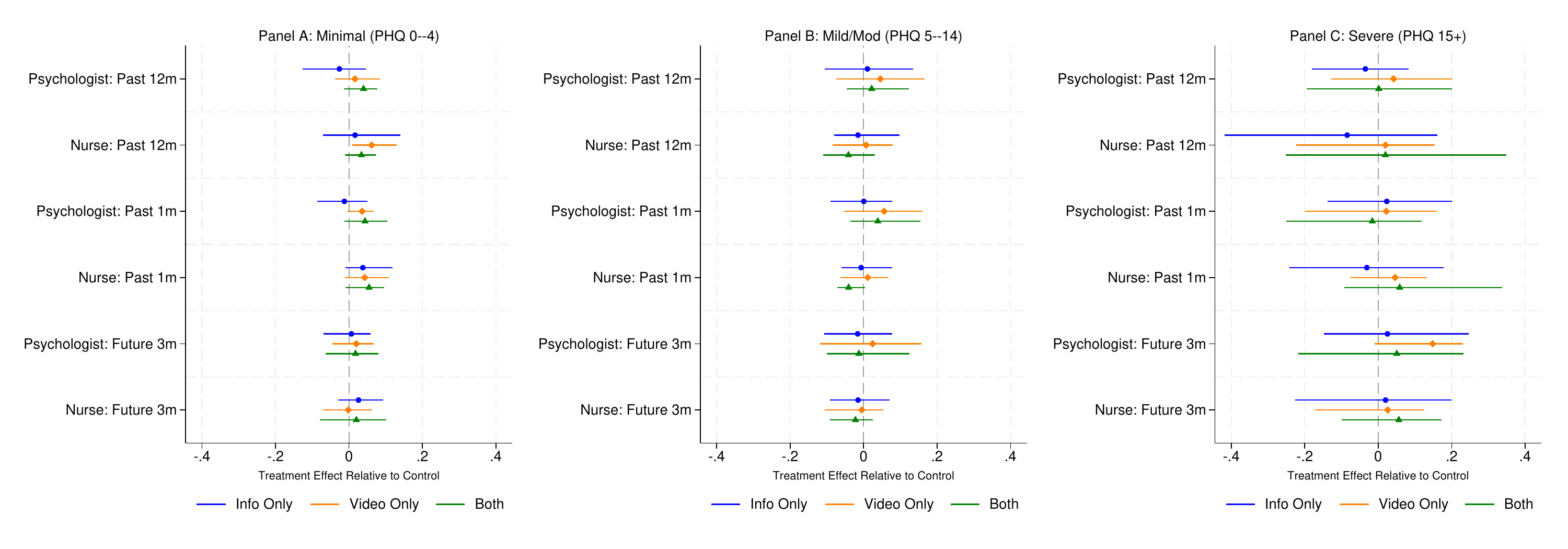}
\begin{minipage}{\textwidth}\vspace{0.5em}\footnotesize
\textit{Notes:} Bars are 95\% confidence intervals from a wild cluster bootstrap over the 17 autonomous communities. Each panel is one subgroup
\end{minipage}
\caption{PHQ-9 Heterogeneity (Severity Bands) — Professional Help-Seeking (Follow-Up)}
\label{fig:phq_g2_helpseeking}
\end{figure}

%% file: Figures/Fig_PHQ_G3_Health.tex
\begin{figure}[htbp]\centering
\includegraphics[width=\textwidth]{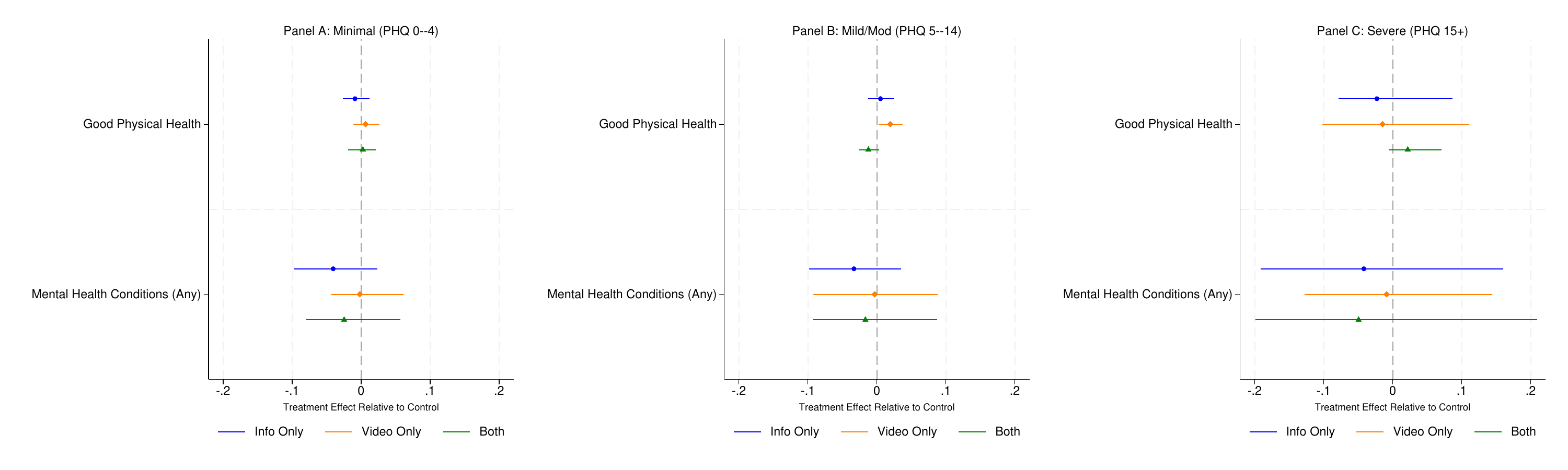}
\begin{minipage}{\textwidth}\vspace{0.5em}\footnotesize
\textit{Notes:} Bars are 95\% confidence intervals from a wild cluster bootstrap over the 17 autonomous communities. Each panel is one subgroup
\end{minipage}
\caption{PHQ-9 Heterogeneity (Severity Bands) — Self-Assessed Health (Follow-Up)}
\label{fig:phq_g3_health}
\end{figure}

%% file: Figures/Fig_PHQ_G4_Talking.tex
\begin{figure}[htbp]\centering
\includegraphics[width=\textwidth]{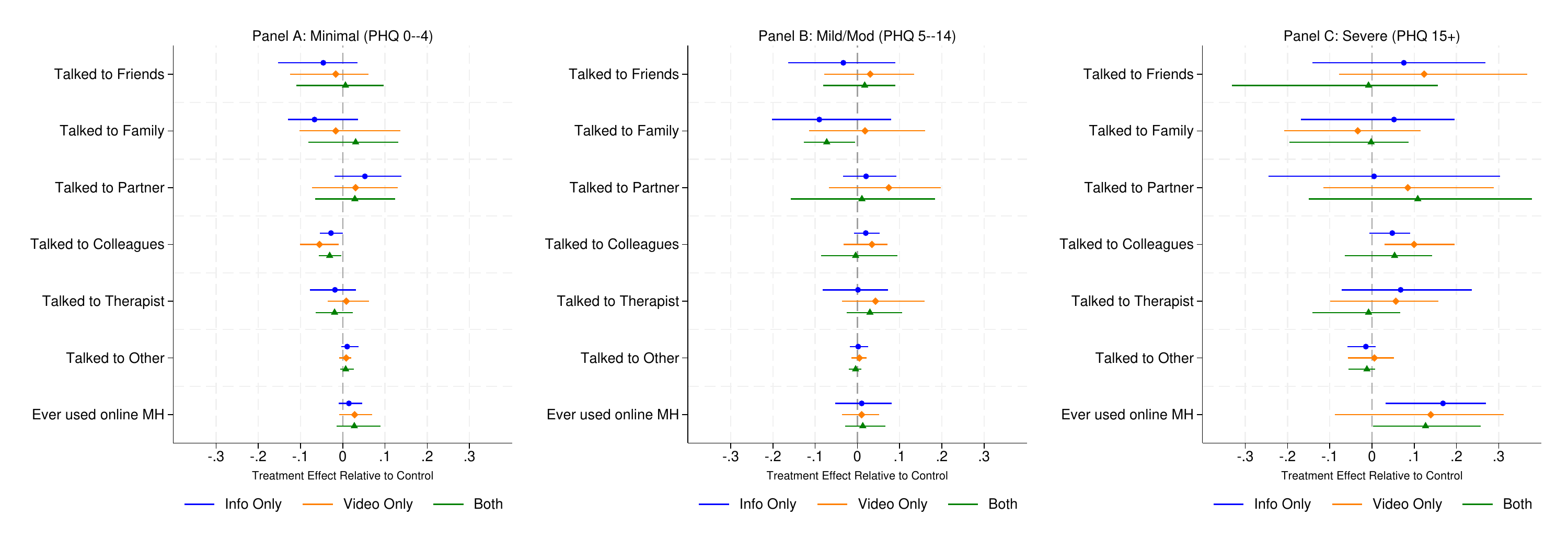}
\begin{minipage}{\textwidth}\vspace{0.5em}\footnotesize
\textit{Notes:} Bars are 95\% confidence intervals from a wild cluster bootstrap over the 17 autonomous communities. Each panel is one subgroup
\end{minipage}
\caption{PHQ-9 Heterogeneity (Severity Bands) — Talking to Others and MH App Use (Follow-Up)}
\label{fig:phq_g4_talking}
\end{figure}

%% file: Tables/Edu_G1_Norms.tex
\begin{table}[htbp]\centering\footnotesize
\def\sym#1{\ifmmode^{#1}\else\(^{#1}\)\fi}
\caption{Education Heterogeneity — Stigma Outcomes (SD Units)}\label{tab:edu_g1_norms}
\begin{threeparttable}
\begin{tabular}{l*{4}{c}}
\toprule
                    &\multicolumn{2}{c}{Immediate (Full Sample)}&\multicolumn{2}{c}{Follow-up}              \\\cmidrule(lr){2-3}\cmidrule(lr){4-5}
                    &\multicolumn{1}{c}{(1)}&\multicolumn{1}{c}{(2)}&\multicolumn{1}{c}{(3)}&\multicolumn{1}{c}{(4)}\\
                    &\multicolumn{1}{c}{Self stigma}&\multicolumn{1}{c}{Social stigma}&\multicolumn{1}{c}{Self stigma}&\multicolumn{1}{c}{Social stigma}\\
\midrule
Info Only&       0.007         &       0.027         &      -0.125         &       0.074         \\
                    &     (0.049)         &     (0.082)         &     (0.074)         &     (0.091)         \\
Video Only&      -0.084         &       0.019         &      -0.025         &      -0.014         \\
                    &     (0.047)         &     (0.059)         &     (0.087)         &     (0.060)         \\
Both    &      -0.026         &       0.045         &      -0.068         &       0.044         \\
                    &     (0.063)         &     (0.059)         &     (0.108)         &     (0.088)         \\
Undergraduate           &      -0.109\sym{*}  &       0.067\sym{*}  &      -0.096         &       0.213\sym{**} \\
                    &     (0.057)         &     (0.039)         &     (0.094)         &     (0.085)         \\
Postgraduate            &      -0.137         &       0.101         &      -0.222\sym{**} &       0.167         \\
                    &     (0.074)         &     (0.074)         &     (0.100)         &     (0.099)         \\
Info $\times$ Undergraduate&       0.019         &      -0.028         &       0.157         &      -0.154         \\
                    &     (0.071)         &     (0.105)         &     (0.111)         &     (0.139)         \\
Info $\times$ Postgraduate&      -0.097         &      -0.150         &       0.082         &      -0.244\sym{**} \\
                    &     (0.062)         &     (0.117)         &     (0.119)         &     (0.110)         \\
Video $\times$ Undergraduate&      -0.040         &      -0.023         &      -0.002         &      -0.078         \\
                    &     (0.077)         &     (0.073)         &     (0.110)         &     (0.098)         \\
Video $\times$ Postgraduate&      -0.040         &      -0.055         &      -0.097         &      -0.100         \\
                    &     (0.105)         &     (0.096)         &     (0.144)         &     (0.143)         \\
Both $\times$ Undergraduate&       0.053         &      -0.021         &       0.050         &      -0.194\sym{*}  \\
                    &     (0.076)         &     (0.052)         &     (0.129)         &     (0.097)         \\
Both $\times$ Postgraduate&      -0.071         &       0.117         &       0.062         &      -0.154         \\
                    &     (0.114)         &     (0.096)         &     (0.150)         &     (0.111)         \\
\midrule \multicolumn{5}{l}{\emph{Total effects ($\beta + \gamma$):}} \\
Info, Undergraduate&       0.026         &      -0.001         &       0.032         &      -0.080         \\
                    &     (0.062)         &     (0.042)         &     (0.073)         &     (0.087)         \\
Info, Postgraduate&      -0.090         &      -0.123         &      -0.043         &-0.170\sym{*}         \\
                    &     (0.052)         &     (0.068)         &     (0.093)         &     (0.077)         \\
Video, Undergraduate&      -0.124         &      -0.004         &      -0.027         &      -0.092         \\
                    &     (0.076)         &     (0.075)         &     (0.086)         &     (0.088)         \\
Video, Postgraduate&      -0.124         &      -0.036         &      -0.122         &      -0.115         \\
                    &     (0.084)         &     (0.058)         &     (0.101)         &     (0.103)         \\
Both, Undergraduate&       0.027         &       0.023         &      -0.018         &-0.150\sym{**}         \\
                    &     (0.045)         &     (0.046)         &     (0.057)         &     (0.051)         \\
Both, Postgraduate&      -0.097         &       0.162         &      -0.006         &      -0.109         \\
                    &     (0.061)         &     (0.086)         &     (0.080)         &     (0.099)         \\
Control mean        &       2.443         &       2.691         &       2.394         &       2.704         \\
Observations        &        4863         &        4863         &        3059         &        3059         \\
\bottomrule
\end{tabular}
\begin{tablenotes}[flushleft]
\item \textit{Notes:} The table reports intention to treat estimates for the information (\emph{Info Only}), testimonial (\emph{Video Only}) and combined (\emph{Both}) arms; the control group is the omitted category. Dependent variables are the self- and social-stigma scores (SSOSH, higher values denote greater stigma), measured immediately after treatment (columns 1--2) and at the follow up one month later (columns 3--4), expressed in control-group standard deviation units; the control mean is on the original 1--5 scale. Reference group: secondary/vocational education. Lower-panel entries are total effects (main effect plus interaction). All regressions include demographic controls and region fixed effects. \emph{Control mean} is the control-group mean of the dependent variable. Standard errors clustered at the CCAA level (17 clusters) are in parentheses. Stars are based on wild cluster bootstrap $p$-values. \sym{*}\,\(p<0.10\), \sym{**}\,\(p<0.05\), \sym{***}\,\(p<0.01\).
\end{tablenotes}
\end{threeparttable}
\end{table}

%% file: Tables/Edu_G2_HelpSeeking.tex
\begin{table}[htbp]\centering\footnotesize
\def\sym#1{\ifmmode^{#1}\else\(^{#1}\)\fi}
\caption{Education Heterogeneity — Professional Help-Seeking (Follow-Up)}\label{tab:edu_g2_helpseeking}
\begin{threeparttable}
\begin{tabular}{l*{6}{c}}
\toprule
                    &\multicolumn{2}{c}{Past 12 Months}         &\multicolumn{2}{c}{Past 1 Month}           &\multicolumn{2}{c}{Future 3 Months}        \\\cmidrule(lr){2-3}\cmidrule(lr){4-5}\cmidrule(lr){6-7}
                    &\multicolumn{1}{c}{(1)}&\multicolumn{1}{c}{(2)}&\multicolumn{1}{c}{(3)}&\multicolumn{1}{c}{(4)}&\multicolumn{1}{c}{(5)}&\multicolumn{1}{c}{(6)}\\
                    &\multicolumn{1}{c}{Psych}&\multicolumn{1}{c}{Nurse}&\multicolumn{1}{c}{Psych}&\multicolumn{1}{c}{Nurse}&\multicolumn{1}{c}{Psych}&\multicolumn{1}{c}{Nurse}\\
\midrule
Info Only&       0.010         &       0.033         &      -0.007         &       0.014         &      -0.029         &       0.037         \\
                    &     (0.029)         &     (0.040)         &     (0.018)         &     (0.032)         &     (0.024)         &     (0.040)         \\
Video Only&       0.030         &       0.007         &       0.037         &       0.012         &       0.019         &       0.018         \\
                    &     (0.020)         &     (0.047)         &     (0.021)         &     (0.033)         &     (0.028)         &     (0.028)         \\
Both    &       0.023         &       0.001         &       0.012         &      -0.018         &       0.023         &       0.009         \\
                    &     (0.030)         &     (0.050)         &     (0.013)         &     (0.030)         &     (0.026)         &     (0.030)         \\
Undergraduate           &       0.039         &      -0.015         &       0.047         &      -0.011         &       0.026         &       0.001         \\
                    &     (0.036)         &     (0.040)         &     (0.025)         &     (0.035)         &     (0.043)         &     (0.042)         \\
Postgraduate            &       0.060         &       0.017         &       0.047         &      -0.012         &       0.040         &      -0.012         \\
                    &     (0.032)         &     (0.069)         &     (0.029)         &     (0.050)         &     (0.031)         &     (0.043)         \\
Info $\times$ Undergraduate&      -0.031         &      -0.030         &       0.009         &      -0.010         &       0.028         &      -0.025         \\
                    &     (0.036)         &     (0.043)         &     (0.021)         &     (0.044)         &     (0.039)         &     (0.068)         \\
Info $\times$ Postgraduate&      -0.021         &      -0.067         &       0.011         &       0.011         &       0.049         &      -0.032         \\
                    &     (0.045)         &     (0.062)         &     (0.041)         &     (0.037)         &     (0.053)         &     (0.055)         \\
Video $\times$ Undergraduate&       0.003         &       0.050         &       0.007         &       0.031         &       0.017         &       0.000         \\
                    &     (0.035)         &     (0.051)         &     (0.045)         &     (0.032)         &     (0.047)         &     (0.052)         \\
Video $\times$ Postgraduate&       0.027         &       0.033         &       0.022         &       0.033         &       0.031         &      -0.002         \\
                    &     (0.027)         &     (0.098)         &     (0.032)         &     (0.055)         &     (0.047)         &     (0.043)         \\
Both $\times$ Undergraduate&       0.009         &       0.019         &       0.014         &       0.041         &      -0.032         &      -0.021         \\
                    &     (0.066)         &     (0.048)         &     (0.040)         &     (0.036)         &     (0.056)         &     (0.052)         \\
Both $\times$ Postgraduate&       0.012         &      -0.008         &       0.044         &       0.066         &       0.001         &       0.017         \\
                    &     (0.051)         &     (0.080)         &     (0.035)         &     (0.059)         &     (0.058)         &     (0.057)         \\
\midrule \multicolumn{7}{l}{\emph{Total effects ($\beta + \gamma$):}} \\
Info, Undergraduate&      -0.022         &       0.003         &       0.003         &       0.005         &      -0.001         &       0.012         \\
                    &     (0.022)         &     (0.041)         &     (0.018)         &     (0.037)         &     (0.027)         &     (0.040)         \\
Info, Postgraduate&      -0.011         &      -0.034         &       0.005         &       0.025         &       0.020         &       0.005         \\
                    &     (0.028)         &     (0.056)         &     (0.026)         &     (0.040)         &     (0.038)         &     (0.029)         \\
Video, Undergraduate&       0.032         &       0.057         &       0.044         &       0.043         &       0.036         &       0.018         \\
                    &     (0.037)         &     (0.041)         &     (0.033)         &     (0.026)         &     (0.033)         &     (0.036)         \\
Video, Postgraduate&0.057\sym{**}         &       0.040         &0.060\sym{**}         &       0.045         &       0.050         &       0.016         \\
                    &     (0.024)         &     (0.063)         &     (0.023)         &     (0.036)         &     (0.034)         &     (0.033)         \\
Both, Undergraduate&       0.033         &       0.020         &       0.026         &       0.023         &      -0.009         &      -0.011         \\
                    &     (0.041)         &     (0.030)         &     (0.034)         &     (0.023)         &     (0.040)         &     (0.032)         \\
Both, Postgraduate&       0.036         &      -0.007         &       0.056         &       0.048         &       0.024         &       0.027         \\
                    &     (0.034)         &     (0.042)         &     (0.034)         &     (0.034)         &     (0.043)         &     (0.037)         \\
Control mean        &       0.176         &       0.232         &       0.110         &       0.134         &       0.167         &       0.119         \\
Observations        &        2950         &        2928         &        2943         &        2918         &        2556         &        2560         \\
\bottomrule
\end{tabular}
\begin{tablenotes}[flushleft]
\item \textit{Notes:} The table reports intention to treat estimates for the information (\emph{Info Only}), testimonial (\emph{Video Only}) and combined (\emph{Both}) arms; the control group is the omitted category. Dependent variables are indicators for having visited a psychologist or a nurse/GP in the past twelve months and the past month, and for intending to do so in the next three months. Reference group: secondary/vocational education. Lower-panel entries are total effects (main effect plus interaction). All regressions include demographic controls and region fixed effects. \emph{Control mean} is the control-group mean of the dependent variable. Standard errors clustered at the CCAA level (17 clusters) are in parentheses. Stars are based on wild cluster bootstrap $p$-values. \sym{*}\,\(p<0.10\), \sym{**}\,\(p<0.05\), \sym{***}\,\(p<0.01\).
\end{tablenotes}
\end{threeparttable}
\end{table}

%% file: Tables/Edu_G3_Health.tex
\begin{table}[htbp]\centering\footnotesize
\def\sym#1{\ifmmode^{#1}\else\(^{#1}\)\fi}
\caption{Education Heterogeneity — Self-Assessed Health (Follow-Up)}\label{tab:edu_g3_health}
\begin{threeparttable}
\begin{tabular}{l*{2}{c}}
\toprule
                    &\multicolumn{1}{c}{(1)}&\multicolumn{1}{c}{(2)}\\
                    &\multicolumn{1}{c}{Good Physical Health}&\multicolumn{1}{c}{Mental Health Conditions (Any)}\\
\midrule
Info Only&      -0.028         &      -0.069         \\
                    &     (0.018)         &     (0.034)         \\
Video Only&      -0.042\sym{*}  &      -0.017         \\
                    &     (0.020)         &     (0.043)         \\
Both    &      -0.013         &      -0.032         \\
                    &     (0.011)         &     (0.031)         \\
Undergraduate           &      -0.032         &      -0.073         \\
                    &     (0.017)         &     (0.031)         \\
Postgraduate            &      -0.031         &      -0.067         \\
                    &     (0.019)         &     (0.035)         \\
Info $\times$ Undergraduate&       0.039         &       0.065\sym{*}  \\
                    &     (0.025)         &     (0.033)         \\
Info $\times$ Postgraduate&       0.035         &       0.045         \\
                    &     (0.027)         &     (0.033)         \\
Video $\times$ Undergraduate&       0.074\sym{**} &       0.048         \\
                    &     (0.019)         &     (0.033)         \\
Video $\times$ Postgraduate&       0.047\sym{*}  &       0.051         \\
                    &     (0.025)         &     (0.042)         \\
Both $\times$ Undergraduate&       0.004         &       0.009         \\
                    &     (0.015)         &     (0.035)         \\
Both $\times$ Postgraduate&       0.014         &       0.016         \\
                    &     (0.022)         &     (0.049)         \\
\midrule \multicolumn{3}{l}{\emph{Total effects ($\beta + \gamma$):}} \\
Info, Undergraduate&       0.011         &      -0.004         \\
                    &     (0.012)         &     (0.030)         \\
Info, Postgraduate&       0.007         &      -0.024         \\
                    &     (0.018)         &     (0.025)         \\
Video, Undergraduate&0.032\sym{***}         &       0.031         \\
                    &     (0.012)         &     (0.024)         \\
Video, Postgraduate&       0.006         &       0.034         \\
                    &     (0.014)         &     (0.020)         \\
Both, Undergraduate&      -0.009         &      -0.023         \\
                    &     (0.010)         &     (0.036)         \\
Both, Postgraduate&       0.001         &      -0.016         \\
                    &     (0.016)         &     (0.035)         \\
Control mean        &       0.956         &       0.252         \\
Observations        &        3059         &        2982         \\
\bottomrule
\end{tabular}
\begin{tablenotes}[flushleft]
\item \textit{Notes:} The table reports intention to treat estimates for the information (\emph{Info Only}), testimonial (\emph{Video Only}) and combined (\emph{Both}) arms; the control group is the omitted category. Dependent variables are indicators for good self-rated physical health and for any self-reported mental health condition, measured at the follow up one month later. Reference group: secondary/vocational education. Lower-panel entries are total effects (main effect plus interaction). All regressions include demographic controls and region fixed effects. \emph{Control mean} is the control-group mean of the dependent variable. Standard errors clustered at the CCAA level (17 clusters) are in parentheses. Stars are based on wild cluster bootstrap $p$-values. \sym{*}\,\(p<0.10\), \sym{**}\,\(p<0.05\), \sym{***}\,\(p<0.01\).
\end{tablenotes}
\end{threeparttable}
\end{table}

%% file: Tables/Edu_G4_Talking.tex
\begin{table}[htbp]\centering\scriptsize\setlength{\tabcolsep}{1pt}\caption{Education Heterogeneity — Talking to Others and MH App Use (Follow-Up)}\label{tab:edu_g4_talking}\settowidth{\Lw}{\scriptsize Video $\times$ Undergraduate}\addtolength{\Lw}{3pt}
\setlength{\Cw}{\dimexpr(\textwidth-\Lw)/9-2\tabcolsep\relax}
\begin{threeparttable}
\begin{tabular}{@{}L*{9}{C}@{}}\toprule
                    &(1)&(2)&(3)&(4)&(5)&(6)&(7)&(8)&(9)\\
                    &Friends&Family&Partner&Colleague&Therapist&Other&Any&Total&MH App\\
\midrule
Info Only&       0.019         &      -0.023         &       0.039         &       0.032         &      -0.011         &       0.007         &       0.045         &       0.063         &       0.038         \\
                    &     (0.045)         &     (0.032)         &     (0.035)         &     (0.022)         &     (0.018)         &     (0.012)         &     (0.037)         &     (0.095)         &     (0.023)         \\
Video Only&       0.062         &      -0.006         &       0.046         &       0.038\sym{*}  &       0.036         &       0.019         &       0.016         &       0.195\sym{*}  &       0.040         \\
                    &     (0.056)         &     (0.038)         &     (0.036)         &     (0.016)         &     (0.029)         &     (0.013)         &     (0.032)         &     (0.085)         &     (0.032)         \\
Both    &       0.062         &      -0.031         &       0.047         &       0.029         &      -0.003         &       0.017         &       0.016         &       0.121\sym{*}  &       0.014         \\
                    &     (0.033)         &     (0.034)         &     (0.033)         &     (0.029)         &     (0.015)         &     (0.011)         &     (0.025)         &     (0.052)         &     (0.024)         \\
Undergraduate           &       0.137\sym{**} &       0.075\sym{*}  &       0.034         &       0.028         &       0.038         &       0.008         &       0.066\sym{***}&       0.321\sym{***}&       0.040\sym{**} \\
                    &     (0.047)         &     (0.035)         &     (0.033)         &     (0.017)         &     (0.023)         &     (0.005)         &     (0.024)         &     (0.076)         &     (0.015)         \\
Postgraduate            &       0.161\sym{*}  &       0.042         &       0.098\sym{***}&       0.088\sym{***}&       0.047\sym{**} &       0.012         &       0.048\sym{*}  &       0.448\sym{***}&       0.029         \\
                    &     (0.066)         &     (0.037)         &     (0.027)         &     (0.022)         &     (0.022)         &     (0.007)         &     (0.026)         &     (0.084)         &     (0.026)         \\
Info $\times$ Undergraduate&      -0.121\sym{**} &      -0.049         &      -0.027         &      -0.046\sym{*}  &      -0.013         &      -0.006         &      -0.098\sym{***}&      -0.261\sym{*}  &      -0.069\sym{**} \\
                    &     (0.050)         &     (0.041)         &     (0.058)         &     (0.024)         &     (0.022)         &     (0.014)         &     (0.029)         &     (0.113)         &     (0.018)         \\
Info $\times$ Postgraduate&      -0.020         &      -0.010         &       0.025         &      -0.062         &       0.018         &      -0.000         &       0.007         &      -0.048         &      -0.019         \\
                    &     (0.071)         &     (0.045)         &     (0.034)         &     (0.039)         &     (0.046)         &     (0.019)         &     (0.043)         &     (0.098)         &     (0.033)         \\
Video $\times$ Undergraduate&      -0.099         &      -0.029         &       0.015         &      -0.037         &      -0.025         &      -0.009         &      -0.034         &      -0.185         &      -0.077\sym{*}  \\
                    &     (0.054)         &     (0.043)         &     (0.061)         &     (0.026)         &     (0.033)         &     (0.017)         &     (0.044)         &     (0.132)         &     (0.034)         \\
Video $\times$ Postgraduate&      -0.062         &       0.069         &      -0.025         &      -0.081\sym{**} &      -0.009         &      -0.015         &       0.023         &      -0.123         &      -0.002         \\
                    &     (0.095)         &     (0.075)         &     (0.058)         &     (0.026)         &     (0.038)         &     (0.021)         &     (0.042)         &     (0.156)         &     (0.044)         \\
Both $\times$ Undergraduate&      -0.124\sym{**} &      -0.026         &      -0.023         &      -0.033\sym{*}  &      -0.019         &      -0.015         &      -0.051         &      -0.241\sym{**} &       0.010         \\
                    &     (0.057)         &     (0.053)         &     (0.036)         &     (0.018)         &     (0.031)         &     (0.014)         &     (0.038)         &     (0.082)         &     (0.037)         \\
Both $\times$ Postgraduate&      -0.050         &       0.086\sym{*}  &      -0.015         &      -0.079\sym{*}  &       0.006         &      -0.022\sym{**} &       0.039         &      -0.074         &      -0.001         \\
                    &     (0.049)         &     (0.046)         &     (0.045)         &     (0.035)         &     (0.033)         &     (0.012)         &     (0.032)         &     (0.081)         &     (0.048)         \\
\midrule \multicolumn{10}{l}{\emph{Total effects ($\beta + \gamma$):}} \\
Info, Undergraduate&-0.102\sym{*}         &-0.072\sym{**}         &       0.012         &      -0.013         &      -0.023         &       0.000         &-0.053\sym{**}         &-0.198\sym{***}         &      -0.031         \\
                    &     (0.047)         &     (0.030)         &     (0.045)         &     (0.016)         &     (0.021)         &     (0.007)         &     (0.027)         &     (0.063)         &     (0.022)         \\
Info, Postgraduate&      -0.001         &      -0.033         &0.065\sym{*}         &      -0.029         &       0.007         &       0.007         &0.051\sym{**}         &       0.015         &       0.019         \\
                    &     (0.040)         &     (0.045)         &     (0.032)         &     (0.025)         &     (0.037)         &     (0.011)         &     (0.020)         &     (0.064)         &     (0.029)         \\
Video, Undergraduate&      -0.037         &      -0.035         &       0.061         &       0.001         &       0.011         &       0.010         &      -0.018         &       0.010         &-0.037\sym{**}         \\
                    &     (0.036)         &     (0.031)         &     (0.041)         &     (0.023)         &     (0.024)         &     (0.012)         &     (0.028)         &     (0.079)         &     (0.013)         \\
Video, Postgraduate&      -0.000         &       0.063         &       0.021         &-0.044\sym{*}         &       0.028         &       0.004         &       0.038         &       0.072         &       0.038         \\
                    &     (0.049)         &     (0.056)         &     (0.040)         &     (0.021)         &     (0.029)         &     (0.010)         &     (0.032)         &     (0.098)         &     (0.023)         \\
Both, Undergraduate&      -0.062         &      -0.057         &       0.025         &      -0.004         &      -0.022         &       0.002         &      -0.036         &      -0.119         &       0.025         \\
                    &     (0.052)         &     (0.050)         &     (0.034)         &     (0.025)         &     (0.023)         &     (0.007)         &     (0.031)         &     (0.083)         &     (0.035)         \\
Both, Postgraduate&       0.012         &       0.055         &       0.033         &      -0.050         &       0.003         &      -0.005         &0.055\sym{*}         &       0.047         &       0.013         \\
                    &     (0.029)         &     (0.037)         &     (0.039)         &     (0.030)         &     (0.025)         &     (0.008)         &     (0.025)         &     (0.078)         &     (0.031)         \\
Control mean        &       0.404         &       0.346         &       0.434         &       0.072         &       0.113         &       0.008         &       0.752         &       1.376         &       0.106         \\
Observations        &        3059         &        3059         &        3059         &        3059         &        3059         &        3059         &        3059         &        3059         &        3059         \\
\bottomrule
 \end{tabular}
\begin{tablenotes}[flushleft]
\item \textit{Notes:} The table reports intention to treat estimates for the information (\emph{Info Only}), testimonial (\emph{Video Only}) and combined (\emph{Both}) arms; the control group is the omitted category. Dependent variables are indicators for having talked to friends, family, a partner, colleagues, a therapist, or others for support in the last month when feeling sad or stressed (columns 1--6; multiple answers allowed), for having talked to anyone (column 7), the number of contacts (column 8), and use of an online mental health app (column 9), measured at the follow up one month later. Reference group: secondary/vocational education. Lower-panel entries are total effects (main effect plus interaction). All regressions include demographic controls and region fixed effects. \emph{Control mean} is the control-group mean of the dependent variable. Standard errors clustered at the CCAA level (17 clusters) are in parentheses. Stars are based on wild cluster bootstrap $p$-values. \sym{*}\,\(p<0.10\), \sym{**}\,\(p<0.05\), \sym{***}\,\(p<0.01\).
\end{tablenotes}
\end{threeparttable}\end{table}

%% file: Figures/Fig_Edu_G1_Norms_z.tex
\begin{figure}[htbp]\centering
\includegraphics[width=\textwidth]{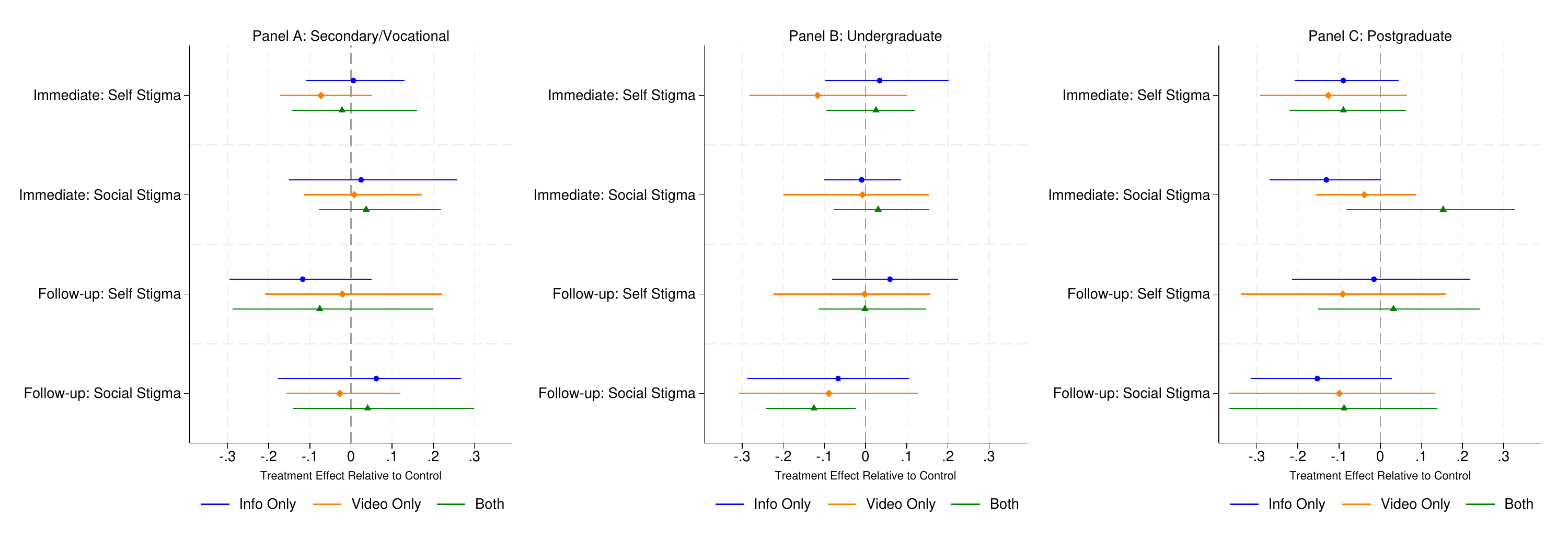}
\begin{minipage}{\textwidth}\vspace{0.5em}\footnotesize
\textit{Notes:} Bars are 95\% confidence intervals from a wild cluster bootstrap over the 17 autonomous communities. Each panel is one subgroup
\end{minipage}
\caption{Education Heterogeneity — Stigma Outcomes (SD Units)}
\label{fig:edu_g1_norms_z}
\end{figure}

%% file: Figures/Fig_Edu_G2_HelpSeeking.tex
\begin{figure}[htbp]\centering
\includegraphics[width=\textwidth]{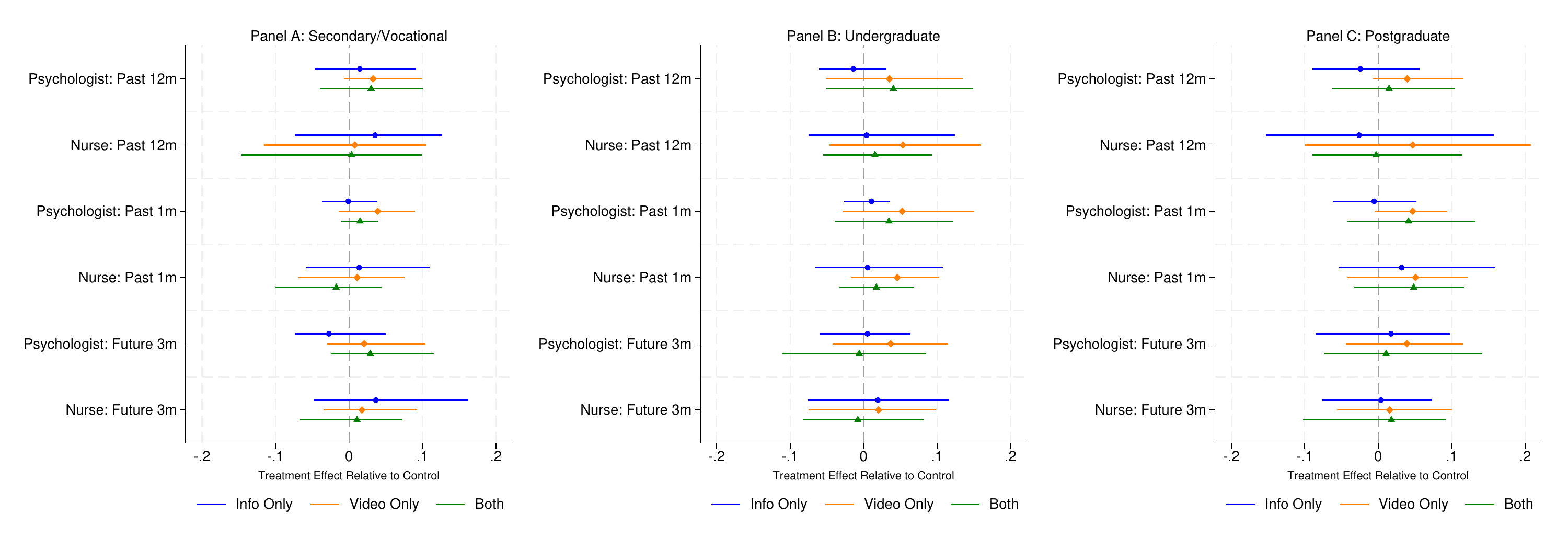}
\begin{minipage}{\textwidth}\vspace{0.5em}\footnotesize
\textit{Notes:} Bars are 95\% confidence intervals from a wild cluster bootstrap over the 17 autonomous communities. Each panel is one subgroup
\end{minipage}
\caption{Education Heterogeneity — Professional Help-Seeking (Follow-Up)}
\label{fig:edu_g2_helpseeking}
\end{figure}

%% file: Figures/Fig_Edu_G3_Health.tex
\begin{figure}[htbp]\centering
\includegraphics[width=\textwidth]{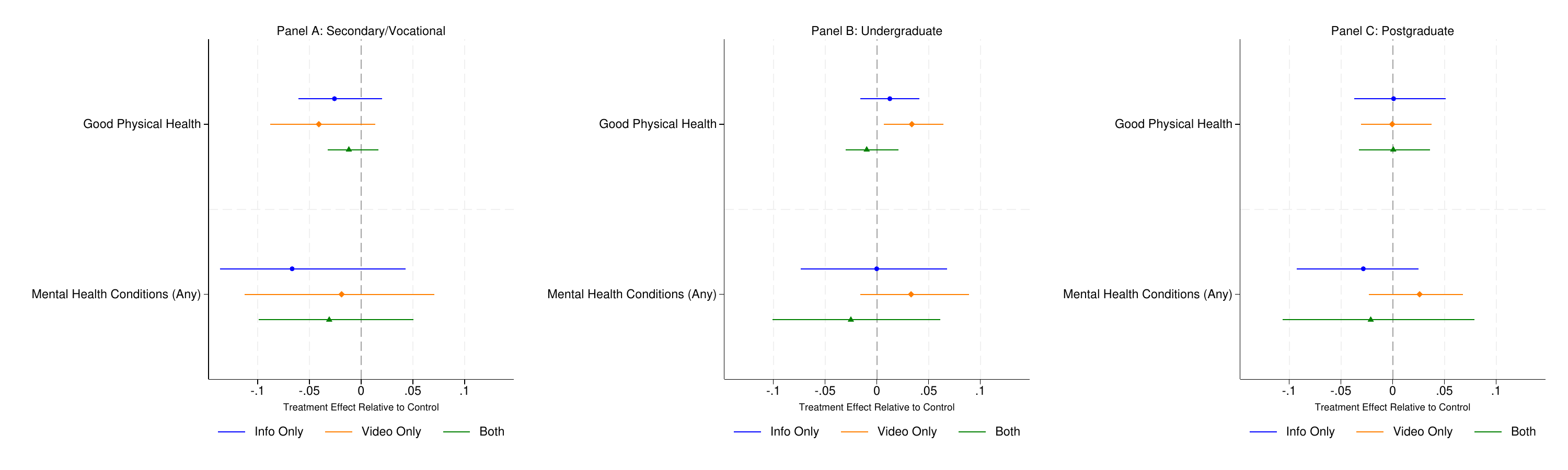}
\begin{minipage}{\textwidth}\vspace{0.5em}\footnotesize
\textit{Notes:} Bars are 95\% confidence intervals from a wild cluster bootstrap over the 17 autonomous communities. Each panel is one subgroup
\end{minipage}
\caption{Education Heterogeneity — Self-Assessed Health (Follow-Up)}
\label{fig:edu_g3_health}
\end{figure}

%% file: Figures/Fig_Edu_G4_Talking.tex
\begin{figure}[htbp]\centering
\includegraphics[width=\textwidth]{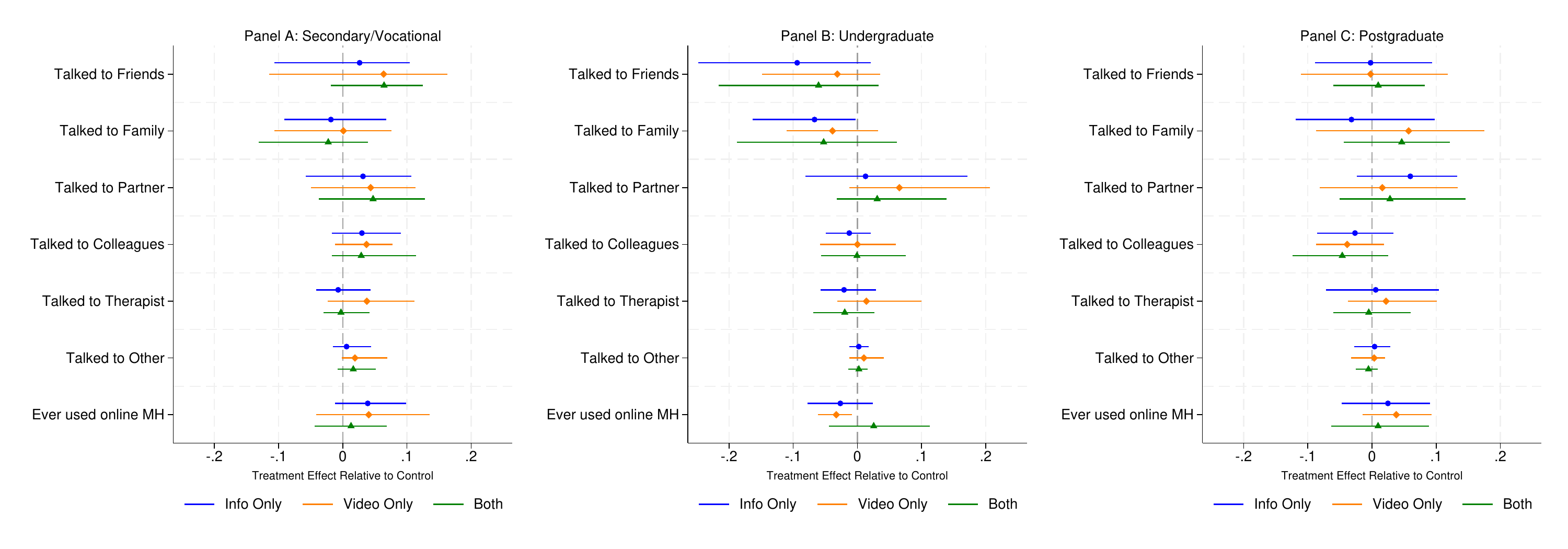}
\begin{minipage}{\textwidth}\vspace{0.5em}\footnotesize
\textit{Notes:} Bars are 95\% confidence intervals from a wild cluster bootstrap over the 17 autonomous communities. Each panel is one subgroup
\end{minipage}
\caption{Education Heterogeneity — Talking to Others and MH App Use (Follow-Up)}
\label{fig:edu_g4_talking}
\end{figure}

%% file: Tables/Age_G1_Norms.tex
\begin{table}[htbp]\centering\footnotesize
\def\sym#1{\ifmmode^{#1}\else\(^{#1}\)\fi}
\caption{Age Heterogeneity — Stigma Outcomes (SD Units)}\label{tab:age_g1_norms}
\begin{threeparttable}
\begin{tabular}{l*{4}{c}}
\toprule
                    &\multicolumn{2}{c}{Immediate (Full Sample)}&\multicolumn{2}{c}{Follow-up}              \\\cmidrule(lr){2-3}\cmidrule(lr){4-5}
                    &\multicolumn{1}{c}{(1)}&\multicolumn{1}{c}{(2)}&\multicolumn{1}{c}{(3)}&\multicolumn{1}{c}{(4)}\\
                    &\multicolumn{1}{c}{Self stigma}&\multicolumn{1}{c}{Social stigma}&\multicolumn{1}{c}{Self stigma}&\multicolumn{1}{c}{Social stigma}\\
\midrule
Info Only&      -0.085         &      -0.055         &      -0.227\sym{**} &       0.168         \\
                    &     (0.059)         &     (0.065)         &     (0.080)         &     (0.123)         \\
Video Only&      -0.184\sym{*}  &      -0.027         &      -0.136         &      -0.280\sym{**} \\
                    &     (0.082)         &     (0.097)         &     (0.098)         &     (0.085)         \\
Both    &       0.003         &       0.064         &       0.046         &      -0.025         \\
                    &     (0.044)         &     (0.077)         &     (0.133)         &     (0.191)         \\
Age 23-28           &      -0.163\sym{**} &      -0.151\sym{*}  &      -0.177         &      -0.169         \\
                    &     (0.069)         &     (0.065)         &     (0.146)         &     (0.180)         \\
Age 29+             &      -0.217\sym{***}&      -0.101         &      -0.436\sym{***}&      -0.174         \\
                    &     (0.043)         &     (0.063)         &     (0.146)         &     (0.120)         \\
Info $\times$ Age 23-28&       0.173         &       0.130         &       0.156         &      -0.289         \\
                    &     (0.105)         &     (0.090)         &     (0.135)         &     (0.184)         \\
Info $\times$ Age 29+&       0.046         &      -0.018         &       0.241\sym{**} &      -0.242\sym{*}  \\
                    &     (0.073)         &     (0.070)         &     (0.117)         &     (0.114)         \\
Video $\times$ Age 23-28&       0.157         &       0.095         &      -0.026         &       0.312\sym{*}  \\
                    &     (0.141)         &     (0.127)         &     (0.130)         &     (0.152)         \\
Video $\times$ Age 29+&       0.062         &      -0.007         &       0.150         &       0.203\sym{*}  \\
                    &     (0.092)         &     (0.091)         &     (0.139)         &     (0.101)         \\
Both $\times$ Age 23-28&      -0.017         &      -0.000         &      -0.222         &      -0.056         \\
                    &     (0.089)         &     (0.106)         &     (0.191)         &     (0.246)         \\
Both $\times$ Age 29+&      -0.053         &       0.012         &      -0.030         &      -0.043         \\
                    &     (0.073)         &     (0.097)         &     (0.137)         &     (0.198)         \\
\midrule \multicolumn{5}{l}{\emph{Total effects ($\beta + \gamma$):}} \\
Info, Age 23-28&       0.087         &       0.075         &      -0.071         &      -0.121         \\
                    &     (0.077)         &     (0.069)         &     (0.098)         &     (0.108)         \\
Info, Age 29+&      -0.040         &      -0.074         &       0.014         &      -0.073         \\
                    &     (0.039)         &     (0.050)         &     (0.050)         &     (0.056)         \\
Video, Age 23-28&      -0.027         &       0.067         &-0.162\sym{**}         &       0.032         \\
                    &     (0.087)         &     (0.075)         &     (0.070)         &     (0.113)         \\
Video, Age 29+&-0.122\sym{**}         &      -0.035         &       0.014         &      -0.077         \\
                    &     (0.040)         &     (0.054)         &     (0.070)         &     (0.054)         \\
Both, Age 23-28&      -0.014         &       0.064         &      -0.176         &      -0.081         \\
                    &     (0.077)         &     (0.092)         &     (0.098)         &     (0.115)         \\
Both, Age 29+&      -0.050         &       0.077         &       0.016         &      -0.068         \\
                    &     (0.047)         &     (0.063)         &     (0.054)         &     (0.065)         \\
Control mean        &       2.443         &       2.691         &       2.394         &       2.704         \\
Observations        &        4863         &        4863         &        3059         &        3059         \\
\bottomrule
\end{tabular}
\begin{tablenotes}[flushleft]
\item \textit{Notes:} The table reports intention to treat estimates for the information (\emph{Info Only}), testimonial (\emph{Video Only}) and combined (\emph{Both}) arms; the control group is the omitted category. Dependent variables are the self- and social-stigma scores (SSOSH, higher values denote greater stigma), measured immediately after treatment (columns 1--2) and at the follow up one month later (columns 3--4), expressed in control-group standard deviation units; the control mean is on the original 1--5 scale. Reference group: age 16--22. Lower-panel entries are total effects (main effect plus interaction). All regressions include demographic controls and region fixed effects. \emph{Control mean} is the control-group mean of the dependent variable. Standard errors clustered at the CCAA level (17 clusters) are in parentheses. Stars are based on wild cluster bootstrap $p$-values. \sym{*}\,\(p<0.10\), \sym{**}\,\(p<0.05\), \sym{***}\,\(p<0.01\).
\end{tablenotes}
\end{threeparttable}
\end{table}

%% file: Tables/Age_G2_HelpSeeking.tex
\begin{table}[htbp]\centering\footnotesize
\def\sym#1{\ifmmode^{#1}\else\(^{#1}\)\fi}
\caption{Age Heterogeneity — Professional Help-Seeking (Follow-Up)}\label{tab:age_g2_helpseeking}
\begin{threeparttable}
\begin{tabular}{l*{6}{c}}
\toprule
                    &\multicolumn{2}{c}{Past 12 Months}         &\multicolumn{2}{c}{Past 1 Month}           &\multicolumn{2}{c}{Future 3 Months}        \\\cmidrule(lr){2-3}\cmidrule(lr){4-5}\cmidrule(lr){6-7}
                    &\multicolumn{1}{c}{(1)}&\multicolumn{1}{c}{(2)}&\multicolumn{1}{c}{(3)}&\multicolumn{1}{c}{(4)}&\multicolumn{1}{c}{(5)}&\multicolumn{1}{c}{(6)}\\
                    &\multicolumn{1}{c}{Psych}&\multicolumn{1}{c}{Nurse}&\multicolumn{1}{c}{Psych}&\multicolumn{1}{c}{Nurse}&\multicolumn{1}{c}{Psych}&\multicolumn{1}{c}{Nurse}\\
\midrule
Info Only&       0.050         &      -0.057         &       0.028         &      -0.042         &       0.048         &      -0.049         \\
                    &     (0.048)         &     (0.078)         &     (0.042)         &     (0.058)         &     (0.037)         &     (0.057)         \\
Video Only&       0.051         &      -0.070         &       0.040         &      -0.011         &       0.067         &       0.057         \\
                    &     (0.079)         &     (0.074)         &     (0.055)         &     (0.064)         &     (0.048)         &     (0.067)         \\
Both    &       0.012         &      -0.094         &      -0.010         &      -0.038         &       0.038         &       0.000         \\
                    &     (0.041)         &     (0.071)         &     (0.031)         &     (0.053)         &     (0.044)         &     (0.042)         \\
Age 23-28           &       0.027         &      -0.079\sym{*}  &      -0.007         &      -0.069         &       0.085\sym{**} &       0.003         \\
                    &     (0.053)         &     (0.044)         &     (0.035)         &     (0.045)         &     (0.036)         &     (0.050)         \\
Age 29+             &       0.037         &      -0.067         &       0.005         &      -0.049         &       0.103\sym{**} &       0.014         \\
                    &     (0.050)         &     (0.062)         &     (0.045)         &     (0.060)         &     (0.041)         &     (0.058)         \\
Info $\times$ Age 23-28&      -0.060         &       0.062         &      -0.025         &       0.048         &      -0.100         &       0.046         \\
                    &     (0.046)         &     (0.058)         &     (0.049)         &     (0.049)         &     (0.065)         &     (0.065)         \\
Info $\times$ Age 29+&      -0.071         &       0.069         &      -0.037         &       0.072         &      -0.042         &       0.096         \\
                    &     (0.057)         &     (0.082)         &     (0.058)         &     (0.068)         &     (0.049)         &     (0.064)         \\
Video $\times$ Age 23-28&       0.021         &       0.100\sym{*}  &       0.035         &       0.036         &      -0.028         &      -0.085         \\
                    &     (0.065)         &     (0.040)         &     (0.052)         &     (0.042)         &     (0.048)         &     (0.076)         \\
Video $\times$ Age 29+&      -0.032         &       0.125         &      -0.007         &       0.055         &      -0.043         &      -0.026         \\
                    &     (0.084)         &     (0.083)         &     (0.060)         &     (0.079)         &     (0.048)         &     (0.078)         \\
Both $\times$ Age 23-28&       0.014         &       0.074         &       0.053         &       0.021         &      -0.020         &      -0.010         \\
                    &     (0.059)         &     (0.060)         &     (0.052)         &     (0.047)         &     (0.057)         &     (0.051)         \\
Both $\times$ Age 29+&       0.025         &       0.131         &       0.043         &       0.081         &      -0.032         &       0.018         \\
                    &     (0.060)         &     (0.075)         &     (0.057)         &     (0.069)         &     (0.062)         &     (0.048)         \\
\midrule \multicolumn{7}{l}{\emph{Total effects ($\beta + \gamma$):}} \\
Info, Age 23-28&      -0.010         &       0.005         &       0.003         &       0.006         &      -0.052         &      -0.003         \\
                    &     (0.029)         &     (0.042)         &     (0.027)         &     (0.037)         &     (0.042)         &     (0.015)         \\
Info, Age 29+&      -0.021         &       0.012         &      -0.009         &       0.030         &       0.006         &0.047\sym{*}         \\
                    &     (0.016)         &     (0.034)         &     (0.020)         &     (0.032)         &     (0.020)         &     (0.024)         \\
Video, Age 23-28&0.072\sym{**}         &       0.031         &0.075\sym{***}         &       0.025         &       0.039         &      -0.027         \\
                    &     (0.033)         &     (0.046)         &     (0.025)         &     (0.035)         &     (0.031)         &     (0.025)         \\
Video, Age 29+&       0.019         &0.056\sym{**}         &0.033\sym{**}         &       0.045         &       0.025         &       0.032         \\
                    &     (0.019)         &     (0.023)         &     (0.014)         &     (0.026)         &     (0.018)         &     (0.021)         \\
Both, Age 23-28&       0.026         &      -0.021         &       0.043         &      -0.017         &       0.018         &      -0.009         \\
                    &     (0.027)         &     (0.034)         &     (0.029)         &     (0.028)         &     (0.029)         &     (0.030)         \\
Both, Age 29+&       0.037         &       0.036         &       0.033         &       0.042         &       0.005         &       0.018         \\
                    &     (0.026)         &     (0.024)         &     (0.027)         &     (0.022)         &     (0.026)         &     (0.018)         \\
Control mean        &       0.176         &       0.232         &       0.110         &       0.134         &       0.167         &       0.119         \\
Observations        &        2950         &        2928         &        2943         &        2918         &        2556         &        2560         \\
\bottomrule
\end{tabular}
\begin{tablenotes}[flushleft]
\item \textit{Notes:} The table reports intention to treat estimates for the information (\emph{Info Only}), testimonial (\emph{Video Only}) and combined (\emph{Both}) arms; the control group is the omitted category. Dependent variables are indicators for having visited a psychologist or a nurse/GP in the past twelve months and the past month, and for intending to do so in the next three months. Reference group: age 16--22. Lower-panel entries are total effects (main effect plus interaction). All regressions include demographic controls and region fixed effects. \emph{Control mean} is the control-group mean of the dependent variable. Standard errors clustered at the CCAA level (17 clusters) are in parentheses. Stars are based on wild cluster bootstrap $p$-values. \sym{*}\,\(p<0.10\), \sym{**}\,\(p<0.05\), \sym{***}\,\(p<0.01\).
\end{tablenotes}
\end{threeparttable}
\end{table}

%% file: Tables/Age_G3_Health.tex
\begin{table}[htbp]\centering\footnotesize
\def\sym#1{\ifmmode^{#1}\else\(^{#1}\)\fi}
\caption{Age Heterogeneity — Self-Assessed Health (Follow-Up)}\label{tab:age_g3_health}
\begin{threeparttable}
\begin{tabular}{l*{2}{c}}
\toprule
                    &\multicolumn{1}{c}{(1)}&\multicolumn{1}{c}{(2)}\\
                    &\multicolumn{1}{c}{Good Physical Health}&\multicolumn{1}{c}{Mental Health Conditions (Any)}\\
\midrule
Info Only&      -0.015         &      -0.059         \\
                    &     (0.023)         &     (0.055)         \\
Video Only&      -0.009         &       0.028         \\
                    &     (0.020)         &     (0.075)         \\
Both    &      -0.022         &       0.001         \\
                    &     (0.033)         &     (0.057)         \\
Age 23-28           &      -0.008         &       0.039         \\
                    &     (0.010)         &     (0.039)         \\
Age 29+             &      -0.011         &       0.047         \\
                    &     (0.013)         &     (0.028)         \\
Info $\times$ Age 23-28&       0.006         &       0.024         \\
                    &     (0.027)         &     (0.059)         \\
Info $\times$ Age 29+&       0.016         &       0.029         \\
                    &     (0.028)         &     (0.061)         \\
Video $\times$ Age 23-28&       0.020         &      -0.007         \\
                    &     (0.025)         &     (0.066)         \\
Video $\times$ Age 29+&       0.002         &      -0.021         \\
                    &     (0.023)         &     (0.075)         \\
Both $\times$ Age 23-28&       0.020         &      -0.029         \\
                    &     (0.035)         &     (0.062)         \\
Both $\times$ Age 29+&       0.015         &      -0.028         \\
                    &     (0.037)         &     (0.053)         \\
\midrule \multicolumn{3}{l}{\emph{Total effects ($\beta + \gamma$):}} \\
Info, Age 23-28&      -0.009         &      -0.036         \\
                    &     (0.014)         &     (0.043)         \\
Info, Age 29+&       0.001         &      -0.031         \\
                    &     (0.011)         &     (0.032)         \\
Video, Age 23-28&       0.011         &       0.022         \\
                    &     (0.015)         &     (0.040)         \\
Video, Age 29+&      -0.006         &       0.008         \\
                    &     (0.013)         &     (0.026)         \\
Both, Age 23-28&      -0.002         &      -0.028         \\
                    &     (0.011)         &     (0.034)         \\
Both, Age 29+&      -0.007         &      -0.027         \\
                    &     (0.010)         &     (0.024)         \\
Control mean        &       0.956         &       0.252         \\
Observations        &        3059         &        2982         \\
\bottomrule
\end{tabular}
\begin{tablenotes}[flushleft]
\item \textit{Notes:} The table reports intention to treat estimates for the information (\emph{Info Only}), testimonial (\emph{Video Only}) and combined (\emph{Both}) arms; the control group is the omitted category. Dependent variables are indicators for good self-rated physical health and for any self-reported mental health condition, measured at the follow up one month later. Reference group: age 16--22. Lower-panel entries are total effects (main effect plus interaction). All regressions include demographic controls and region fixed effects. \emph{Control mean} is the control-group mean of the dependent variable. Standard errors clustered at the CCAA level (17 clusters) are in parentheses. Stars are based on wild cluster bootstrap $p$-values. \sym{*}\,\(p<0.10\), \sym{**}\,\(p<0.05\), \sym{***}\,\(p<0.01\).
\end{tablenotes}
\end{threeparttable}
\end{table}

%% file: Tables/Age_G4_Talking.tex
\begin{table}[htbp]\centering\scriptsize\setlength{\tabcolsep}{1pt}\caption{Age Heterogeneity — Talking to Others and MH App Use (Follow-Up)}\label{tab:age_g4_talking}\settowidth{\Lw}{\scriptsize Video $\times$ Age 23-28}\addtolength{\Lw}{3pt}
\setlength{\Cw}{\dimexpr(\textwidth-\Lw)/9-2\tabcolsep\relax}
\begin{threeparttable}
\begin{tabular}{@{}L*{9}{C}@{}}\toprule
                    &(1)&(2)&(3)&(4)&(5)&(6)&(7)&(8)&(9)\\
                    &Friends&Family&Partner&Colleague&Therapist&Other&Any&Total&MH App\\
\midrule
Info Only&      -0.008         &       0.036         &       0.043         &       0.001         &      -0.022         &      -0.004         &       0.066         &       0.045         &       0.088\sym{*}  \\
                    &     (0.074)         &     (0.071)         &     (0.056)         &     (0.034)         &     (0.041)         &     (0.014)         &     (0.044)         &     (0.112)         &     (0.040)         \\
Video Only&       0.037         &       0.145         &       0.057         &       0.021         &       0.012         &       0.001         &       0.098         &       0.273\sym{*}  &       0.009         \\
                    &     (0.079)         &     (0.063)         &     (0.063)         &     (0.032)         &     (0.057)         &     (0.016)         &     (0.056)         &     (0.119)         &     (0.047)         \\
Both    &       0.017         &       0.010         &       0.075         &       0.032         &      -0.011         &      -0.004         &       0.022         &       0.119         &       0.010         \\
                    &     (0.068)         &     (0.071)         &     (0.049)         &     (0.056)         &     (0.029)         &     (0.016)         &     (0.073)         &     (0.121)         &     (0.041)         \\
Age 23-28           &      -0.022         &       0.070         &       0.028         &      -0.006         &      -0.023         &      -0.005         &       0.060         &       0.042         &       0.069\sym{**} \\
                    &     (0.051)         &     (0.038)         &     (0.043)         &     (0.026)         &     (0.036)         &     (0.015)         &     (0.040)         &     (0.085)         &     (0.030)         \\
Age 29+             &      -0.002         &       0.043         &       0.111\sym{*}  &       0.024         &       0.030         &      -0.003         &       0.124\sym{**} &       0.203\sym{*}  &       0.039         \\
                    &     (0.046)         &     (0.050)         &     (0.043)         &     (0.019)         &     (0.040)         &     (0.015)         &     (0.037)         &     (0.098)         &     (0.038)         \\
Info $\times$ Age 23-28&      -0.019         &      -0.106         &       0.020         &       0.016         &       0.033         &       0.013         &      -0.059         &      -0.043         &      -0.082         \\
                    &     (0.080)         &     (0.071)         &     (0.069)         &     (0.051)         &     (0.033)         &     (0.015)         &     (0.058)         &     (0.151)         &     (0.049)         \\
Info $\times$ Age 29+&      -0.021         &      -0.081         &      -0.017         &      -0.012         &       0.007         &       0.009         &      -0.058         &      -0.115         &      -0.096         \\
                    &     (0.074)         &     (0.102)         &     (0.051)         &     (0.035)         &     (0.047)         &     (0.015)         &     (0.052)         &     (0.160)         &     (0.043)         \\
Video $\times$ Age 23-28&       0.030         &      -0.143         &      -0.013         &      -0.009         &       0.045         &       0.010         &      -0.062         &      -0.079         &      -0.019         \\
                    &     (0.082)         &     (0.083)         &     (0.071)         &     (0.036)         &     (0.049)         &     (0.019)         &     (0.059)         &     (0.119)         &     (0.053)         \\
Video $\times$ Age 29+&      -0.059         &      -0.166         &      -0.015         &      -0.033         &       0.001         &       0.012         &      -0.115         &      -0.261         &       0.016         \\
                    &     (0.079)         &     (0.086)         &     (0.078)         &     (0.040)         &     (0.059)         &     (0.014)         &     (0.074)         &     (0.179)         &     (0.054)         \\
Both $\times$ Age 23-28&      -0.003         &      -0.025         &      -0.003         &      -0.027         &       0.046         &       0.010         &       0.042         &      -0.001         &      -0.010         \\
                    &     (0.087)         &     (0.072)         &     (0.047)         &     (0.057)         &     (0.038)         &     (0.018)         &     (0.076)         &     (0.113)         &     (0.057)         \\
Both $\times$ Age 29+&      -0.016         &      -0.026         &      -0.065         &      -0.054         &      -0.017         &       0.009         &      -0.039         &      -0.170         &       0.020         \\
                    &     (0.070)         &     (0.068)         &     (0.068)         &     (0.043)         &     (0.049)         &     (0.015)         &     (0.072)         &     (0.132)         &     (0.049)         \\
\midrule \multicolumn{10}{l}{\emph{Total effects ($\beta + \gamma$):}} \\
Info, Age 23-28&      -0.027         &-0.071\sym{**}         &0.063\sym{*}         &       0.017         &       0.011         &       0.009         &       0.007         &       0.002         &       0.005         \\
                    &     (0.032)         &     (0.031)         &     (0.035)         &     (0.021)         &     (0.027)         &     (0.009)         &     (0.034)         &     (0.075)         &     (0.032)         \\
Info, Age 29+&      -0.030         &      -0.045         &       0.026         &      -0.011         &      -0.015         &       0.005         &       0.008         &      -0.070         &      -0.008         \\
                    &     (0.026)         &     (0.042)         &     (0.033)         &     (0.009)         &     (0.014)         &     (0.004)         &     (0.029)         &     (0.072)         &     (0.021)         \\
Video, Age 23-28&       0.067         &       0.002         &       0.044         &       0.013         &0.057\sym{*}         &       0.011         &       0.035         &0.194\sym{*}         &      -0.010         \\
                    &     (0.035)         &     (0.040)         &     (0.030)         &     (0.013)         &     (0.025)         &     (0.006)         &     (0.027)         &     (0.072)         &     (0.022)         \\
Video, Age 29+&      -0.022         &      -0.021         &       0.042         &      -0.012         &       0.012         &0.012\sym{*}         &      -0.018         &       0.012         &       0.026         \\
                    &     (0.026)         &     (0.038)         &     (0.032)         &     (0.019)         &     (0.022)         &     (0.006)         &     (0.032)         &     (0.073)         &     (0.020)         \\
Both, Age 23-28&       0.014         &      -0.015         &0.072\sym{*}         &       0.005         &       0.035         &       0.007         &0.063\sym{**}         &       0.118         &      -0.000         \\
                    &     (0.041)         &     (0.053)         &     (0.038)         &     (0.018)         &     (0.021)         &     (0.010)         &     (0.027)         &     (0.088)         &     (0.029)         \\
Both, Age 29+&       0.001         &      -0.016         &       0.010         &      -0.022         &      -0.028         &       0.006         &      -0.017         &      -0.050         &       0.030         \\
                    &     (0.027)         &     (0.028)         &     (0.034)         &     (0.024)         &     (0.022)         &     (0.004)         &     (0.020)         &     (0.058)         &     (0.022)         \\
Control mean        &       0.404         &       0.346         &       0.434         &       0.072         &       0.113         &       0.008         &       0.752         &       1.376         &       0.106         \\
Observations        &        3059         &        3059         &        3059         &        3059         &        3059         &        3059         &        3059         &        3059         &        3059         \\
\bottomrule
 \end{tabular}
\begin{tablenotes}[flushleft]
\item \textit{Notes:} The table reports intention to treat estimates for the information (\emph{Info Only}), testimonial (\emph{Video Only}) and combined (\emph{Both}) arms; the control group is the omitted category. Dependent variables are indicators for having talked to friends, family, a partner, colleagues, a therapist, or others for support in the last month when feeling sad or stressed (columns 1--6; multiple answers allowed), for having talked to anyone (column 7), the number of contacts (column 8), and use of an online mental health app (column 9), measured at the follow up one month later. Reference group: age 16--22. Lower-panel entries are total effects (main effect plus interaction). All regressions include demographic controls and region fixed effects. \emph{Control mean} is the control-group mean of the dependent variable. Standard errors clustered at the CCAA level (17 clusters) are in parentheses. Stars are based on wild cluster bootstrap $p$-values. \sym{*}\,\(p<0.10\), \sym{**}\,\(p<0.05\), \sym{***}\,\(p<0.01\).
\end{tablenotes}
\end{threeparttable}\end{table}

%% file: Figures/Fig_Age_G1_Norms_z.tex
\begin{figure}[htbp]\centering
\includegraphics[width=\textwidth]{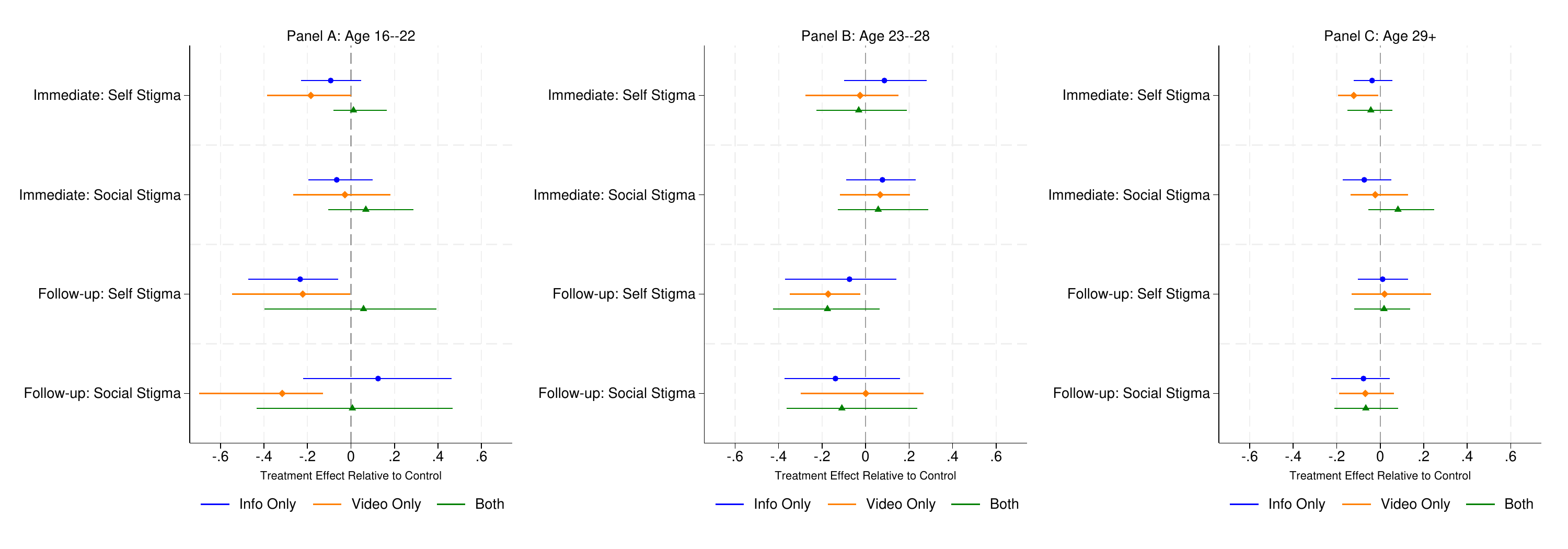}
\begin{minipage}{\textwidth}\vspace{0.5em}\footnotesize
\textit{Notes:} Bars are 95\% confidence intervals from a wild cluster bootstrap over the 17 autonomous communities. Each panel is one subgroup
\end{minipage}
\caption{Age Heterogeneity — Stigma Outcomes (SD Units)}
\label{fig:age_g1_norms_z}
\end{figure}

%% file: Figures/Fig_Age_G2_HelpSeeking.tex
\begin{figure}[htbp]\centering
\includegraphics[width=\textwidth]{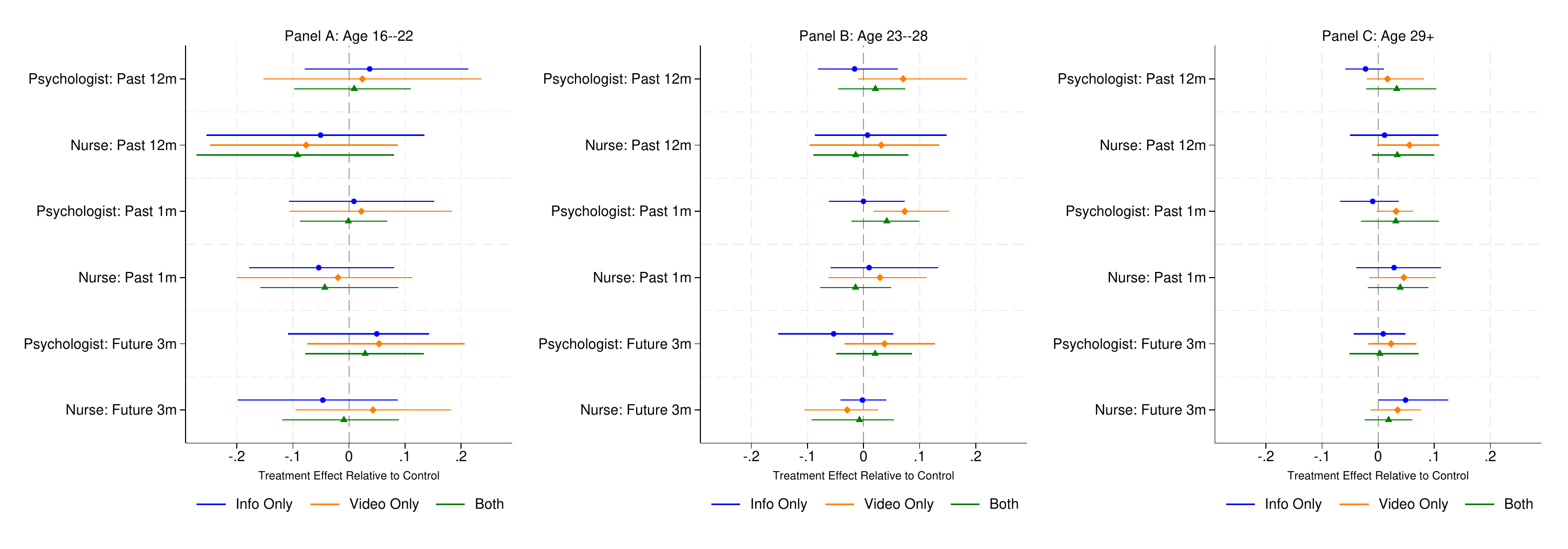}
\begin{minipage}{\textwidth}\vspace{0.5em}\footnotesize
\textit{Notes:} Bars are 95\% confidence intervals from a wild cluster bootstrap over the 17 autonomous communities. Each panel is one subgroup
\end{minipage}
\caption{Age Heterogeneity — Professional Help-Seeking (Follow-Up)}
\label{fig:age_g2_helpseeking}
\end{figure}

%% file: Figures/Fig_Age_G3_Health.tex
\begin{figure}[htbp]\centering
\includegraphics[width=\textwidth]{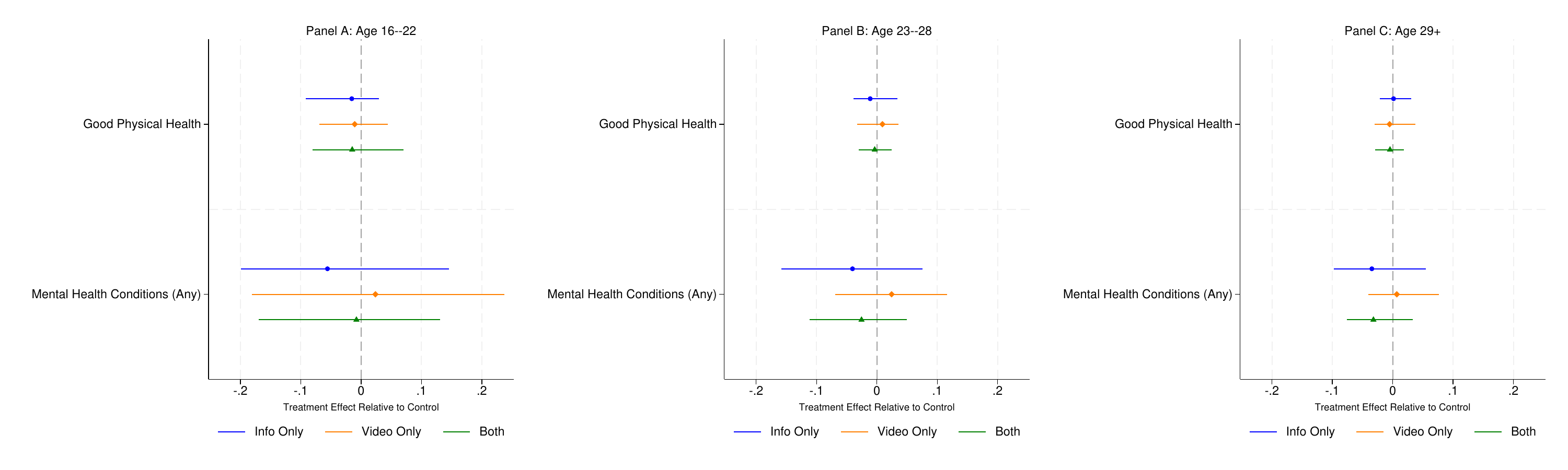}
\begin{minipage}{\textwidth}\vspace{0.5em}\footnotesize
\textit{Notes:} Bars are 95\% confidence intervals from a wild cluster bootstrap over the 17 autonomous communities. Each panel is one subgroup
\end{minipage}
\caption{Age Heterogeneity — Self-Assessed Health (Follow-Up)}
\label{fig:age_g3_health}
\end{figure}

%% file: Figures/Fig_Age_G4_Talking.tex
\begin{figure}[htbp]\centering
\includegraphics[width=\textwidth]{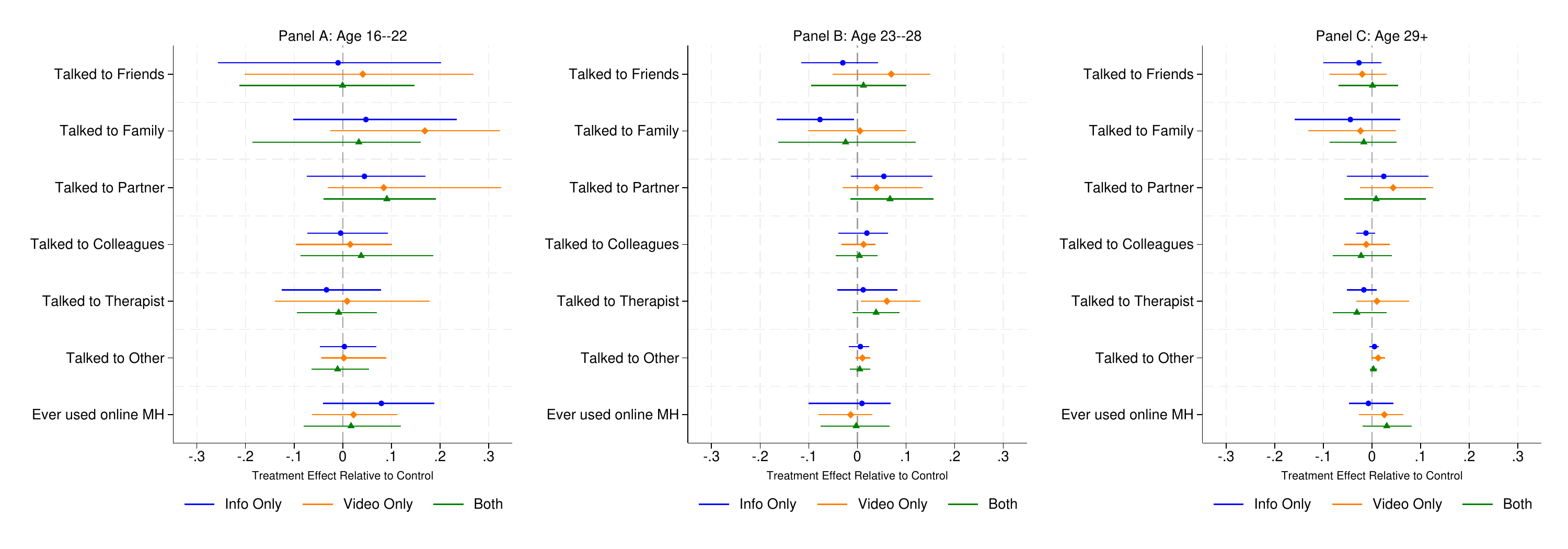}
\begin{minipage}{\textwidth}\vspace{0.5em}\footnotesize
\textit{Notes:} Bars are 95\% confidence intervals from a wild cluster bootstrap over the 17 autonomous communities. Each panel is one subgroup
\end{minipage}
\caption{Age Heterogeneity — Talking to Others and MH App Use (Follow-Up)}
\label{fig:age_g4_talking}
\end{figure}

%% file: Tables/Live_G1_Norms.tex
\begin{table}[htbp]\centering\footnotesize
\def\sym#1{\ifmmode^{#1}\else\(^{#1}\)\fi}
\caption{Living Arrangement Heterogeneity — Stigma Outcomes (SD Units)}\label{tab:live_g1_norms}
\begin{threeparttable}
\begin{tabular}{l*{4}{c}}
\toprule
                    &\multicolumn{2}{c}{Immediate (Full Sample)}&\multicolumn{2}{c}{Follow-up}              \\\cmidrule(lr){2-3}\cmidrule(lr){4-5}
                    &\multicolumn{1}{c}{(1)}&\multicolumn{1}{c}{(2)}&\multicolumn{1}{c}{(3)}&\multicolumn{1}{c}{(4)}\\
                    &\multicolumn{1}{c}{Self stigma}&\multicolumn{1}{c}{Social stigma}&\multicolumn{1}{c}{Self stigma}&\multicolumn{1}{c}{Social stigma}\\
\midrule
Info Only&      -0.036         &       0.073         &      -0.100         &      -0.015         \\
                    &     (0.041)         &     (0.052)         &     (0.075)         &     (0.066)         \\
Video Only&      -0.120         &       0.037         &      -0.165\sym{*}  &      -0.183\sym{*}  \\
                    &     (0.078)         &     (0.082)         &     (0.067)         &     (0.066)         \\
Both    &      -0.040         &       0.125\sym{**} &      -0.126         &      -0.108         \\
                    &     (0.036)         &     (0.058)         &     (0.086)         &     (0.075)         \\
Friends/Partner     &       0.051         &       0.139\sym{**} &      -0.021         &       0.067         \\
                    &     (0.046)         &     (0.065)         &     (0.058)         &     (0.053)         \\
Other/Alone         &      -0.193\sym{**} &       0.221\sym{***}&      -0.313\sym{***}&      -0.096         \\
                    &     (0.086)         &     (0.073)         &     (0.115)         &     (0.141)         \\
Info $\times$ Friends/Partner&      -0.016         &      -0.166         &       0.022         &      -0.156         \\
                    &     (0.058)         &     (0.092)         &     (0.131)         &     (0.100)         \\
Info $\times$ Other&       0.305\sym{**} &      -0.183\sym{**} &       0.371\sym{**} &       0.365\sym{*}  \\
                    &     (0.092)         &     (0.080)         &     (0.167)         &     (0.173)         \\
Video $\times$ Friends/Partner&      -0.002         &      -0.055         &       0.130         &       0.123         \\
                    &     (0.129)         &     (0.110)         &     (0.088)         &     (0.110)         \\
Video $\times$ Other&       0.136         &      -0.131         &       0.351         &       0.432\sym{*}  \\
                    &     (0.172)         &     (0.103)         &     (0.203)         &     (0.170)         \\
Both $\times$ Friends/Partner&      -0.045         &      -0.078         &       0.071         &       0.064         \\
                    &     (0.072)         &     (0.085)         &     (0.110)         &     (0.078)         \\
Both $\times$ Other&       0.341\sym{**} &      -0.193         &       0.507\sym{***}&       0.091         \\
                    &     (0.090)         &     (0.121)         &     (0.151)         &     (0.161)         \\
\midrule \multicolumn{5}{l}{\emph{Total effects ($\beta + \gamma$):}} \\
Info, Friends/Partner&      -0.051         &      -0.094         &      -0.078         &-0.172\sym{**}         \\
                    &     (0.055)         &     (0.058)         &     (0.081)         &     (0.076)         \\
Info, Other &0.270\sym{**}         &      -0.110         &0.271\sym{*}         &0.350\sym{*}         \\
                    &     (0.106)         &     (0.097)         &     (0.131)         &     (0.170)         \\
Video, Friends/Partner&      -0.123         &      -0.018         &      -0.035         &      -0.061         \\
                    &     (0.062)         &     (0.056)         &     (0.052)         &     (0.069)         \\
Video, Other&       0.016         &      -0.095         &       0.186         &       0.249         \\
                    &     (0.142)         &     (0.083)         &     (0.169)         &     (0.155)         \\
Both, Friends/Partner&      -0.085         &       0.048         &      -0.055         &      -0.044         \\
                    &     (0.049)         &     (0.064)         &     (0.057)         &     (0.053)         \\
Both, Other &0.301\sym{**}         &      -0.067         &0.381\sym{***}         &      -0.017         \\
                    &     (0.101)         &     (0.119)         &     (0.133)         &     (0.159)         \\
Control mean        &       2.443         &       2.691         &       2.394         &       2.704         \\
Observations        &        4863         &        4863         &        3059         &        3059         \\
\bottomrule
\end{tabular}
\begin{tablenotes}[flushleft]
\item \textit{Notes:} The table reports intention to treat estimates for the information (\emph{Info Only}), testimonial (\emph{Video Only}) and combined (\emph{Both}) arms; the control group is the omitted category. Dependent variables are the self- and social-stigma scores (SSOSH, higher values denote greater stigma), measured immediately after treatment (columns 1--2) and at the follow up one month later (columns 3--4), expressed in control-group standard deviation units; the control mean is on the original 1--5 scale. Reference group: lives with family. Lower-panel entries are total effects (main effect plus interaction). All regressions include demographic controls and region fixed effects. \emph{Control mean} is the control-group mean of the dependent variable. Standard errors clustered at the CCAA level (17 clusters) are in parentheses. Stars are based on wild cluster bootstrap $p$-values. \sym{*}\,\(p<0.10\), \sym{**}\,\(p<0.05\), \sym{***}\,\(p<0.01\).
\end{tablenotes}
\end{threeparttable}
\end{table}

%% file: Tables/Live_G2_HelpSeeking.tex
\begin{table}[htbp]\centering\footnotesize
\def\sym#1{\ifmmode^{#1}\else\(^{#1}\)\fi}
\caption{Living Arrangement Heterogeneity — Professional Help-Seeking (Follow-Up)}\label{tab:live_g2_helpseeking}
\begin{threeparttable}
\begin{tabular}{l*{6}{c}}
\toprule
                    &\multicolumn{2}{c}{Past 12 Months}         &\multicolumn{2}{c}{Past 1 Month}           &\multicolumn{2}{c}{Future 3 Months}        \\\cmidrule(lr){2-3}\cmidrule(lr){4-5}\cmidrule(lr){6-7}
                    &\multicolumn{1}{c}{(1)}&\multicolumn{1}{c}{(2)}&\multicolumn{1}{c}{(3)}&\multicolumn{1}{c}{(4)}&\multicolumn{1}{c}{(5)}&\multicolumn{1}{c}{(6)}\\
                    &\multicolumn{1}{c}{Psych}&\multicolumn{1}{c}{Nurse}&\multicolumn{1}{c}{Psych}&\multicolumn{1}{c}{Nurse}&\multicolumn{1}{c}{Psych}&\multicolumn{1}{c}{Nurse}\\
\midrule
Info Only&      -0.002         &      -0.001         &      -0.004         &       0.009         &      -0.015         &       0.012         \\
                    &     (0.023)         &     (0.042)         &     (0.022)         &     (0.031)         &     (0.022)         &     (0.022)         \\
Video Only&       0.074\sym{**} &       0.049         &       0.071\sym{**} &       0.074\sym{*}  &       0.059         &       0.020         \\
                    &     (0.037)         &     (0.033)         &     (0.034)         &     (0.026)         &     (0.043)         &     (0.030)         \\
Both    &       0.032         &      -0.047         &       0.027         &      -0.031         &       0.015         &       0.001         \\
                    &     (0.026)         &     (0.033)         &     (0.023)         &     (0.020)         &     (0.024)         &     (0.028)         \\
Friends/Partner     &       0.014         &       0.002         &      -0.000         &       0.028         &       0.024         &       0.034         \\
                    &     (0.037)         &     (0.043)         &     (0.031)         &     (0.027)         &     (0.038)         &     (0.032)         \\
Other/Alone         &       0.172\sym{***}&       0.058         &       0.106\sym{***}&      -0.022         &       0.104\sym{*}  &       0.004         \\
                    &     (0.044)         &     (0.045)         &     (0.038)         &     (0.027)         &     (0.046)         &     (0.031)         \\
Info $\times$ Friends/Partner&      -0.002         &       0.032         &       0.014         &       0.010         &       0.018         &       0.030         \\
                    &     (0.032)         &     (0.061)         &     (0.039)         &     (0.038)         &     (0.036)         &     (0.041)         \\
Info $\times$ Other&      -0.044         &      -0.129\sym{**} &      -0.021         &       0.003         &       0.030         &      -0.068         \\
                    &     (0.058)         &     (0.044)         &     (0.058)         &     (0.026)         &     (0.050)         &     (0.046)         \\
Video $\times$ Friends/Partner&      -0.044         &       0.011         &      -0.031         &      -0.058         &      -0.037         &       0.002         \\
                    &     (0.051)         &     (0.062)         &     (0.056)         &     (0.033)         &     (0.065)         &     (0.038)         \\
Video $\times$ Other&      -0.123         &      -0.194\sym{**} &      -0.083         &      -0.106\sym{**} &      -0.054         &      -0.044         \\
                    &     (0.090)         &     (0.071)         &     (0.062)         &     (0.034)         &     (0.042)         &     (0.071)         \\
Both $\times$ Friends/Partner&       0.027         &       0.113\sym{**} &       0.018         &       0.086\sym{**} &       0.006         &       0.024         \\
                    &     (0.048)         &     (0.053)         &     (0.035)         &     (0.035)         &     (0.035)         &     (0.040)         \\
Both $\times$ Other&      -0.154\sym{**} &      -0.074         &      -0.064         &       0.012         &      -0.056         &      -0.054         \\
                    &     (0.063)         &     (0.072)         &     (0.056)         &     (0.046)         &     (0.050)         &     (0.054)         \\
\midrule \multicolumn{7}{l}{\emph{Total effects ($\beta + \gamma$):}} \\
Info, Friends/Partner&      -0.004         &       0.031         &       0.010         &       0.020         &       0.002         &       0.042         \\
                    &     (0.019)         &     (0.049)         &     (0.021)         &     (0.038)         &     (0.026)         &     (0.027)         \\
Info, Other &      -0.046         &-0.130\sym{*}         &      -0.026         &       0.012         &       0.015         &      -0.056         \\
                    &     (0.054)         &     (0.057)         &     (0.054)         &     (0.036)         &     (0.051)         &     (0.051)         \\
Video, Friends/Partner&       0.030         &       0.060         &       0.040         &       0.016         &       0.022         &       0.023         \\
                    &     (0.036)         &     (0.043)         &     (0.028)         &     (0.021)         &     (0.036)         &     (0.024)         \\
Video, Other&      -0.048         &-0.146\sym{*}         &      -0.012         &      -0.032         &       0.005         &      -0.024         \\
                    &     (0.067)         &     (0.060)         &     (0.047)         &     (0.026)         &     (0.050)         &     (0.047)         \\
Both, Friends/Partner&       0.059         &       0.066         &       0.046         &0.055\sym{**}         &       0.021         &       0.025         \\
                    &     (0.033)         &     (0.037)         &     (0.027)         &     (0.020)         &     (0.028)         &     (0.022)         \\
Both, Other &-0.121\sym{**}         &      -0.121         &      -0.037         &      -0.018         &      -0.041         &      -0.053         \\
                    &     (0.056)         &     (0.073)         &     (0.051)         &     (0.039)         &     (0.052)         &     (0.047)         \\
Control mean        &       0.176         &       0.232         &       0.110         &       0.134         &       0.167         &       0.119         \\
Observations        &        2950         &        2928         &        2943         &        2918         &        2556         &        2560         \\
\bottomrule
\end{tabular}
\begin{tablenotes}[flushleft]
\item \textit{Notes:} The table reports intention to treat estimates for the information (\emph{Info Only}), testimonial (\emph{Video Only}) and combined (\emph{Both}) arms; the control group is the omitted category. Dependent variables are indicators for having visited a psychologist or a nurse/GP in the past twelve months and the past month, and for intending to do so in the next three months. Reference group: lives with family. Lower-panel entries are total effects (main effect plus interaction). All regressions include demographic controls and region fixed effects. \emph{Control mean} is the control-group mean of the dependent variable. Standard errors clustered at the CCAA level (17 clusters) are in parentheses. Stars are based on wild cluster bootstrap $p$-values. \sym{*}\,\(p<0.10\), \sym{**}\,\(p<0.05\), \sym{***}\,\(p<0.01\).
\end{tablenotes}
\end{threeparttable}
\end{table}

%% file: Tables/Live_G3_Health.tex
\begin{table}[htbp]\centering\footnotesize
\def\sym#1{\ifmmode^{#1}\else\(^{#1}\)\fi}
\caption{Living Arrangement Heterogeneity — Self-Assessed Health (Follow-Up)}\label{tab:live_g3_health}
\begin{threeparttable}
\begin{tabular}{l*{2}{c}}
\toprule
                    &\multicolumn{1}{c}{(1)}&\multicolumn{1}{c}{(2)}\\
                    &\multicolumn{1}{c}{Good Physical Health}&\multicolumn{1}{c}{Mental Health Conditions (Any)}\\
\midrule
Info Only&       0.010         &      -0.043         \\
                    &     (0.014)         &     (0.030)         \\
Video Only&       0.004         &       0.033         \\
                    &     (0.012)         &     (0.030)         \\
Both    &       0.000         &      -0.021         \\
                    &     (0.010)         &     (0.030)         \\
Friends/Partner     &       0.008         &       0.014         \\
                    &     (0.013)         &     (0.040)         \\
Other/Alone         &       0.012         &       0.023         \\
                    &     (0.017)         &     (0.053)         \\
Info $\times$ Friends/Partner&      -0.020         &       0.003         \\
                    &     (0.015)         &     (0.036)         \\
Info $\times$ Other&      -0.049         &       0.066         \\
                    &     (0.032)         &     (0.070)         \\
Video $\times$ Friends/Partner&      -0.009         &      -0.025         \\
                    &     (0.015)         &     (0.052)         \\
Video $\times$ Other&      -0.015         &      -0.056         \\
                    &     (0.026)         &     (0.071)         \\
Both $\times$ Friends/Partner&      -0.005         &       0.011         \\
                    &     (0.018)         &     (0.052)         \\
Both $\times$ Other&      -0.045         &      -0.078         \\
                    &     (0.032)         &     (0.050)         \\
\midrule \multicolumn{3}{l}{\emph{Total effects ($\beta + \gamma$):}} \\
Info, Friends/Partner&      -0.009         &      -0.040         \\
                    &     (0.009)         &     (0.031)         \\
Info, Other &      -0.038         &       0.022         \\
                    &     (0.031)         &     (0.071)         \\
Video, Friends/Partner&      -0.004         &       0.008         \\
                    &     (0.011)         &     (0.045)         \\
Video, Other&      -0.011         &      -0.023         \\
                    &     (0.034)         &     (0.054)         \\
Both, Friends/Partner&      -0.005         &      -0.010         \\
                    &     (0.014)         &     (0.042)         \\
Both, Other &      -0.045         &      -0.098         \\
                    &     (0.035)         &     (0.051)         \\
Control mean        &       0.956         &       0.252         \\
Observations        &        3059         &        2982         \\
\bottomrule
\end{tabular}
\begin{tablenotes}[flushleft]
\item \textit{Notes:} The table reports intention to treat estimates for the information (\emph{Info Only}), testimonial (\emph{Video Only}) and combined (\emph{Both}) arms; the control group is the omitted category. Dependent variables are indicators for good self-rated physical health and for any self-reported mental health condition, measured at the follow up one month later. Reference group: lives with family. Lower-panel entries are total effects (main effect plus interaction). All regressions include demographic controls and region fixed effects. \emph{Control mean} is the control-group mean of the dependent variable. Standard errors clustered at the CCAA level (17 clusters) are in parentheses. Stars are based on wild cluster bootstrap $p$-values. \sym{*}\,\(p<0.10\), \sym{**}\,\(p<0.05\), \sym{***}\,\(p<0.01\).
\end{tablenotes}
\end{threeparttable}
\end{table}

%% file: Tables/Live_G4_Talking.tex
\begin{table}[htbp]\centering\scriptsize\setlength{\tabcolsep}{1pt}\caption{Living Arrangement Heterogeneity — Talking to Others and MH App Use (Follow-Up)}\label{tab:live_g4_talking}\settowidth{\Lw}{\scriptsize Video $\times$ Friends/Partner}\addtolength{\Lw}{3pt}
\setlength{\Cw}{\dimexpr(\textwidth-\Lw)/9-2\tabcolsep\relax}
\begin{threeparttable}
\begin{tabular}{@{}L*{9}{C}@{}}\toprule
                    &(1)&(2)&(3)&(4)&(5)&(6)&(7)&(8)&(9)\\
                    &Friends&Family&Partner&Colleague&Therapist&Other&Any&Total&MH App\\
\midrule
Info Only&      -0.022         &      -0.062\sym{*}  &       0.005         &      -0.007         &      -0.025         &      -0.001         &      -0.009         &      -0.113         &       0.015         \\
                    &     (0.040)         &     (0.025)         &     (0.033)         &     (0.018)         &     (0.015)         &     (0.005)         &     (0.029)         &     (0.078)         &     (0.035)         \\
Video Only&       0.048         &       0.013         &       0.020         &       0.016         &       0.044\sym{**} &      -0.000         &       0.028         &       0.141         &       0.016         \\
                    &     (0.044)         &     (0.028)         &     (0.027)         &     (0.026)         &     (0.022)         &     (0.007)         &     (0.023)         &     (0.082)         &     (0.018)         \\
Both    &      -0.004         &      -0.073\sym{*}  &      -0.005         &      -0.008         &      -0.013         &       0.004         &      -0.022         &      -0.099         &       0.015         \\
                    &     (0.046)         &     (0.035)         &     (0.034)         &     (0.028)         &     (0.014)         &     (0.011)         &     (0.047)         &     (0.094)         &     (0.021)         \\
Friends/Partner     &      -0.035         &      -0.050\sym{**} &       0.278\sym{***}&       0.004         &       0.002         &       0.001         &       0.110\sym{**} &       0.200\sym{*}  &      -0.010         \\
                    &     (0.040)         &     (0.023)         &     (0.042)         &     (0.029)         &     (0.027)         &     (0.010)         &     (0.030)         &     (0.080)         &     (0.032)         \\
Other/Alone         &       0.253\sym{***}&      -0.056         &      -0.118\sym{*}  &      -0.006         &       0.078\sym{*}  &      -0.006         &       0.024         &       0.144         &       0.068         \\
                    &     (0.061)         &     (0.048)         &     (0.049)         &     (0.035)         &     (0.045)         &     (0.006)         &     (0.049)         &     (0.146)         &     (0.051)         \\
Info $\times$ Friends/Partner&       0.023         &       0.029         &       0.064         &       0.001         &       0.031         &       0.012         &       0.055         &       0.161         &       0.003         \\
                    &     (0.047)         &     (0.034)         &     (0.048)         &     (0.029)         &     (0.020)         &     (0.011)         &     (0.039)         &     (0.105)         &     (0.053)         \\
Info $\times$ Other&      -0.136         &       0.052         &       0.039         &       0.052         &       0.026         &       0.002         &      -0.013         &       0.034         &      -0.070         \\
                    &     (0.079)         &     (0.077)         &     (0.087)         &     (0.038)         &     (0.047)         &     (0.004)         &     (0.068)         &     (0.176)         &     (0.064)         \\
Video $\times$ Friends/Partner&      -0.020         &      -0.000         &       0.026         &      -0.038         &      -0.037         &       0.011         &      -0.031         &      -0.059         &       0.013         \\
                    &     (0.049)         &     (0.047)         &     (0.042)         &     (0.034)         &     (0.036)         &     (0.007)         &     (0.032)         &     (0.108)         &     (0.022)         \\
Video $\times$ Other&      -0.233\sym{***}&      -0.039         &       0.029         &       0.033         &       0.001         &       0.047\sym{*}  &      -0.024         &      -0.162         &      -0.079         \\
                    &     (0.066)         &     (0.072)         &     (0.061)         &     (0.053)         &     (0.066)         &     (0.023)         &     (0.062)         &     (0.181)         &     (0.068)         \\
Both $\times$ Friends/Partner&       0.041         &       0.093\sym{**} &       0.073\sym{*}  &      -0.003         &       0.018         &      -0.002         &       0.059         &       0.221\sym{*}  &       0.017         \\
                    &     (0.054)         &     (0.038)         &     (0.036)         &     (0.025)         &     (0.035)         &     (0.010)         &     (0.060)         &     (0.109)         &     (0.038)         \\
Both $\times$ Other&      -0.107         &       0.133         &       0.020         &       0.021         &      -0.041         &       0.015         &       0.022         &       0.041         &      -0.051         \\
                    &     (0.079)         &     (0.071)         &     (0.077)         &     (0.054)         &     (0.052)         &     (0.021)         &     (0.088)         &     (0.178)         &     (0.081)         \\
\midrule \multicolumn{10}{l}{\emph{Total effects ($\beta + \gamma$):}} \\
Info, Friends/Partner&       0.001         &      -0.033         &0.069\sym{**}         &      -0.006         &       0.006         &       0.011         &       0.046         &       0.048         &       0.018         \\
                    &     (0.022)         &     (0.029)         &     (0.033)         &     (0.015)         &     (0.019)         &     (0.010)         &     (0.030)         &     (0.068)         &     (0.027)         \\
Info, Other &-0.158\sym{**}         &      -0.011         &       0.044         &       0.044         &       0.001         &       0.001         &      -0.023         &      -0.079         &      -0.054         \\
                    &     (0.072)         &     (0.078)         &     (0.071)         &     (0.039)         &     (0.045)         &     (0.002)         &     (0.059)         &     (0.166)         &     (0.056)         \\
Video, Friends/Partner&       0.027         &       0.012         &       0.046         &      -0.022         &       0.007         &0.011\sym{**}         &      -0.003         &       0.082         &0.028\sym{*}         \\
                    &     (0.021)         &     (0.038)         &     (0.037)         &     (0.019)         &     (0.026)         &     (0.004)         &     (0.030)         &     (0.060)         &     (0.014)         \\
Video, Other&-0.185\sym{***}         &      -0.027         &       0.049         &       0.049         &       0.046         &0.047\sym{*}         &       0.004         &      -0.021         &      -0.063         \\
                    &     (0.053)         &     (0.085)         &     (0.067)         &     (0.041)         &     (0.063)         &     (0.025)         &     (0.057)         &     (0.179)         &     (0.062)         \\
Both, Friends/Partner&       0.038         &       0.021         &0.067\sym{*}         &      -0.011         &       0.006         &       0.002         &       0.037         &0.123\sym{**}         &       0.032         \\
                    &     (0.022)         &     (0.032)         &     (0.032)         &     (0.026)         &     (0.027)         &     (0.006)         &     (0.025)         &     (0.047)         &     (0.026)         \\
Both, Other &-0.111\sym{*}         &       0.060         &       0.015         &       0.013         &      -0.053         &       0.019         &       0.001         &      -0.057         &      -0.036         \\
                    &     (0.062)         &     (0.077)         &     (0.067)         &     (0.048)         &     (0.052)         &     (0.016)         &     (0.069)         &     (0.198)         &     (0.072)         \\
Control mean        &       0.404         &       0.346         &       0.434         &       0.072         &       0.113         &       0.008         &       0.752         &       1.376         &       0.106         \\
Observations        &        3059         &        3059         &        3059         &        3059         &        3059         &        3059         &        3059         &        3059         &        3059         \\
\bottomrule
 \end{tabular}
\begin{tablenotes}[flushleft]
\item \textit{Notes:} The table reports intention to treat estimates for the information (\emph{Info Only}), testimonial (\emph{Video Only}) and combined (\emph{Both}) arms; the control group is the omitted category. Dependent variables are indicators for having talked to friends, family, a partner, colleagues, a therapist, or others for support in the last month when feeling sad or stressed (columns 1--6; multiple answers allowed), for having talked to anyone (column 7), the number of contacts (column 8), and use of an online mental health app (column 9), measured at the follow up one month later. Reference group: lives with family. Lower-panel entries are total effects (main effect plus interaction). All regressions include demographic controls and region fixed effects. \emph{Control mean} is the control-group mean of the dependent variable. Standard errors clustered at the CCAA level (17 clusters) are in parentheses. Stars are based on wild cluster bootstrap $p$-values. \sym{*}\,\(p<0.10\), \sym{**}\,\(p<0.05\), \sym{***}\,\(p<0.01\).
\end{tablenotes}
\end{threeparttable}\end{table}

%% file: Figures/Fig_Live_G1_Norms_z.tex
\begin{figure}[htbp]\centering
\includegraphics[width=\textwidth]{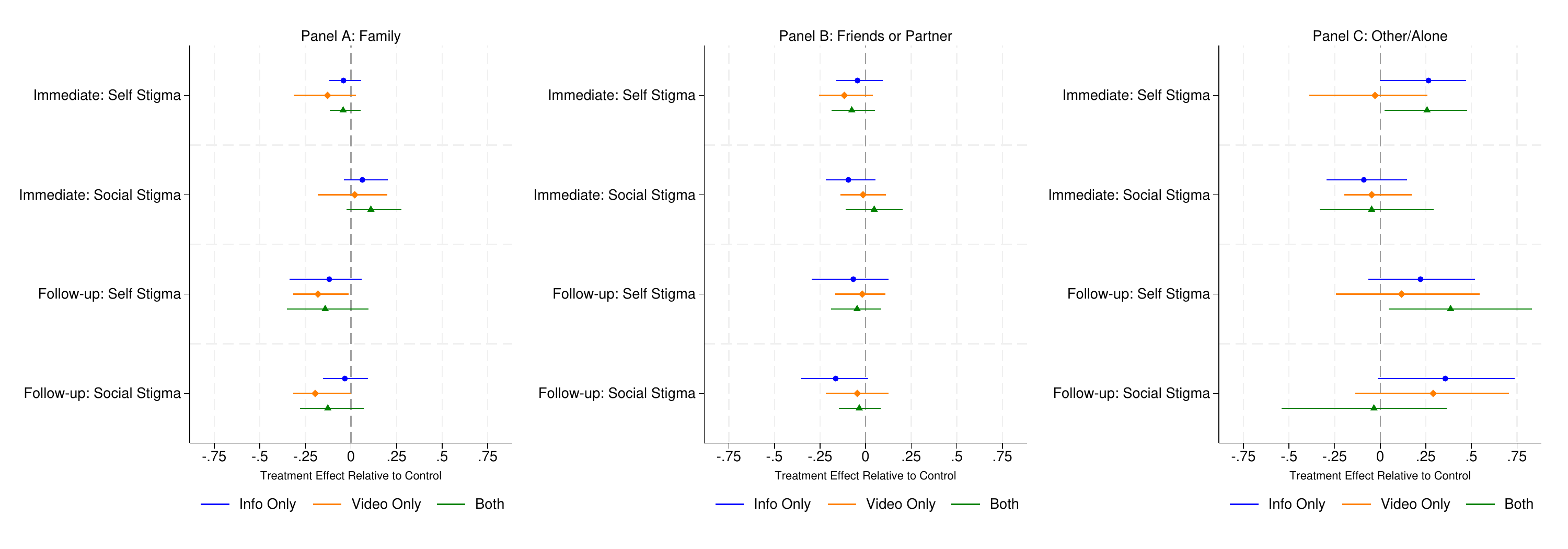}
\begin{minipage}{\textwidth}\vspace{0.5em}\footnotesize
\textit{Notes:} Bars are 95\% confidence intervals from a wild cluster bootstrap over the 17 autonomous communities. Each panel is one subgroup
\end{minipage}
\caption{Living Arrangement Heterogeneity — Stigma Outcomes (SD Units)}
\label{fig:live_g1_norms_z}
\end{figure}

%% file: Figures/Fig_Live_G2_HelpSeeking.tex
\begin{figure}[htbp]\centering
\includegraphics[width=\textwidth]{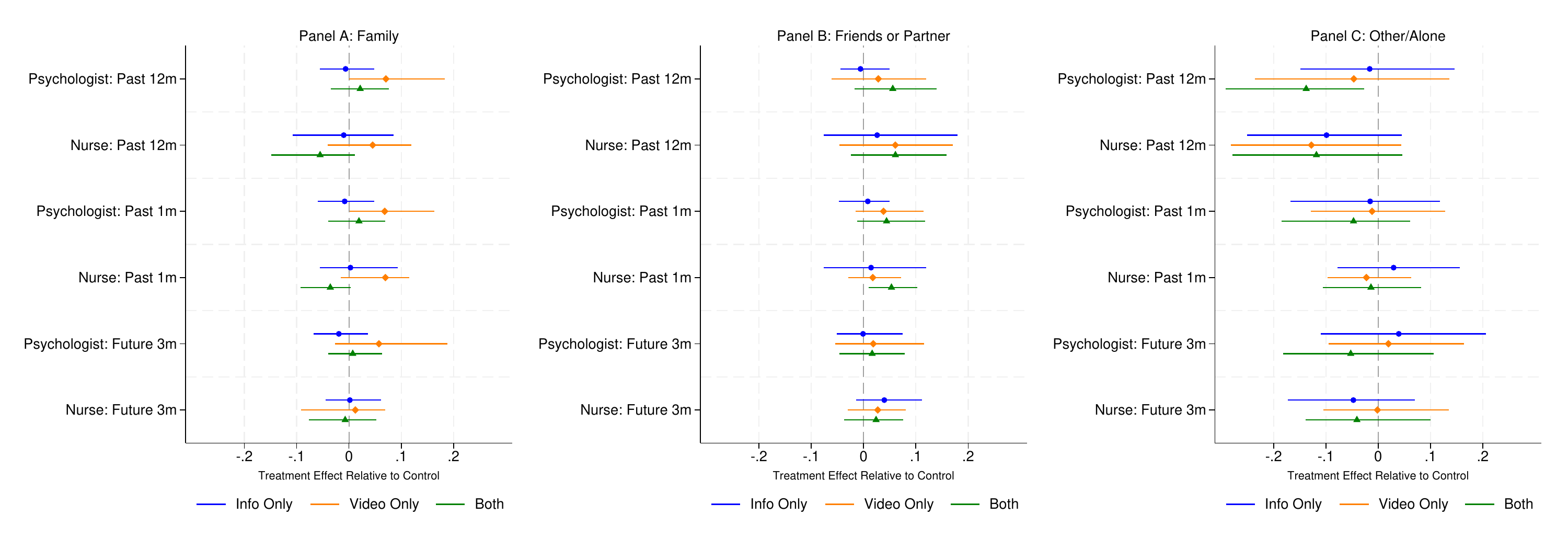}
\begin{minipage}{\textwidth}\vspace{0.5em}\footnotesize
\textit{Notes:} Bars are 95\% confidence intervals from a wild cluster bootstrap over the 17 autonomous communities. Each panel is one subgroup
\end{minipage}
\caption{Living Arrangement Heterogeneity — Professional Help-Seeking (Follow-Up)}
\label{fig:live_g2_helpseeking}
\end{figure}

%% file: Figures/Fig_Live_G3_Health.tex
\begin{figure}[htbp]\centering
\includegraphics[width=\textwidth]{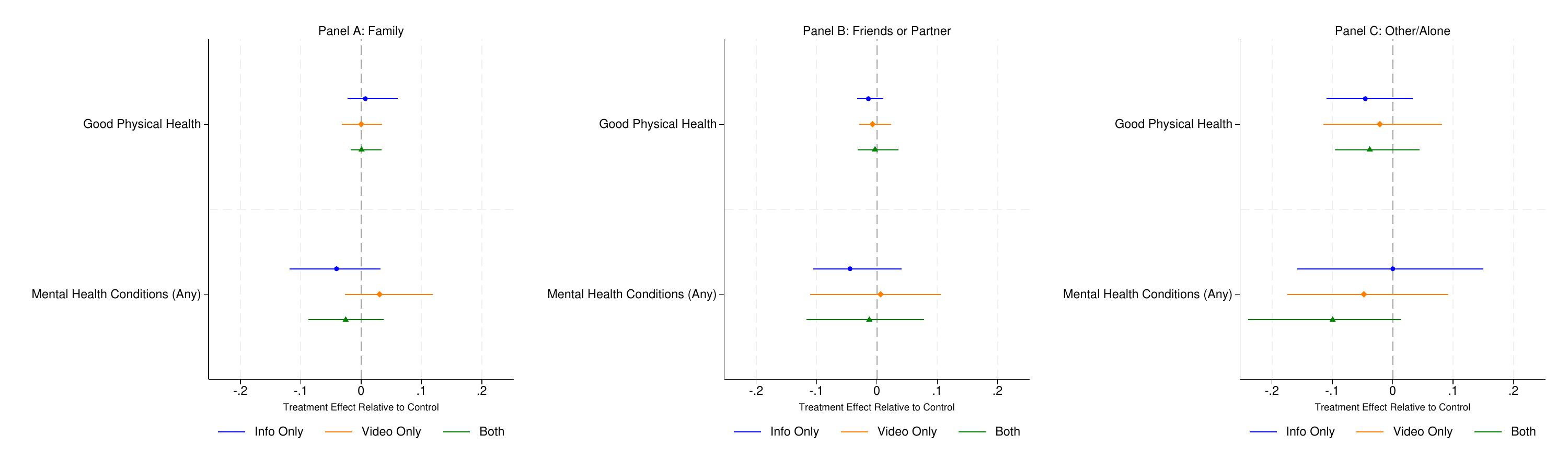}
\begin{minipage}{\textwidth}\vspace{0.5em}\footnotesize
\textit{Notes:} Bars are 95\% confidence intervals from a wild cluster bootstrap over the 17 autonomous communities. Each panel is one subgroup
\end{minipage}
\caption{Living Arrangement Heterogeneity — Self-Assessed Health (Follow-Up)}
\label{fig:live_g3_health}
\end{figure}

%% file: Figures/Fig_Live_G4_Talking.tex
\begin{figure}[htbp]\centering
\includegraphics[width=\textwidth]{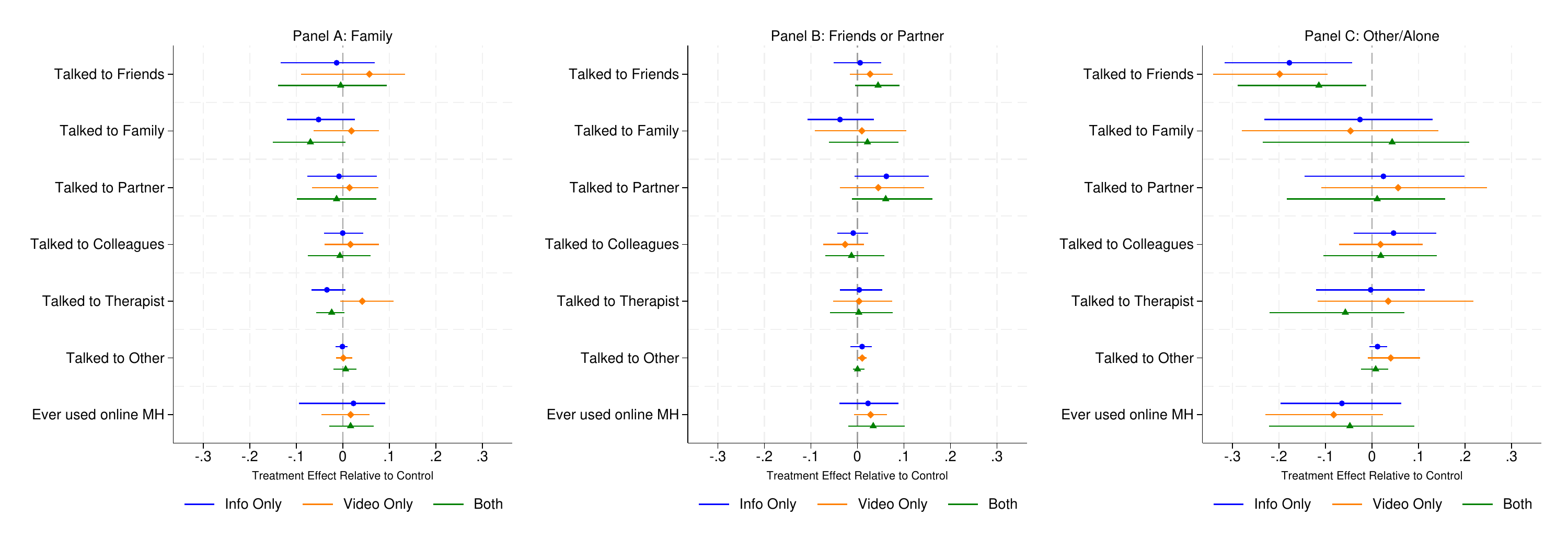}
\begin{minipage}{\textwidth}\vspace{0.5em}\footnotesize
\textit{Notes:} Bars are 95\% confidence intervals from a wild cluster bootstrap over the 17 autonomous communities. Each panel is one subgroup
\end{minipage}
\caption{Living Arrangement Heterogeneity — Talking to Others and MH App Use (Follow-Up)}
\label{fig:live_g4_talking}
\end{figure}

%% file: Figures/Fig_video_selfStigma.tex
\begin{figure}[htbp]\centering
\includegraphics[width=\textwidth]{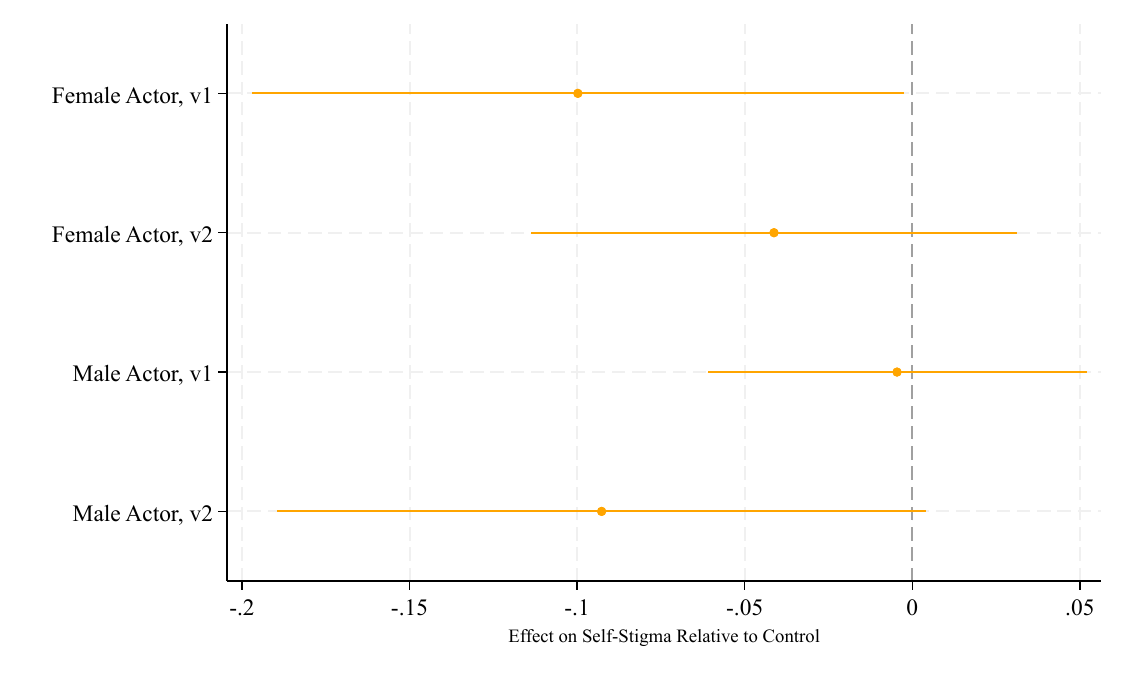}
\begin{minipage}{\textwidth}\vspace{0.5em}\footnotesize
\textit{Notes:} Immediate round only, with controls. Each marker is the effect of one of the four treatment videos relative to the control video, holding the information arm fixed. Bars are 95\% confidence intervals built from the wild cluster bootstrap over the 17 autonomous communities.
\end{minipage}
\caption{Effect of Each Video vs. Control on Self Stigma (SD Units)}
\label{fig:video_selfstigma}
\end{figure}

%% file: Tables/Table_herovideo_self_stigma.tex
\begin{table}[htbp]\centering\footnotesize
\def\sym#1{\ifmmode^{#1}\else\(^{#1}\)\fi}
\caption{Effect of Each Video vs. Control on Self Stigma (SD Units)}\label{tab:table_herovideo_self_stigma}
\begin{threeparttable}
\begin{tabular}{l*{3}{c}}
\toprule
                    &\multicolumn{1}{c}{(1)}&\multicolumn{1}{c}{(2)}&\multicolumn{1}{c}{(3)}\\
                    &\multicolumn{1}{c}{No controls}&\multicolumn{1}{c}{With controls}&\multicolumn{1}{c}{Matched sample, no controls}\\
\midrule
Video: female actor, v1&      -0.082\sym{**} &      -0.100\sym{*}  &      -0.089\sym{**} \\
                    &     (0.033)         &     (0.047)         &     (0.036)         \\
\addlinespace
Video: female actor, v2&      -0.045         &      -0.041         &      -0.048         \\
                    &     (0.030)         &     (0.043)         &     (0.032)         \\
\addlinespace
Video: male actor, v1&       0.010         &      -0.005         &       0.011         \\
                    &     (0.152)         &     (0.018)         &     (0.090)         \\
\addlinespace
Video: male actor, v2&      -0.070         &      -0.093\sym{*}  &      -0.083\sym{*}  \\
                    &     (0.052)         &     (0.053)         &     (0.047)         \\
\addlinespace
Information treatment&       0.022         &       0.033\sym{*}  &       0.036\sym{**} \\
                    &     (0.015)         &     (0.016)         &     (0.014)         \\
\midrule
Observations        &        5001         &        4863         &        4863         \\
\bottomrule
\end{tabular}
\begin{tablenotes}[flushleft]
\item \textit{Notes:} The table reports OLS estimates of the effect of each individual testimonial video, relative to the control group, on the self-stigma index measured immediately after treatment. Each coefficient is the difference in mean self-stigma between participants shown the indicated video and the control group; higher values denote greater stigma. Column~1 includes no controls; column~2 adds demographic controls (age, gender, education, nationality, and current study and work status) and region fixed effects; column~3 reestimates column~1 on column~2's sample. Standard errors clustered at the CCAA level (17 clusters) are in parentheses. Stars are based on wild cluster bootstrap $p$-values. \sym{*}\,\(p<0.10\), \sym{**}\,\(p<0.05\), \sym{***}\,\(p<0.01\).
\end{tablenotes}
\end{threeparttable}
\end{table}

%% file: Tables/Table_herovideo_social_stigma.tex
\begin{table}[htbp]\centering\footnotesize
\def\sym#1{\ifmmode^{#1}\else\(^{#1}\)\fi}
\caption{Effect of Each Video vs. Control on Social Stigma (SD Units)}\label{tab:table_herovideo_social_stigma}
\begin{threeparttable}
\begin{tabular}{l*{3}{c}}
\toprule
                    &\multicolumn{1}{c}{(1)}&\multicolumn{1}{c}{(2)}&\multicolumn{1}{c}{(3)}\\
                    &\multicolumn{1}{c}{No controls}&\multicolumn{1}{c}{With controls}&\multicolumn{1}{c}{Matched sample, no controls}\\
\midrule
Video: female actor, v1&       0.085         &       0.084         &       0.090         \\
                    &     (0.057)         &     (0.055)         &     (0.059)         \\
\addlinespace
Video: female actor, v2&       0.045\sym{*}  &       0.055\sym{*}  &       0.048\sym{*}  \\
                    &     (0.021)         &     (0.026)         &     (0.022)         \\
\addlinespace
Video: male actor, v1&       0.002         &       0.010         &       0.013         \\
                    &     (0.012)         &     (0.031)         &     (0.027)         \\
\addlinespace
Video: male actor, v2&       0.033         &       0.031         &       0.028         \\
                    &     (0.084)         &     (0.068)         &     (0.060)         \\
\addlinespace
Information treatment&       0.026         &       0.025         &       0.027         \\
                    &     (0.031)         &     (0.046)         &     (0.039)         \\
\midrule
Observations        &        5001         &        4863         &        4863         \\
\bottomrule
\end{tabular}
\begin{tablenotes}[flushleft]
\item \textit{Notes:} The table reports OLS estimates of the effect of each individual testimonial video, relative to the control group, on the social-stigma index measured immediately after treatment. Each coefficient is the difference in mean social stigma between participants shown the indicated video and the control group; higher values denote greater stigma. Column~1 includes no controls; column~2 adds demographic controls (age, gender, education, nationality, and current study and work status) and region fixed effects; column~3 reestimates column~1 on column~2's sample. Standard errors clustered at the CCAA level (17 clusters) are in parentheses. Stars are based on wild cluster bootstrap $p$-values. \sym{*}\,\(p<0.10\), \sym{**}\,\(p<0.05\), \sym{***}\,\(p<0.01\).
\end{tablenotes}
\end{threeparttable}
\end{table}

%% file: Tables/Table_Mechanisms.tex
\begin{table}[htbp]\centering\footnotesize
\def\sym#1{\ifmmode^{#1}\else\(^{#1}\)\fi}
\caption{Mechanisms: Actor Gender and Script Version (SD Units)}\label{tab:table_mechanisms}
\begin{threeparttable}
\begin{tabular}{l*{2}{c}}
\toprule
                    &\multicolumn{1}{c}{(1)}&\multicolumn{1}{c}{(2)}\\
                    &\multicolumn{1}{c}{Self stigma}&\multicolumn{1}{c}{Social stigma}\\
\midrule
Female actor   &      -0.020         &       0.050\sym{**} \\
                    &     (0.033)         &     (0.020)         \\
\addlinespace
Script version 2  &      -0.011         &       0.004         \\
                    &     (0.021)         &     (0.023)         \\
\addlinespace
Information treatment&       0.079\sym{**} &       0.069         \\
                    &     (0.032)         &     (0.045)         \\
\midrule
Observations        &        2431         &        2431         \\
\bottomrule
\end{tabular}
\begin{tablenotes}[flushleft]
\item \textit{Notes:} The table probes mechanisms behind the testimonial effect by examining how the immediate effect on stigma varies with the gender of the actor in the video and the version of the script shown. Video treated respondents only. All regressions include demographic controls and region fixed effects. Standard errors clustered at the CCAA level (17 clusters) are in parentheses. Stars are based on wild cluster bootstrap $p$-values. \sym{*}\,\(p<0.10\), \sym{**}\,\(p<0.05\), \sym{***}\,\(p<0.01\).
\end{tablenotes}
\end{threeparttable}
\end{table}

%% file: Tables/Table_Match_Heterogeneity.tex
\begin{table}[htbp]\centering\footnotesize
\def\sym#1{\ifmmode^{#1}\else\(^{#1}\)\fi}
\caption{In-Group Match: Participant Gender $\times$ Actor Gender (SD Units)}\label{tab:table_match_heterogeneity}
\begin{threeparttable}
\begin{tabular}{l*{2}{c}}
\toprule
                    &\multicolumn{1}{c}{(1)}&\multicolumn{1}{c}{(2)}\\
                    &\multicolumn{1}{c}{Self stigma}&\multicolumn{1}{c}{Social stigma}\\
\midrule
Female respondent            &      -0.341\sym{**} &      -0.035         \\
                    &     (0.137)         &     (0.089)         \\
\addlinespace
Female actor   &       0.034         &       0.029         \\
                    &     (0.133)         &     (0.033)         \\
\addlinespace
Female respondent $\times$ Female actor&      -0.084         &       0.033         \\
                    &     (0.097)         &     (0.043)         \\
\addlinespace
Script version 2  &      -0.011         &       0.004         \\
                    &     (0.028)         &     (0.068)         \\
\addlinespace
Information treatment&       0.079\sym{**} &       0.069\sym{**} \\
                    &     (0.032)         &     (0.028)         \\
\midrule
Observations        &        2431         &        2431         \\
\bottomrule
\end{tabular}
\begin{tablenotes}[flushleft]
\item \textit{Notes:} The table tests for an in group match effect by interacting participant gender with actor gender, assessing whether testimonials are more effective when the participant and the on screen actor share the same gender. Video treated respondents only. All regressions include demographic controls and region fixed effects. Standard errors clustered at the CCAA level (17 clusters) are in parentheses. Stars are based on wild cluster bootstrap $p$-values. \sym{*}\,\(p<0.10\), \sym{**}\,\(p<0.05\), \sym{***}\,\(p<0.01\).
\end{tablenotes}
\end{threeparttable}
\end{table}

%% file: Tables/sub_analysis_self_stigma.tex
\begin{table}[htbp]\centering\footnotesize
\def\sym#1{\ifmmode^{#1}\else\(^{#1}\)\fi}
\caption{Effect of Video Components on Self Stigma (Video Arms Only, SD Units)}\label{tab:sub_analysis_self_stigma}
\begin{threeparttable}
\begin{tabular}{l*{3}{c}}
\toprule
                    &\multicolumn{1}{c}{(1)}&\multicolumn{1}{c}{(2)}&\multicolumn{1}{c}{(3)}\\
                    &\multicolumn{1}{c}{No controls}&\multicolumn{1}{c}{With controls}&\multicolumn{1}{c}{Matched sample, no controls}\\
\midrule
Info                &      -0.114\sym{*}  &      -0.062         &      -0.086         \\
                    &     (0.054)         &     (0.058)         &     (0.049)         \\
Female Actor        &      -0.226\sym{**} &      -0.205\sym{**} &      -0.229\sym{**} \\
                    &     (0.091)         &     (0.082)         &     (0.092)         \\
Info $\times$ Female Actor&       0.268\sym{**} &       0.226\sym{**} &       0.256\sym{**} \\
                    &     (0.108)         &     (0.091)         &     (0.103)         \\
Version 2           &      -0.171         &      -0.159         &      -0.179         \\
                    &     (0.128)         &     (0.119)         &     (0.118)         \\
Info $\times$ Version 2&       0.182\sym{*}  &       0.152         &       0.168\sym{*}  \\
                    &     (0.086)         &     (0.087)         &     (0.096)         \\
Female Actor $\times$ Version 2&       0.215         &       0.239         &       0.231         \\
                    &     (0.142)         &     (0.158)         &     (0.153)         \\
Info $\times$ Female Actor $\times$ Version 2&      -0.196         &      -0.194         &      -0.192         \\
                    &     (0.183)         &     (0.145)         &     (0.161)         \\
\midrule
Observations        &        2502         &        2431         &        2431         \\
\bottomrule
\end{tabular}
\begin{tablenotes}[flushleft]
\item \textit{Notes:} The sample is restricted to participants assigned to a video arm (testimonial or combined). The table decomposes the effect of the video's components on the self-stigma index measured immediately after treatment; higher values denote greater stigma. Standard errors clustered at the CCAA level (17 clusters) are in parentheses. Stars are based on wild cluster bootstrap $p$-values. \sym{*}\,\(p<0.10\), \sym{**}\,\(p<0.05\), \sym{***}\,\(p<0.01\).
\end{tablenotes}
\end{threeparttable}
\end{table}

%% file: Tables/sub_analysis_social_stigma.tex
\begin{table}[htbp]\centering\footnotesize
\def\sym#1{\ifmmode^{#1}\else\(^{#1}\)\fi}
\caption{Effect of Video Components on Social Stigma (Video Arms Only, SD Units)}\label{tab:sub_analysis_social_stigma}
\begin{threeparttable}
\begin{tabular}{l*{3}{c}}
\toprule
                    &\multicolumn{1}{c}{(1)}&\multicolumn{1}{c}{(2)}&\multicolumn{1}{c}{(3)}\\
                    &\multicolumn{1}{c}{No controls}&\multicolumn{1}{c}{With controls}&\multicolumn{1}{c}{Matched sample, no controls}\\
\midrule
Info                &      -0.004         &       0.007         &       0.005         \\
                    &     (0.070)         &     (0.115)         &     (0.084)         \\
Female Actor        &       0.026         &       0.024         &       0.017         \\
                    &     (0.049)         &     (0.053)         &     (0.054)         \\
Info $\times$ Female Actor&       0.115         &       0.106         &       0.118         \\
                    &     (0.120)         &     (0.123)         &     (0.123)         \\
Version 2           &      -0.069         &      -0.069\sym{*}  &      -0.090\sym{*}  \\
                    &     (0.039)         &     (0.033)         &     (0.042)         \\
Info $\times$ Version 2&       0.200\sym{*}  &       0.202\sym{*}  &       0.208\sym{*}  \\
                    &     (0.115)         &     (0.116)         &     (0.119)         \\
Female Actor $\times$ Version 2&       0.100         &       0.130         &       0.127         \\
                    &     (0.104)         &     (0.086)         &     (0.084)         \\
Info $\times$ Female Actor $\times$ Version 2&      -0.345\sym{**} &      -0.370\sym{**} &      -0.367\sym{**} \\
                    &     (0.139)         &     (0.149)         &     (0.148)         \\
\midrule
Observations        &        2502         &        2431         &        2431         \\
\bottomrule
\end{tabular}
\begin{tablenotes}[flushleft]
\item \textit{Notes:} The sample is restricted to participants assigned to a video arm (testimonial or combined). The table decomposes the effect of the video's components on the social-stigma index measured immediately after treatment; higher values denote greater stigma. Standard errors clustered at the CCAA level (17 clusters) are in parentheses. Stars are based on wild cluster bootstrap $p$-values. \sym{*}\,\(p<0.10\), \sym{**}\,\(p<0.05\), \sym{***}\,\(p<0.01\).
\end{tablenotes}
\end{threeparttable}
\end{table}

%% file: Tables/Het_Video_ActorSimilarity.tex
\begin{table}[htbp]\centering
\caption{Treatment Effects by Similarity to the Assigned Actor (SD Units)}\label{tab:het_video_actorsimilarity}
\small
\setlength{\tabcolsep}{6pt}
\begin{tabular*}{\textwidth}{@{\extracolsep{\fill}}l*{4}{c}}
\toprule
            &\multicolumn{2}{c}{Immediate (Full)}       &\multicolumn{2}{c}{Follow-up}              \\\cmidrule(lr){2-3}\cmidrule(lr){4-5}
            &\multicolumn{1}{c}{(1)}&\multicolumn{1}{c}{(2)}&\multicolumn{1}{c}{(3)}&\multicolumn{1}{c}{(4)}\\
            &\multicolumn{1}{c}{Self}&\multicolumn{1}{c}{Social}&\multicolumn{1}{c}{Self}&\multicolumn{1}{c}{Social}\\
\midrule
Info Only   &       0.051         &      -0.023         &      -0.107         &      -0.188\sym{**} \\
            &     (0.104)         &     (0.053)         &     (0.080)         &     (0.071)         \\
Video Only  &      -0.032         &      -0.018         &      -0.048         &      -0.088         \\
            &     (0.081)         &     (0.081)         &     (0.090)         &     (0.128)         \\
Both        &       0.061         &       0.086         &      -0.008         &      -0.021         \\
            &     (0.096)         &     (0.083)         &     (0.074)         &     (0.098)         \\
Diff.\ gender, close age&      -0.050         &      -0.062         &       0.031         &       0.008         \\
            &     (0.126)         &     (0.084)         &     (0.091)         &     (0.116)         \\
Same gender, far age&       0.079         &      -0.006         &       0.129         &       0.081         \\
            &     (0.082)         &     (0.047)         &     (0.105)         &     (0.101)         \\
Same gender, close age&      -0.030         &       0.025         &      -0.126         &      -0.056         \\
            &     (0.071)         &     (0.049)         &     (0.096)         &     (0.126)         \\
\textit{Different gender, close age}&                     &                     &                     &                     \\
\quad $\times$ Info&      -0.056         &       0.021         &       0.123         &       0.138         \\
            &     (0.139)         &     (0.084)         &     (0.197)         &     (0.137)         \\
\quad $\times$ Video&      -0.097         &       0.019         &      -0.026         &       0.025         \\
            &     (0.121)         &     (0.113)         &     (0.143)         &     (0.163)         \\
\quad $\times$ Both&      -0.036         &       0.010         &      -0.013         &      -0.035         \\
            &     (0.120)         &     (0.099)         &     (0.119)         &     (0.161)         \\
\textit{Same gender, far age}&                     &                     &                     &                     \\
\quad $\times$ Info&      -0.152         &      -0.033         &      -0.012         &       0.190         \\
            &     (0.121)         &     (0.075)         &     (0.139)         &     (0.132)         \\
\quad $\times$ Video&      -0.200         &       0.035         &      -0.146         &      -0.102         \\
            &     (0.159)         &     (0.097)         &     (0.165)         &     (0.168)         \\
\quad $\times$ Both&      -0.148         &       0.020         &      -0.067         &      -0.027         \\
            &     (0.159)         &     (0.093)         &     (0.176)         &     (0.188)         \\
\textit{Same gender, close age}&                     &                     &                     &                     \\
\quad $\times$ Info&      -0.054         &       0.008         &       0.191         &       0.220\sym{**} \\
            &     (0.082)         &     (0.067)         &     (0.113)         &     (0.126)         \\
\quad $\times$ Video&      -0.007         &       0.011         &       0.037         &       0.068         \\
            &     (0.101)         &     (0.102)         &     (0.145)         &     (0.195)         \\
\quad $\times$ Both&      -0.161\sym{*}  &      -0.087         &      -0.020         &      -0.111         \\
            &     (0.109)         &     (0.113)         &     (0.114)         &     (0.166)         \\
\midrule
\(N\)       &        4863         &        4863         &        3045         &        3045         \\
\bottomrule
\end{tabular*}
\\[0.5ex]
\begin{minipage}{\textwidth}\footnotesize
\textit{Notes:} Every respondent is randomly assigned an actor (Lucia, 29, or Marcos, 24); Control and Info Only see a neutral clip by that actor, Video Only and Both see the treatment clip. Respondents are split by whether they share the actor's gender and whether their age gap is at or below the sample median; the omitted category is a different gender with an above-median age gap, so the treatment rows give the effect for the least similar respondents and each interaction is the additional effect for that similarity cell. Cell sizes are 1,148--1,353 and are balanced across arms. Because the actor is randomly assigned in every arm, the Info interactions are placebos. Standard errors clustered at the CCAA level (17 clusters) are in parentheses. Stars are based on wild cluster bootstrap $p$-values. \sym{*}\,\(p<0.10\), \sym{**}\,\(p<0.05\), \sym{***}\,\(p<0.01\).
\end{minipage}
\end{table}

%% file: Tables/Table_Residual_Demand_Past12m.tex
\begin{table}[htbp]\centering\footnotesize
\def\sym#1{\ifmmode^{#1}\else\(^{#1}\)\fi}
\caption{Residual Demand: Visits in the Past 12 Months}\label{tab:table_residual_demand_past12m}
\begin{threeparttable}
\begin{tabular}{l*{6}{c}}
\toprule
                    &\multicolumn{6}{c}{Past 12 Months}                                                                                                 \\\cmidrule(lr){2-7}
                    &\multicolumn{1}{c}{(1)}&\multicolumn{1}{c}{(2)}&\multicolumn{1}{c}{(3)}&\multicolumn{1}{c}{(4)}&\multicolumn{1}{c}{(5)}&\multicolumn{1}{c}{(6)}\\
                    &\multicolumn{1}{c}{Physio}&\multicolumn{1}{c}{\#}&\multicolumn{1}{c}{Psych}&\multicolumn{1}{c}{\#}&\multicolumn{1}{c}{Nurse}&\multicolumn{1}{c}{\#}\\
\midrule
Info Treated        &       0.028\sym{*}  &       0.022         &       0.005         &       0.097         &       0.005         &       0.037         \\
                    &     (0.013)         &     (0.174)         &     (0.015)         &     (0.141)         &     (0.018)         &     (0.095)         \\
Video Treated       &       0.003         &      -0.011         &       0.007         &       0.151         &       0.032         &       0.003         \\
                    &     (0.027)         &     (0.028)         &     (0.015)         &     (0.113)         &     (0.024)         &     (0.009)         \\
Info $\times$ Video &      -0.010         &      -0.017         &       0.010         &      -0.049         &      -0.042         &      -0.136         \\
                    &     (0.021)         &     (0.066)         &     (0.037)         &     (0.189)         &     (0.043)         &     (0.418)         \\
Own baseline report (R1)&       0.656\sym{**} &       3.658\sym{**} &       0.685\sym{**} &       6.135\sym{**} &       0.355\sym{**} &       1.414\sym{**} \\
                    &     (0.264)         &     (1.472)         &     (0.276)         &     (2.469)         &     (0.143)         &     (0.569)         \\
\midrule
Control Mean        &       0.259         &       1.339         &       0.175         &       1.293         &       0.235         &       0.688         \\
Observations        &        2889         &        2889         &        2887         &        2887         &        2868         &        2868         \\
\bottomrule
\end{tabular}
\begin{tablenotes}[flushleft]
\item \textit{Notes:} Robustness check for the help seeking results. Each regression adds a control for the participant's baseline reporting of the corresponding behaviour to absorb differential reporting and demand effects; the coefficients are the residualized treatment effects on psychologist and nurse/GP visits in the past twelve months. Standard errors are in parentheses. Columns headed \# report the number of visits, winsorised at the 99th percentile; the others are indicators for any visit. Standard errors clustered at the CCAA level (17 clusters) are in parentheses. Stars are based on wild cluster bootstrap $p$-values. \sym{*}\,\(p<0.10\), \sym{**}\,\(p<0.05\), \sym{***}\,\(p<0.01\).
\end{tablenotes}
\end{threeparttable}
\end{table}

%% file: Tables/Table_Residual_Demand_Past1m.tex
\begin{table}[htbp]\centering\footnotesize
\def\sym#1{\ifmmode^{#1}\else\(^{#1}\)\fi}
\caption{Residual Demand: Visits in the Past Month}\label{tab:table_residual_demand_past1m}
\begin{threeparttable}
\begin{tabular}{l*{6}{c}}
\toprule
                    &\multicolumn{6}{c}{Past 1 Month}                                                                                                   \\\cmidrule(lr){2-7}
                    &\multicolumn{1}{c}{(1)}&\multicolumn{1}{c}{(2)}&\multicolumn{1}{c}{(3)}&\multicolumn{1}{c}{(4)}&\multicolumn{1}{c}{(5)}&\multicolumn{1}{c}{(6)}\\
                    &\multicolumn{1}{c}{Physio}&\multicolumn{1}{c}{\#}&\multicolumn{1}{c}{Psych}&\multicolumn{1}{c}{\#}&\multicolumn{1}{c}{Nurse}&\multicolumn{1}{c}{\#}\\
\midrule
Info Treated        &       0.040         &       0.042         &       0.009         &       0.067         &       0.016         &       0.059         \\
                    &     (0.037)         &     (0.091)         &     (0.006)         &     (0.063)         &     (0.026)         &     (0.086)         \\
Video Treated       &       0.017         &      -0.041         &       0.023\sym{*}  &       0.084         &       0.030\sym{*}  &       0.061         \\
                    &     (0.017)         &     (0.088)         &     (0.013)         &     (0.079)         &     (0.014)         &     (0.041)         \\
Info $\times$ Video &      -0.054\sym{**} &      -0.006         &      -0.008         &      -0.052         &      -0.035         &      -0.065         \\
                    &     (0.022)         &     (0.022)         &     (0.015)         &     (0.060)         &     (0.033)         &     (0.084)         \\
Own baseline report (R1)&       0.354\sym{**} &       0.863\sym{**} &       0.454\sym{**} &       1.245\sym{**} &       0.223\sym{**} &       0.450\sym{**} \\
                    &     (0.142)         &     (0.347)         &     (0.183)         &     (0.501)         &     (0.090)         &     (0.181)         \\
\midrule
Control Mean        &       0.132         &       0.337         &       0.109         &       0.247         &       0.136         &       0.205         \\
Observations        &        2885         &        2884         &        2881         &        2879         &        2861         &        2860         \\
\bottomrule
\end{tabular}
\begin{tablenotes}[flushleft]
\item \textit{Notes:} Robustness check for the help-seeking results. Each regression adds a control for the participant's baseline reporting of the corresponding behaviour to absorb differential reporting and demand effects; the coefficients are the residualized treatment effects on psychologist and nurse/GP visits in the past month. Standard errors are in parentheses. Columns headed \# report the number of visits, winsorised at the 99th percentile; the others are indicators for any visit. Standard errors clustered at the CCAA level (17 clusters) are in parentheses. Stars are based on wild cluster bootstrap $p$-values. \sym{*}\,\(p<0.10\), \sym{**}\,\(p<0.05\), \sym{***}\,\(p<0.01\).
\end{tablenotes}
\end{threeparttable}
\end{table}

%% file: Tables/Table_Residual_Demand_3m.tex
\begin{table}[htbp]\centering\footnotesize
\def\sym#1{\ifmmode^{#1}\else\(^{#1}\)\fi}
\caption{Residual Demand: Intended Visits in the Next 3 Months}\label{tab:table_residual_demand_3m}
\begin{threeparttable}
\begin{tabular}{l*{6}{c}}
\toprule
                    &\multicolumn{6}{c}{Future Intentions}                                                                                              \\\cmidrule(lr){2-7}
                    &\multicolumn{1}{c}{(1)}&\multicolumn{1}{c}{(2)}&\multicolumn{1}{c}{(3)}&\multicolumn{1}{c}{(4)}&\multicolumn{1}{c}{(5)}&\multicolumn{1}{c}{(6)}\\
                    &\multicolumn{1}{c}{Physio}&\multicolumn{1}{c}{\#}&\multicolumn{1}{c}{Psych}&\multicolumn{1}{c}{\#}&\multicolumn{1}{c}{Nurse}&\multicolumn{1}{c}{\#}\\
\midrule
Info Treated        &       0.036\sym{**} &       0.084\sym{**} &       0.009         &       0.111         &       0.019\sym{*}  &       0.046         \\
                    &     (0.015)         &     (0.034)         &     (0.046)         &     (0.143)         &     (0.009)         &     (0.030)         \\
Video Treated       &       0.031         &       0.162\sym{*}  &      -0.001         &       0.074         &       0.013         &       0.007         \\
                    &     (0.023)         &     (0.093)         &     (0.016)         &     (0.107)         &     (0.022)         &     (0.055)         \\
Info $\times$ Video &      -0.051\sym{**} &      -0.142         &       0.002         &      -0.100         &      -0.029\sym{**} &      -0.058         \\
                    &     (0.020)         &     (0.106)         &     (0.038)         &     (0.075)         &     (0.012)         &     (0.039)         \\
Own baseline report (R1)&       0.479\sym{**} &       1.215\sym{**} &       0.536\sym{**} &       1.892\sym{**} &       0.213\sym{**} &       0.453\sym{**} \\
                    &     (0.193)         &     (0.489)         &     (0.216)         &     (0.761)         &     (0.086)         &     (0.182)         \\
\midrule
Control Mean        &       0.214         &       0.467         &       0.166         &       0.492         &       0.121         &       0.232         \\
Observations        &        2466         &        2466         &        2493         &        2493         &        2504         &        2504         \\
\bottomrule
\end{tabular}
\begin{tablenotes}[flushleft]
\item \textit{Notes:} Robustness check for the help seeking results. Each regression adds a control for the participant's baseline reporting to absorb differential reporting and demand effects; the coefficients are the residualized treatment effects on intentions to seek help in the next three months. Standard errors are in parentheses. Columns headed \# report the number of visits, winsorised at the 99th percentile; the others are indicators for any visit. Standard errors clustered at the CCAA level (17 clusters) are in parentheses. Stars are based on wild cluster bootstrap $p$-values. \sym{*}\,\(p<0.10\), \sym{**}\,\(p<0.05\), \sym{***}\,\(p<0.01\).
\end{tablenotes}
\end{threeparttable}
\end{table}

%% file: Tables/Pool_G1_Norms.tex
\begin{table}[htbp]\centering\footnotesize
\def\sym#1{\ifmmode^{#1}\else\(^{#1}\)\fi}
\caption{Pooled Treatment Effects on Stigma Outcomes (SD Units)}\label{tab:pool_g1_norms}
\begin{threeparttable}
\begin{tabular}{l*{4}{c}}
\toprule
                    &\multicolumn{2}{c}{Immediate (Full)}       &\multicolumn{2}{c}{Follow-up}              \\\cmidrule(lr){2-3}\cmidrule(lr){4-5}
                    &\multicolumn{1}{c}{(1)}&\multicolumn{1}{c}{(2)}&\multicolumn{1}{c}{(3)}&\multicolumn{1}{c}{(4)}\\
                    &\multicolumn{1}{c}{Self}&\multicolumn{1}{c}{Social}&\multicolumn{1}{c}{Self}&\multicolumn{1}{c}{Social}\\
\midrule
Any Treatment       &      -0.048\sym{*}  &       0.015         &      -0.042\sym{*}  &      -0.065\sym{*}  \\
                    &     (0.023)         &     (0.024)         &     (0.024)         &     (0.031)         \\
\midrule
Observations        &        4863         &        4863         &        3045         &        3045         \\
\bottomrule
\end{tabular}
\begin{tablenotes}[flushleft]
\item \textit{Notes:} The table reports treatment effects when the three arms are pooled into a single indicator equal to one for any treatment (information, testimonial, or combined) and zero for the control group. The dependent variables are the self- and social-stigma indices, immediately after treatment and at follow-up; higher values denote greater stigma. Standard errors clustered at the CCAA level (17 clusters) are in parentheses. Stars are based on wild cluster bootstrap $p$-values. \sym{*}\,\(p<0.10\), \sym{**}\,\(p<0.05\), \sym{***}\,\(p<0.01\).
\end{tablenotes}
\end{threeparttable}
\end{table}

%% file: Tables/Emotion_SAM.tex
\begin{table}[htbp]\centering\footnotesize
\def\sym#1{\ifmmode^{#1}\else\(^{#1}\)\fi}
\caption{Treatment Effects on Emotional Response after the Video (SAM Scale, 1–5)}\label{tab:emotion_sam}
\begin{threeparttable}
\begin{tabular}{l*{3}{c}}
\toprule
                    &\multicolumn{1}{c}{(1)}&\multicolumn{1}{c}{(2)}&\multicolumn{1}{c}{(3)}\\
                    &\multicolumn{1}{c}{Unhappy-Happy}&\multicolumn{1}{c}{Excited-Calm}&\multicolumn{1}{c}{Dominated-In Control}\\
\midrule
Info Only           &      -0.066         &      -0.041\sym{*}  &       0.040\sym{*}  \\
                    &     (0.044)         &     (0.023)         &     (0.019)         \\
\addlinespace
Video Only          &      -0.372\sym{**} &      -0.107\sym{**} &      -0.102\sym{*}  \\
                    &     (0.149)         &     (0.043)         &     (0.048)         \\
\addlinespace
Both                &      -0.435\sym{**} &      -0.108\sym{*}  &      -0.168\sym{**} \\
                    &     (0.175)         &     (0.062)         &     (0.068)         \\
\midrule
Control Mean        &       3.431         &       3.689         &       3.371         \\
Observations        &        4863         &        4863         &        4863         \\
\bottomrule
\end{tabular}
\begin{tablenotes}[flushleft]
\item \textit{Notes:} The table reports treatment effects on participants' self-reported emotional state immediately after the video, measured with the three Self-Assessment Manikin (SAM) dimensions, each rated on a 1--5 scale: column~1, pleasure (1 = unhappy to 5 = happy); column~2, arousal (1 = excited to 5 = calm); and column~3, dominance (1 = dominated to 5 = in control). The control group viewed a neutral video. All regressions include demographic controls and region fixed effects; \emph{Control mean} is the control-group mean of each outcome. Standard errors clustered at the CCAA level (17 clusters) are in parentheses. Stars are based on wild cluster bootstrap $p$-values. \sym{*}\,\(p<0.10\), \sym{**}\,\(p<0.05\), \sym{***}\,\(p<0.01\).
\end{tablenotes}
\end{threeparttable}
\end{table}

%% file: Tables/Table_P15fu_scoreOutcomes.tex
\begin{table}[htbp]\centering\footnotesize
\def\sym#1{\ifmmode^{#1}\else\(^{#1}\)\fi}
\caption{Treatment Effects on PHQ-9 Score at Follow-Up}\label{tab:table_p15fu_scoreoutcomes}
\begin{threeparttable}
\begin{tabular}{l*{1}{c}}
\toprule
            &\multicolumn{1}{c}{(1)}\\
            &\multicolumn{1}{c}{PHQ-9 Score (0--27)}\\
\midrule
Info Only   &       0.069         \\
            &     (0.358)         \\
\addlinespace
Video Only  &      -0.276         \\
            &     (0.257)         \\
\addlinespace
Both        &      -0.453\sym{*}  \\
            &     (0.260)         \\
\midrule
Control Mean&       6.869         \\
Observations&        2457         \\
\bottomrule
\end{tabular}
\begin{tablenotes}[flushleft]
\item \textit{Notes:} The table reports treatment effects on PHQ-9 depression scores measured at the follow up one month later. Standard errors clustered at the CCAA level (17 clusters) are in parentheses. Stars are based on wild cluster bootstrap $p$-values. \sym{*}\,\(p<0.10\), \sym{**}\,\(p<0.05\), \sym{***}\,\(p<0.01\).
\end{tablenotes}
\end{threeparttable}
\end{table}

%% file: Tables/Shock_A_Items.tex
\begin{table}[htbp]\centering\small
\caption{Distribution of Per-Item Corrective Shock (Pilot, $N=1{,}002$)}\label{tab:shock_a_items}
\begin{tabular*}{\textwidth}{@{\extracolsep{\fill}}lrrrrrr}
\toprule
 & \multicolumn{2}{c}{\textit{Item 2}} & \multicolumn{2}{c}{\textit{Item 5}} & \multicolumn{2}{c}{\textit{Item 10}} \\
\cmidrule(lr){2-3}\cmidrule(lr){4-5}\cmidrule(lr){6-7}
 & \multicolumn{2}{c}{Mode: Agree} & \multicolumn{2}{c}{Mode: Neutral} & \multicolumn{2}{c}{Mode: Agree} \\
Shock & Freq. & \% & Freq. & \% & Freq. & \% \\
\midrule
$-3$ & 59 & 5.89 & --- & --- & --- & --- \\
$-2$ & 228 & 22.75 & 56 & 5.59 & --- & --- \\
$-1$ & 247 & 24.65 & 244 & 24.35 & 103 & 10.28 \\
0 & 351 & 35.03 & 282 & 28.14 & 330 & 32.93 \\
$+1$ & 117 & 11.68 & 321 & 32.04 & 223 & 22.26 \\
$+2$ & --- & --- & 99 & 9.88 & 232 & 23.15 \\
$+3$ & --- & --- & --- & --- & 114 & 11.38 \\
\midrule
Total & 1{,}002 & 100.00 & 1{,}002 & 100.00 & 1{,}002 & 100.00 \\
\bottomrule
\end{tabular*}
\par\vspace{0.5em}
\begin{minipage}{\textwidth}\footnotesize
\textit{Notes:} Item-level shock $=$ (actual modal answer in the pilot) $-$ (participant's guess), with both quantities recoded so that $1 =$ non-stigmatising and $5 =$ stigmatising. \textbf{Positive} values indicate an \textit{upward correction}: true stigma is more common than the participant thought, which predicts their own stigma should rise. \textbf{Negative} values indicate a \textit{downward correction}: stigma is less common than thought. A dash means that shock value does not occur for that item. Because the modal answer is a constant, the shock is a linear transformation of the guess rather than an independent second measurement. Item 2: ``My self confidence would NOT be threatened\ldots'' Item 5: ``The way I perceive myself would NOT change\ldots'' Item 10: ``I would feel worse if I couldn't solve my own problems.''
\end{minipage}
\end{table}

%% file: Tables/Shock_B_Composite.tex
\begin{table}[htbp]\centering\small
\caption{Distribution of Composite Corrective Shock (Pilot, $N=1{,}002$)}\label{tab:shock_b_composite}
\begin{tabular*}{\textwidth}{@{\extracolsep{\fill}}>{\raggedright\arraybackslash}p{0.55\textwidth}rr}
\toprule
\midrule
\multicolumn{3}{l}{\textit{Panel A: Composite shock (sum across the three items)}} \\
\cmidrule(lr){1-3}
Shock value & Freq. & Percent \\
\cmidrule(lr){1-3}
$-6$ & 5 & 0.50 \\
$-5$ & 4 & 0.40 \\
$-4$ & 21 & 2.10 \\
$-3$ & 66 & 6.59 \\
$-2$ & 82 & 8.18 \\
$-1$ & 186 & 18.56 \\
0 & 199 & 19.86 \\
$+1$ & 181 & 18.06 \\
$+2$ & 92 & 9.18 \\
$+3$ & 93 & 9.28 \\
$+4$ & 29 & 2.89 \\
$+5$ & 16 & 1.60 \\
$+6$ & 28 & 2.79 \\
\cmidrule(lr){1-3}
Total & 1{,}002 & 100.00 \\
\addlinespace
\multicolumn{3}{l}{\textit{Panel B: Three-way direction of correction}} \\
\cmidrule(lr){1-3}
Category & Freq. & Percent \\
\cmidrule(lr){1-3}
Downward correction (overestimated stigma) & 364 & 36.33 \\
No correction & 199 & 19.86 \\
Upward correction (underestimated stigma) & 439 & 43.81 \\
\cmidrule(lr){1-3}
Total & 1{,}002 & 100.00 \\
\bottomrule
\end{tabular*}
\par\vspace{0.5em}
\begin{minipage}{\textwidth}\footnotesize
\textit{Notes:} The composite shock (Panel A) is the sum of the three per-item shocks reported in Table~\ref{tab:shock_a_items}; it ranges from $-6$ (strong downward correction on all items) to $+6$ (strong upward correction on all items), and is defined only for respondents who answered all three items. Panel B aggregates the composite by sign: a \textit{downward correction} (composite $<0$) identifies participants who overestimated peer stigma and are predicted to reduce their own stigma after seeing the information; an \textit{upward correction} (composite $>0$) identifies the reverse.
\end{minipage}
\end{table}